\documentclass[nofootinbib,aps,11pt]{revtex4-1}
\usepackage{graphicx}
\usepackage{hyperref}
\usepackage{cancel}
\usepackage{amssymb}
\usepackage{textcomp}
\usepackage{amsmath}
\usepackage{bm}
\usepackage{times}
\usepackage{epsfig}
\usepackage{color}
\usepackage{multirow}
\usepackage{cleveref}

\begin{document}
\title{Production of Heavy Neutral Lepton via Charged Higgs at Muon Collider}
\bigskip
\author{Fa-Xin Yang$^1$}
\email{yfx@qfnu.edu.cn}
\author{Feng-Lan Shao$^1$}
\email{shaofl@mail.sdu.edu.cn}
\author{Zhi-Long Han$^2$}
\email{sps\_hanzl@ujn.edu.cn}
\author{Honglei Li$^2$}
\email{sps\_lihl@ujn.edu.cn}
\affiliation{	$^1$School of Physics and Physical Engineering, Qufu Normal University, Qufu, Shandong 273165, China}
\affiliation{	$^2$School of Physics and Technology, University of Jinan, Jinan, Shandong 250022, China}	
\date{\today}

\begin{abstract}
The tiny neutrino masses could be induced by the Yukawa interaction $y\bar{L}\tilde{\Phi}_\nu N$ of the heavy neutral lepton $N$ and the new Higgs doublet $\Phi_\nu$, which are both around the TeV scale in the low scale seesaw. Through the Yukawa interaction $y\bar{L}\tilde{\Phi}_\nu N$, new production channels of the heavy neutral lepton $N$ are generated via the charged Higgs $H^\pm$ at the future muon collider. In this paper, we investigate the direct pair production of the heavy neutral lepton $\mu^+\mu^-\to NN$, associated production of the heavy neutral lepton and the charged Higgs $\mu^+\mu^-\to \mu^\pm H^\mp N$, and pair production of charged Higgs $\mu^+\mu^-\to H^+H^-$ followed by $H^\pm\to \mu^\pm N$. Due to the Majorana nature of the heavy neutral lepton $N$, the subsequent decay mode $N\to \mu^\pm J$ leads to the lepton number violation signature $\mu^\pm \mu^\pm JJ$ and $\mu^+\mu^- \mu^\pm\mu^\pm JJ$ from the heavy neutral lepton pair $NN$, where the fat-jets $J$ come from the hadronic decay of $W$ bosons. We then systematically investigate the promising parameter space of these lepton number violation signatures at the 3 TeV and 10 TeV muon collider.
	
\end{abstract}

\maketitle

\section{Introduction}

To generate the sub-eV scale neutrino masses observed by the neutrino oscillation experiments \cite{Esteban:2024eli}, heavy neutral leptons $N$ are introduced in the seesaw mechanism \cite{Minkowski:1977sc,Yanagida:1979as,Gell-Mann:1979vob,Glashow:1979nm,Mohapatra:1979ia}, which is realized through the Yukawa interaction $y\bar{L}\tilde{\Phi}N$ with SM Higgs doublet $\Phi$. Provided relatively large Yukawa coupling $y\sim\mathcal{O}(1)$, tiny neutrino mass is generated with ultra large heavy neutral lepton mass $m_N\sim10^{14}$ GeV in the vanilla scenario. Hence, this scenario is beyond the scope of collider searches \cite{Abdullahi:2022jlv}. Alternatively, low scale approaches to tiny neutrino mass are  widely considered, such as the inverse seesaw \cite{Mohapatra:1986bd}, linear seesaw \cite{Akhmedov:1995ip,Akhmedov:1995vm}, and radiative mechanisms \cite{Zee:1980ai,Cai:2017jrq}.

It is possible that the smallness of neutrino mass is due to a small vacuum expectation value (VEV) of the new Higgs doublet \cite{Ma:2000cc}. In the neutrinophilic two-Higgs-doublet model ($\nu$2HDM)~\cite{Ma:2002pf,Wang:2006jy,Gabriel:2006ns,Davidson:2009ha,Bandyopadhyay:2009xa,Marshall:2009bk,Haba:2011nb,Haba:2012ai,Maitra:2014qea,Chakdar:2014ifa,Seto:2015rma}, a new scalar doublet $\Phi_\nu$ is introduced,  carrying a lepton number of $L_{\Phi_\nu}=-1$, but the heavy neutral lepton $N$ has null lepton number $L_{N}=0$.  This prohibits the canonical Yukawa interaction of $y\bar{L}\tilde{\Phi}N$ with the new Yukawa interaction of $y\bar{L}\tilde{\Phi}_\nu N$. The VEV of the new Higgs doublet $\left \langle\Phi_\nu\right \rangle=v_\nu/\sqrt{2}$ is induced by the soft $U(1)_L$ breaking term $\left(\mu^2 \Phi^\dag\Phi_\nu + \text{H.c.} \right)$, which is naturally small under the global $U(1)_L$ symmetry \cite{tHooft:1979rat}. Then, the seesaw generated neutrino mass is $m_\nu=-v_\nu^2y m_N^{-1}y^T/2$. In this way, the tiny neutrino mass can be attributed to  both a small $v_\nu$ and a large $m_N$. For example, to obtain a sub-eV neutrino mass, we can set $y_\nu\sim1$, $v_\nu\sim$1 MeV and $m_N\sim$1 TeV, which makes the heavy neutral lepton $N$ reachable at the TeV scale colliders. 

The proposed muon collider \cite{Delahaye:2019omf,MuonCollider:2022nsa,MuonCollider:2022glg,InternationalMuonCollider:2025sys} is a compelling platform  to find the potentially existing heavy neutral lepton $N$. Depending on the characteristics of the interactions, there are various production channels of the heavy neutral lepton at a muon collider.  Production of single heavy neutral lepton $\mu^+\mu^-\to N\nu$ could be generated through the  mixing with light neutrino  \cite{Chakraborty:2022pcc,Mekala:2023diu,Kwok:2023dck,Li:2023tbx,Wang:2023zhh,Cao:2024rzb,Li:2026kes} or the dipole operator $\bar{\nu}\sigma^{\mu \nu} N F_{\mu \nu}$ \cite{Barducci:2024kig,Frigerio:2024jlh,Brdar:2025iua,Vignaroli:2025pwn}.  These interactions can also induce the associated production process $\mu^+\mu^-\to NW^\pm \ell^\mp$\cite{Barducci:2024kig,Antonov:2023otp}. As the collision energy of the muon collider increases, the vector boson scattering processes $W^\pm Z/\gamma\to \ell^\pm N$ become the dominant contribution \cite{Li:2023lkl}. Production of heavy neutral lepton pair $ NN$ is possible through additional couplings to new gauge boson $Z'$ \cite{Liu:2021akf,He:2024dwh,Bi:2024pkk}, axion-like particle $a$ \cite{deGiorgi:2022oks,Marcos:2024yfm}, Higgs bosons $h/H$ \cite{Yang:2025jxc,Das:2025rlt,Yang:2026jde}, and  leptoquark $\tilde{R}_2$ \cite{Saha:2025npi}. Meanwhile, the heavy Higgs-strahlung process $\mu^+\mu^-\to Z'H\to NN + NN$ leads to the production of four heavy neutral leptons \cite{Zhang:2026kwz}. At the same-sign muon collider, heavy neutral lepton could induce lepton number violation processes as $\mu^+\mu^+\to W^+W^+$ via mixing \cite{Jiang:2023mte,Das:2024kyk,deLima:2024ohf,Kitano:2025xaj} or $\mu^+\mu^+\to H^+H^+$ via Yukawa interaction \cite{Yan:2026wrb}.

The charged Higgs $H^+$ could also mediate the production of heavy neutral lepton at the lepton colliders \cite{Batra:2023ssq,Bharadwaj:2026edq}. Various promising signatures of heavy neutral lepton at the $e^+e^-$ collider are proposed in Ref.~\cite{Batra:2023mds}. Focusing on the lepton number violation signatures, we perform a detailed analysis of the observability of these signals at the 3 TeV and 10 TeV muon collider in this paper.  We study the direct pair production of heavy neutral lepton $\mu^+\mu^-\to NN$, associated production of heavy neutral lepton and charged Higgs $\mu^+\mu^-\to \mu^\pm H^\mp N$, and pair production of charged Higgs $\mu^+\mu^-\to H^+H^- \to \mu^+\mu^-NN$.  Cross sections of these three processes are sensitive to the Yukawa coupling $y_{\mu N}$, charged Higgs mass $m_{H^\pm}$ and heavy neutral lepton mass $m_N$. Due to the Majorana nature of heavy neutral lepton $N$, further decay of $N\to \mu^\pm W^\mp \to \mu^\pm jj\to \mu^\pm J$ from the heavy neutral lepton pair $NN$ leads to the lepton number violation signatures as $\mu^\pm \mu^\pm JJ$ and $\mu^+\mu^- \mu^\pm\mu^\pm JJ$.

The rest of this paper is organized as follows. In Section \ref{SEC:Model}, we introduce the $\nu2$HDM, including the decay properties of the charged Higgs $H^\pm$ and heavy neutral lepton $N$. The lepton number violation signature  $\mu^\pm\mu^\pm JJ$ from pair production of the heavy neutral lepton $\mu^+\mu^-\to NN$ is studied in Section \ref{SEC:Sig01}. The signature $\mu^+\mu^- \mu^\pm\mu^\pm JJ$ from associated production $\mu^+\mu^-\to \mu^\pm H^\mp N$ and pair production of charged Higgs $\mu^+\mu^-\to H^+H^- \to \mu^+\mu^-NN$ are investigated in
Section \ref{SEC:Sig02} and Section \ref{SEC:Sig03}, respectively. Section \ref{SEC:CL} is the conclusion.

\section{The Model}\label{SEC:Model}

Under the global $U(1)_L$ symmetry, a new scalar doublet $\Phi_\nu$ with $L_{\Phi_\nu}=-1$ as well as three heavy neutral leptons $N$ with $L_{N}=0$ are introduced in the the $\nu$2HDM. The $U(1)_L$ symmetry thus forbids the Yukawa interaction of the heavy neutral lepton with the SM doublet $y\bar{L}\tilde{\Phi}N$, but allows the Yukawa interaction with the new Higgs doublet $y\bar{L}\tilde{\Phi}_\nu N$. The scalar potential of the two Higgs doublets is
\begin{eqnarray}
	V & = & -m_{\Phi}^2 \Phi^\dag \Phi +  m_{\Phi_\nu}^2 \Phi^\dag_\nu \Phi_\nu
	+\frac{1}{2}\lambda_1(\Phi^\dag \Phi)^2
	+\frac{1}{2}\lambda_2(\Phi^\dag_\nu \Phi_\nu)^2
	\nonumber
	\\
	& & +\lambda_3(\Phi^\dag \Phi)(\Phi^\dag_\nu \Phi_\nu)
	+\lambda_4(\Phi^\dag \Phi_\nu)(\Phi^\dag_\nu \Phi)
	- \left(\mu^2 \Phi^\dag\Phi_\nu + \text{H.c.} \right),
	\label{eqn2}
\end{eqnarray}
where all coefficients are real to avoid explicit CP-violating effects in the Higgs potential. The boundedness condition of the potential is \cite{Gunion:2002zf}
\begin{equation}
	\lambda_1>0, \lambda_2>0, \lambda_3>-(\lambda_1\lambda_2)^{1/2} ,\lambda_3+\lambda_4>-(\lambda_1\lambda_2)^{1/2}.
\end{equation}

The $U(1)_L$ symmetry is broken explicitly by the $\mu^2$ term, which induces the VEV of the neutrinophilic Higgs doublet as
\begin{eqnarray}
	v_\nu\simeq\frac{\mu^2 v}{m_{\Phi_\nu}^2+(\lambda_3+\lambda_4) v^2/2},
\end{eqnarray}
where $v=246$ GeV is the VEV of the SM Higgs doublet $\Phi$.
 
After electroweak symmetry breaking, the masses of the physical scalars are
\begin{equation}
	m_h^2 \simeq \lambda_1 v^2, m_{H^\pm}^2 \simeq m_{\Phi_\nu}^2 +\frac{1}{2}\lambda_3 v^2, m_H^2\simeq m_A^2\simeq m_{\Phi_\nu}^2 + \frac{1}{2}(\lambda_3+\lambda_4)v^2.
\end{equation}

The new Yukawa interaction  and the Majorana mass terms for the heavy neutral lepton are given by
\begin{equation}
	-\mathcal{L}_N=y\overline{L} \widetilde{\Phi}_\nu N
	+\frac{1}{2}\overline{N^c}m_{N} N
	+ \text{H.c.},
	\label{eqn10}
\end{equation}
where $\widetilde{\Phi}_\nu=i\sigma_2 \Phi_\nu^*$. Through the seesaw mechanism, the light neutrino mass is determined as
\begin{equation}
	\label{eq:mv}
	m_\nu = - \frac{1}{2}v_\nu^2 y~ m_{N}^{-1} y^T
	= U\, \hat{m}_\nu U^T,
\end{equation}
where $\hat{m}_\nu=\textrm{diag}(m_1,m_2,m_3)$ is the diagonalized neutrino mass matrix and $U$ is the neutrino mixing matrix \cite{Esteban:2024eli}. Using the neutrino oscillation parameters as input, the Yukawa coupling $y$ can be derived by the Casas-Ibarra parametrization~\cite{Casas:2001sr,Ibarra:2003up}:
\begin{equation}\label{yexp}
	y=\frac{\sqrt{2}}{v_\nu}U\hat{m}_\nu^{1/2} R m_{N}^{1/2},
\end{equation}
where $R$ is a generalized orthogonal matrix. Then the mixing matrix between heavy and light neutrinos can be expressed as~\cite{Perez:2009mu}
\begin{equation}
	\label{VlN}
	V=\frac{yv_\nu}{\sqrt{2}}m_{N}^{-1}.
\end{equation}
For illustration, $y\sim\mathcal{O}(0.1)$ can be obtained with $v_\nu\sim1$ MeV, $m_\nu\sim0.05$ eV, and $m_N\sim100$ GeV. Suppressed by the small $v_\nu$, the resulting mixing parameter is also small, i.e., $V\sim10^{-6}$. Focusing on the muon collider signature, we will take the related Yukawa coupling $y_{\mu N}$ as a free parameter in the following discussion, which is always viable by tuning the orthogonal matrix $R$ in Equation \eqref{yexp}.

The collider favored relatively large Yukawa coupling also contributes to the charged lepton flavor violation processes \cite{Ma:2001mr,Toma:2013zsa,Bertuzzo:2015ada}. Currently, the most stringent MEG II limit requires BR$(\mu\to e\gamma)<1.5\times 10^{-13}$ (90\% C.L.) \cite{MEGII:2025gzr}. The corresponding branching ratio of $\mu\to e\gamma$ is calculated as \cite{Ding:2014nga}
\begin{equation}
	\text{BR}(\mu\to e\gamma) = \frac{3\alpha}{64\pi G_F^2} \left|\sum_i \frac{y_{\mu i} y_{e i}^*}{m_{H^+}^2} F\left(\frac{m_{N_i}^2}{m_{H^+}^2}\right) \right|^2,
\end{equation}
where $G_F$ is the Fermi constant, and the loop function $F(x)$ is
\begin{equation}
	F(x)=\frac{1}{6(1-x)^4}(1-6x+3x^2+2x^3-6x^2 \ln x).
\end{equation}
Provided $m_{H^+}=2m_N$, the Yukawa coupling is constrained as
\begin{equation}
	\left|\sum_i y_{\mu i} y_{e i}^* \right|\lesssim 3.4\times10^{-5} \left(\frac{m_{H^+}}{100~\text{GeV}}\right)^2,
\end{equation}
which can be satisfied by a hierarchical structure  $|y_{e i}|\ll |y_{\mu i}|$  \cite{Vicente:2014wga,Liu:2022byu}.

\subsection{Decay Property}

\begin{figure}
	\begin{center}
		\includegraphics[width=0.45\linewidth]{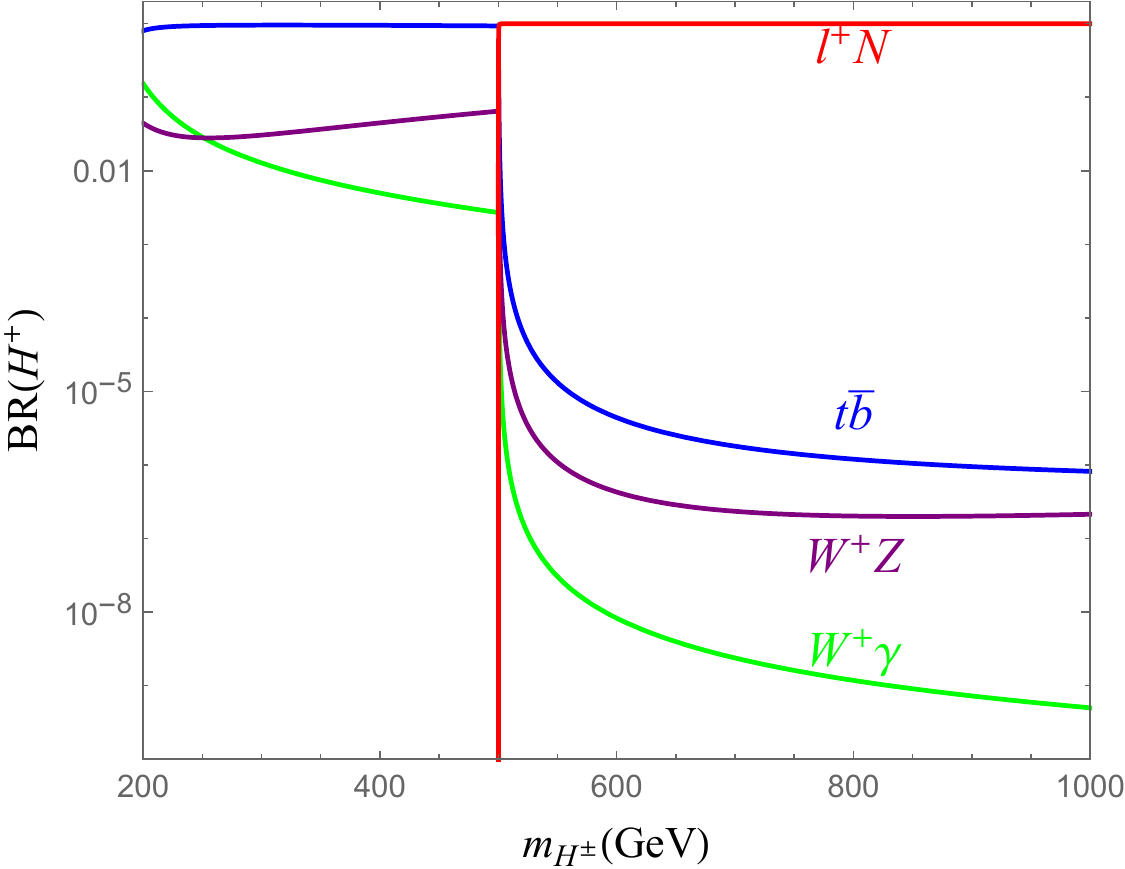}
		\includegraphics[width=0.45\linewidth]{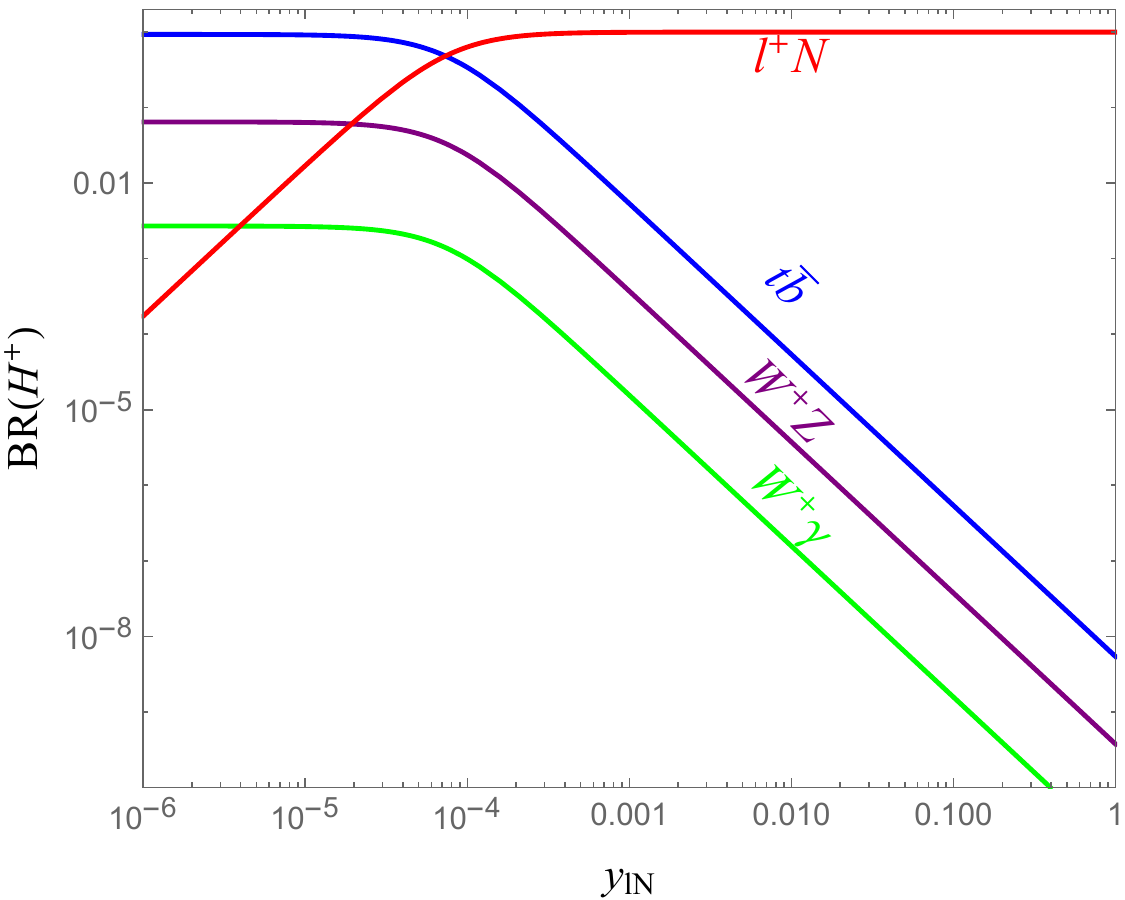}		
	\end{center}
	\caption{Branching ratio of the charged Higgs $H^+$. In the left panel, we have set $m_N=500~\text{GeV}$ and $y_{l N}=0.1$. In the right panel we have set $m_{H^+}=500~\text{GeV}$ and $m_N=200$ GeV.}
	\label{fig1}
\end{figure}

Depending on the mass spectrum, the decay properties of the new particles in the $\nu$2HDM are considered in  Ref.~\cite{Haba:2011nb}. Production of a heavy neutral lepton via the decays of neutral scalar would also generate an interesting signature at the muon collider. 
In this paper, we focus on the charged Higgs $H^+$ and heavy neutral lepton $N$. Provided $m_{H^+}>m_{N}$, the Yukawa interaction induces the decay mode $H^+\to \ell^+ N$, whose decay width is calculated as 
\begin{eqnarray}
	\Gamma(H^+\rightarrow{\ell^+}N)=\frac{|y_{\ell N}|^2}{16\pi}m_{H^+}\left(1-\frac{m_{N}^2}{m_{H^+}^2}\right)^2.
\end{eqnarray}

On the other hand, the non-zero VEV of $\Phi_\nu$ leads to the mixing between the neutrinophilic and SM doublet, which generates the decay channels as $H^+\to t\bar{b},W^+\gamma,W^+Z$. The corresponding decay widths are
 \begin{eqnarray}
 	\Gamma(H^+\to t \bar{b}) &\simeq& \frac{3 m_t^2 m_{H^+}}{8\pi v^2 }  \frac{v_\nu^2}{v^2} \left(1- \frac{m_t^2}{m_{H^+}^2}\right)^2, \\
 	\Gamma(H^+\to W^+\gamma) & =& \frac{3\alpha^2 \pi v^2}{4s_w^2 m_{H^+}} \frac{v_\nu^2}{v^2} \left(1- \frac{m_W^2}{m_{H^+}^2}\right), \\
 	\Gamma(H^+\to W^+Z) & =& \frac{\alpha^2 \pi v^2 m_{H^+}^3}{16 m_W^4}  \frac{v_\nu^2}{v^2}\left(1+\left(\frac{m_W^2}{m_{H^+}^2}-\frac{m_Z^2}{m_{H^+}^2}\right)^2
 	-2\left(\frac{m_W^2}{m_{H^+}^2}+\frac{m_Z^2}{m_{H^+}^2}\right)\right)^{1/2} \\ \nonumber
 	&\times& \left(1+\frac{m_W^4}{m_{H^+}^4}+\frac{m_Z^4}{m_{H^+}^4}+10\frac{m_W^2 m_Z^2}{m_{H^+}^4}-2\left(\frac{m_W^2}{m_{H^+}^2}+\frac{m_Z^2}{m_{H^+}^2}\right)\right).
 \end{eqnarray}
 
It is obvious that these scalar mixing induced channels are suppressed by the factor $v_\nu/v\ll1$. In Figure~\ref{fig1}, we show the branching ratio of the charged Higgs $H^+$, where $v_\nu=10$ MeV is assumed. Once the decay mode $H^+\to \ell^+ N$ is kinematically allowed, it becomes the dominant one, as long as the Yukawa coupling $y_{\ell N}\gtrsim10^{-4}$.

 \begin{figure}
 	\begin{center}
 		\includegraphics[width=0.45\linewidth]{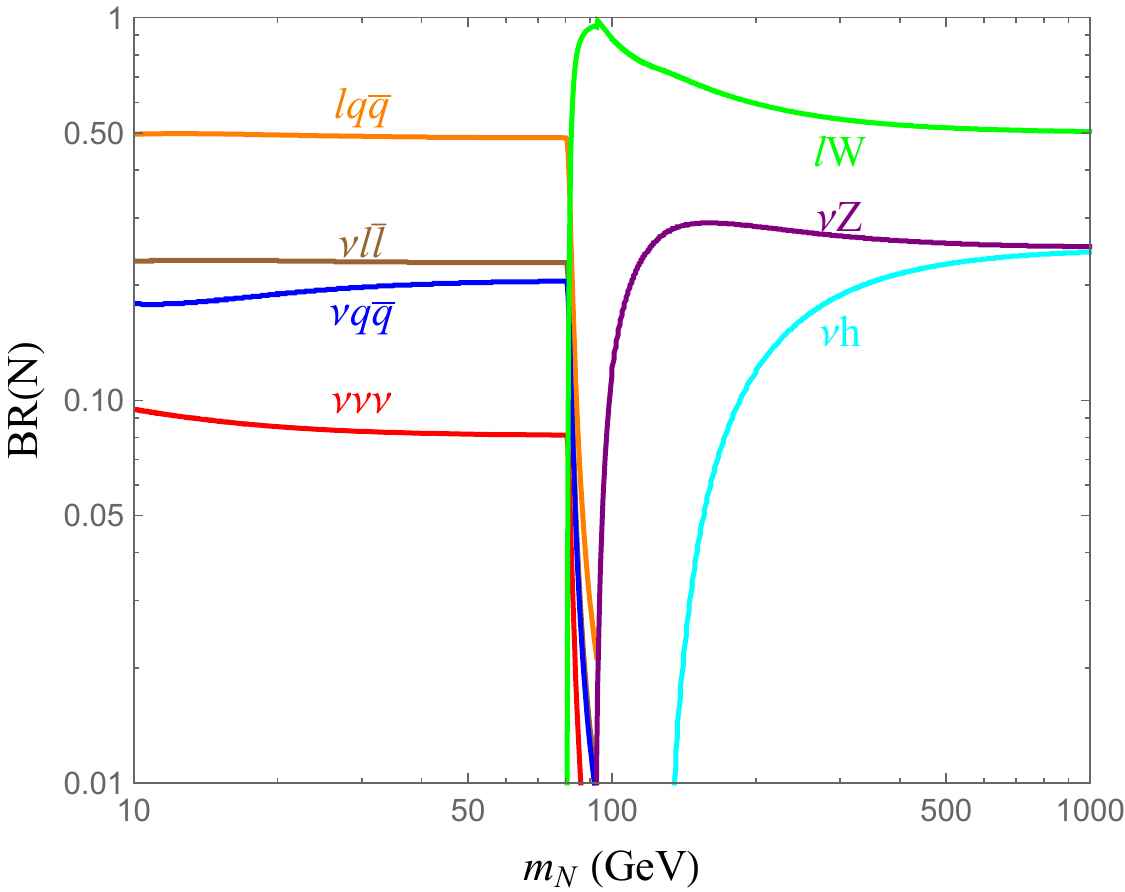}
 		\includegraphics[width=0.45\linewidth]{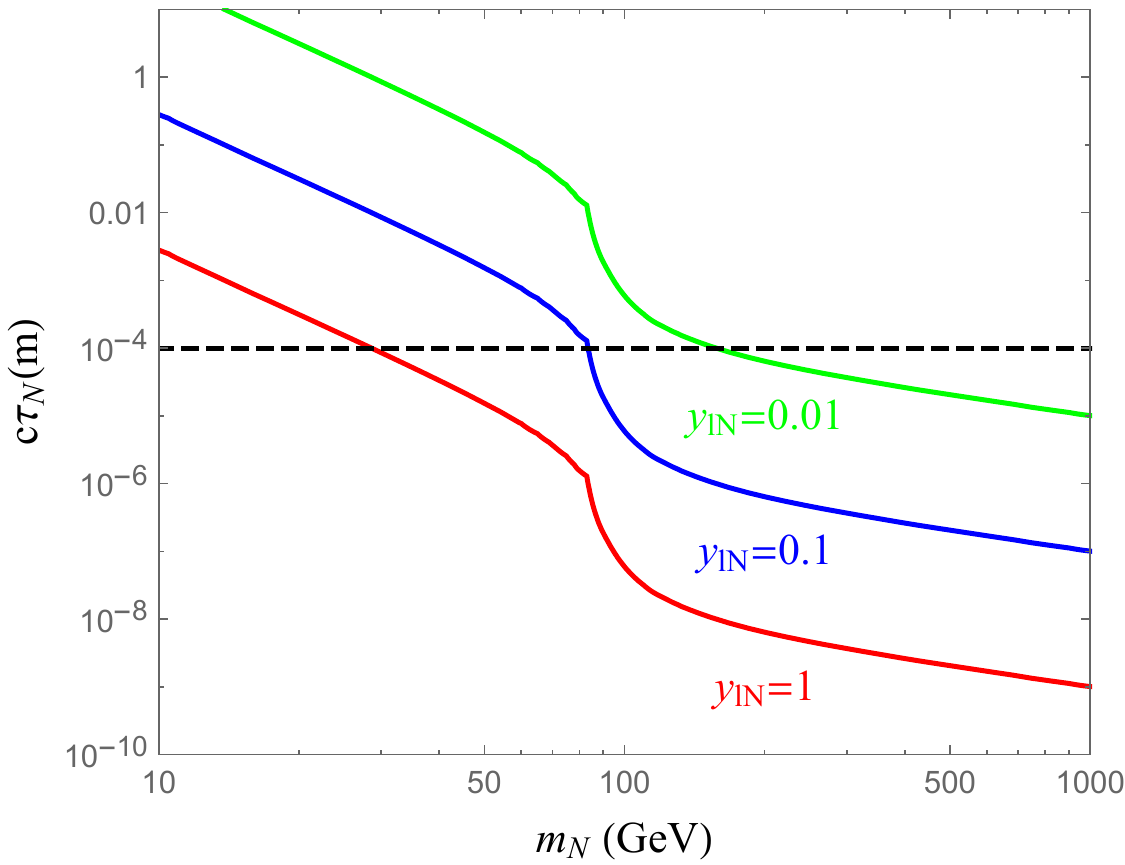}		
 	\end{center}
 	\caption{Branching ratio (left) and decay length $c\tau_N$ (right) of the heavy neutral lepton $N$. In the right panel, $v_\nu=10$~MeV is fixed. Below $c\tau_N=0.1$ mm, the heavy neutral lepton decays promptly inside the detector \cite{CMS:2024hik}.}
 	\label{fig2}
 \end{figure}

Above the $W$ boson threshold, the two-body decays of heavy neutral lepton through mixing with light neutrino are the dominant modes. The decay widths are 
 \begin{eqnarray}
 	\Gamma(N\to \ell^\pm W^\mp) &=& \frac{g^2}{64\pi} |V_{\ell N}|^2 \frac{m_N^3}{m_W^2}\left(1-\frac{m_W^2}{m_N^2}\right)^2\left(1+2\frac{m_W^2}{m_N^2}\right), \\
 	\Gamma(N\to \nu_\ell Z) &=& \frac{g^2}{128\pi} |V_{\ell N}|^2 \frac{m_N^3}{m_W^2}\left(1-\frac{m_Z^2}{m_N^2}\right)^2\left(1+2\frac{m_Z^2}{m_N^2}\right),\\
 	\Gamma(N\to \nu_\ell h) & =& \frac{g^2}{128\pi} |V_{\ell N}|^2 \frac{m_N^3}{m_W^2}\left(1-\frac{m_h^2}{m_N^2}\right)^2,
 \end{eqnarray}
where the mixing parameter $V_{\ell N}$ is determined by Equation \ref{VlN}, since  we take the Yukawa coupling $y_{\ell N}$ as input. When the heavy neutral lepton is lighter than the $W$ boson, the three-body decays become the dominant channels. In this paper, the branching ratios and decay widths of the heavy neutral lepton are numerically calculated by {\bf Madgraph5\_aMC@NLO} \cite{Alwall:2014hca}. The results are shown in Figure \ref{fig2}.
 
Lepton number violation signal is generated through the visible decay channel of heavy neutral lepton $N\to \ell^\pm W^{\mp(*)}\to \ell^\pm jj$, which is the dominant modes. It should be mentioned that due to the smallness of the VEV $v_\nu$ in Equation \ref{VlN}, the mixing parameter $V_{\ell N}$ is small even for relatively large Yukawa coupling $y_{\ell N}$, hence, the heavy neutral lepton might be long-lived. In the right panel of Figure \ref{fig2}, we also show the decay length $c\tau_N$ of the heavy neutral lepton. For the collider sensitive region $y_{\ell N}\gtrsim0.1$, we will consider $m_N>100$~GeV to make sure that the heavy neutral lepton decays promptly. Otherwise, the long-lived heavy neutral lepton would generate a displaced vertex signal \cite{Okada:2026evy}.

\section{Pair Production $\mu^+\mu^- \to NN$  }\label{SEC:Sig01}

\begin{figure}
	\begin{center}
		\includegraphics[width=0.30\linewidth]{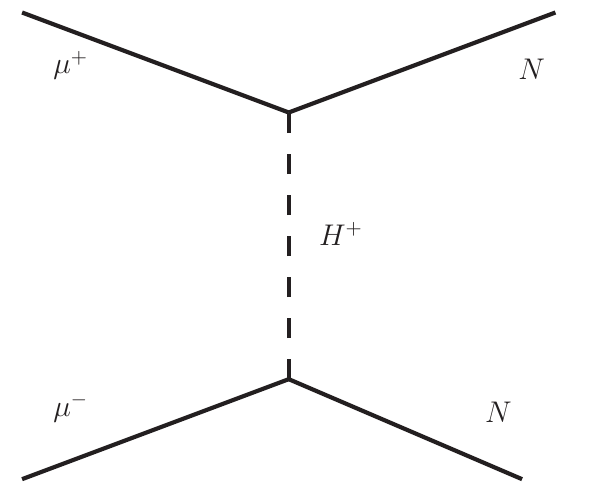}
        \includegraphics[width=0.30\linewidth]{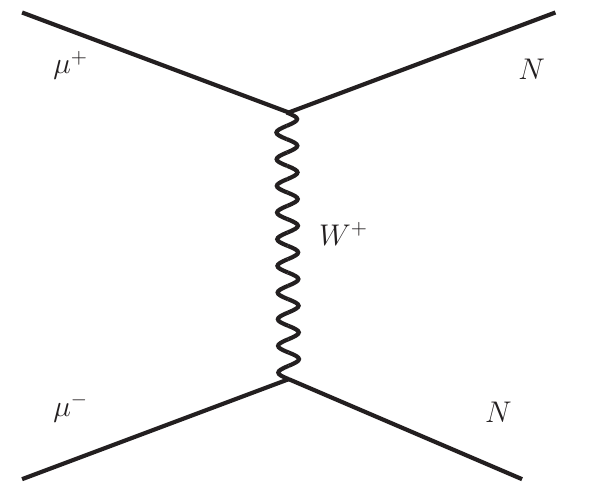}	
        \includegraphics[width=0.35\linewidth,height=0.26\linewidth]{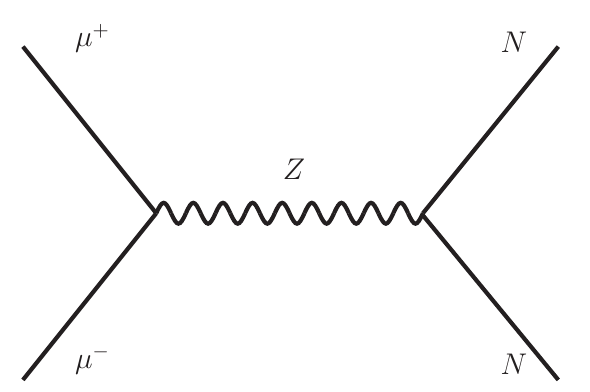}	
        \end{center}
	\caption{Feynman diagrams for the direct pair production of the heavy neutral lepton $\mu^+\mu^-\to NN$  at muon collider.}
	\label{fig3}
\end{figure}

We first study the process of heavy neutral lepton pair production at a muon collider.   Feynman diagrams for the $\mu^+\mu^-\to NN$ process are shown in Figure~\ref{fig3}. Contributions from the last two diagrams can be ignored, since they are suppressed by the small mixing parameter $V_{lN}=y_{lN} v_\nu /(\sqrt{2} m_N)\ll 1$ between the light and heavy neutrinos. Meanwhile, the $t$-channel charged Higgs exchange process is sensitive to the Yukawa coupling $y_{\mu N}$ in the fourth power. The analytical expression for the $t$-channel dominant production cross section is given by 
\begin{equation}
	\sigma(\mu^+\mu^-\to NN) = \frac{y_{\mu N}^4}{32\pi s} \Bigg[
	\frac{\beta}{2}
	\Bigg(1+
	\frac{(\mu_{N}^2-\mu_{H^\pm}^2)^2}{(\mu_{N}^2-\mu_{H^\pm}^2)^2+\mu_{H^\pm}^2}
	\Bigg) 
	-\left(\mu_N^2-\mu_{H^\pm}^2+\frac{\mu_N^2}{\Delta}\right)\ln\frac{\Delta+\beta}{\Delta-\beta}\Bigg],
\end{equation}
where $\beta=\sqrt{1-4m_N^2/s}$ , $\mu_{N}^2=m_N^2/s$, $\mu_{H^\pm}^2=m_{H^\pm}^2/s$, and $\Delta = 2(m_N^2-m_{H^\pm}^2)/s-1$.

\begin{figure}
	\begin{center}
		\includegraphics[width=0.45\linewidth]{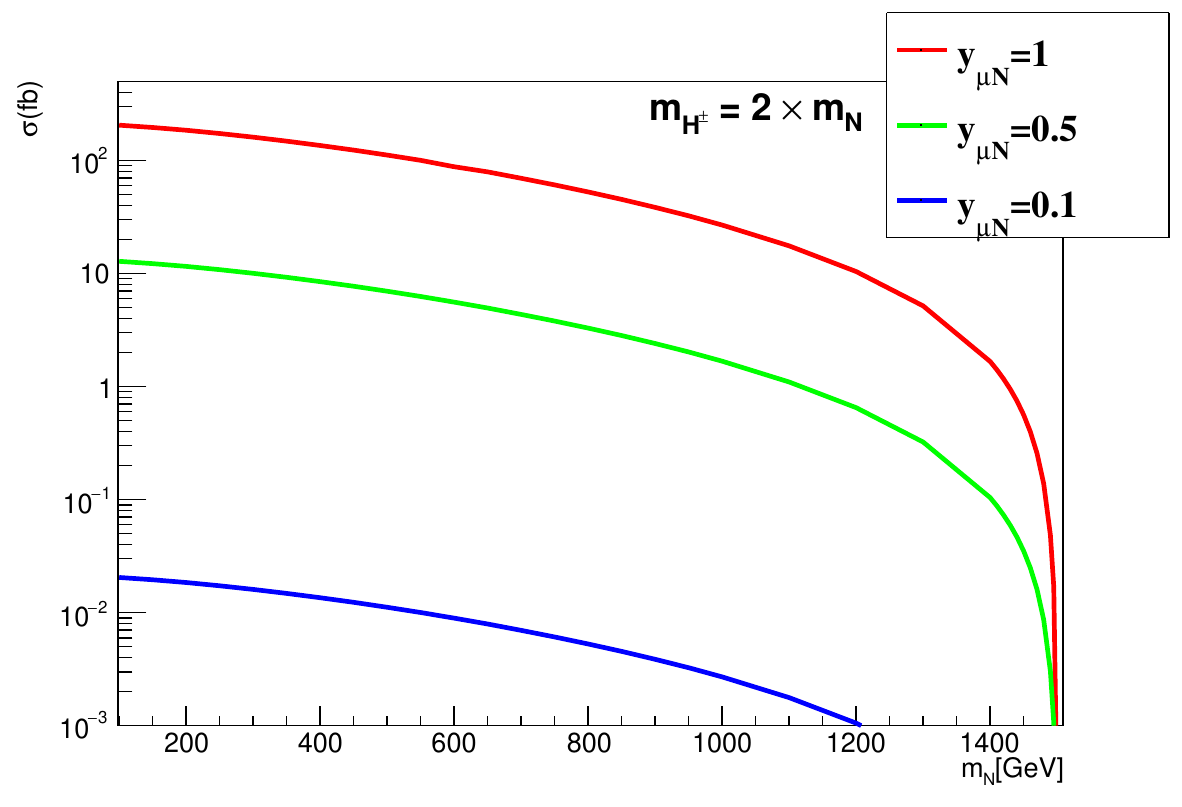}
		\includegraphics[width=0.45\linewidth]{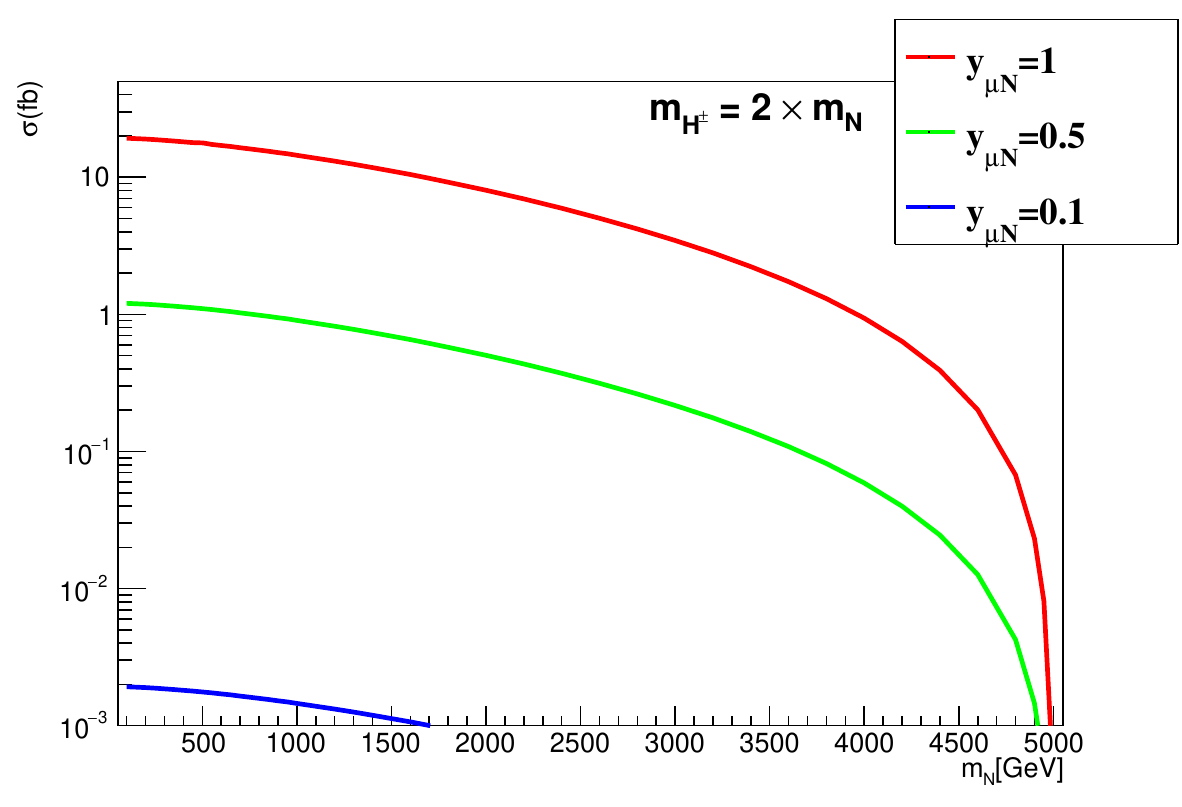}	
		\includegraphics[width=0.45\linewidth]{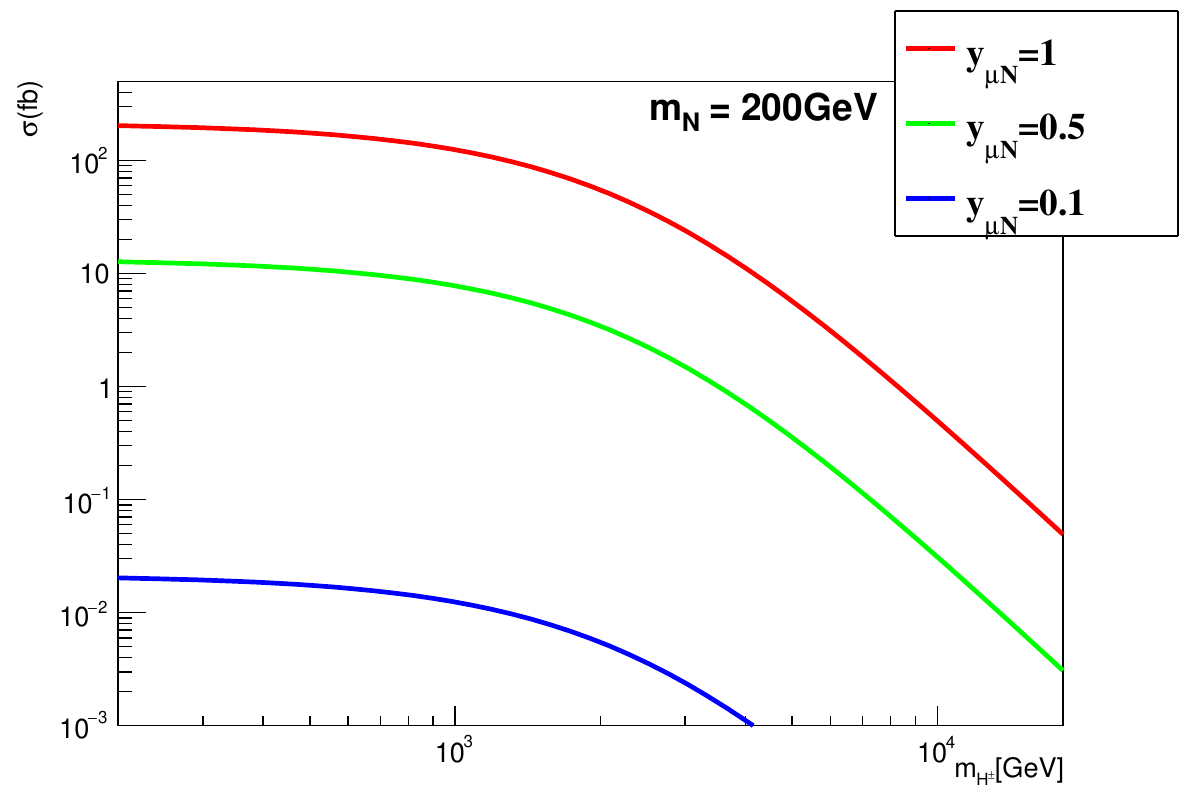}
		\includegraphics[width=0.45\linewidth]{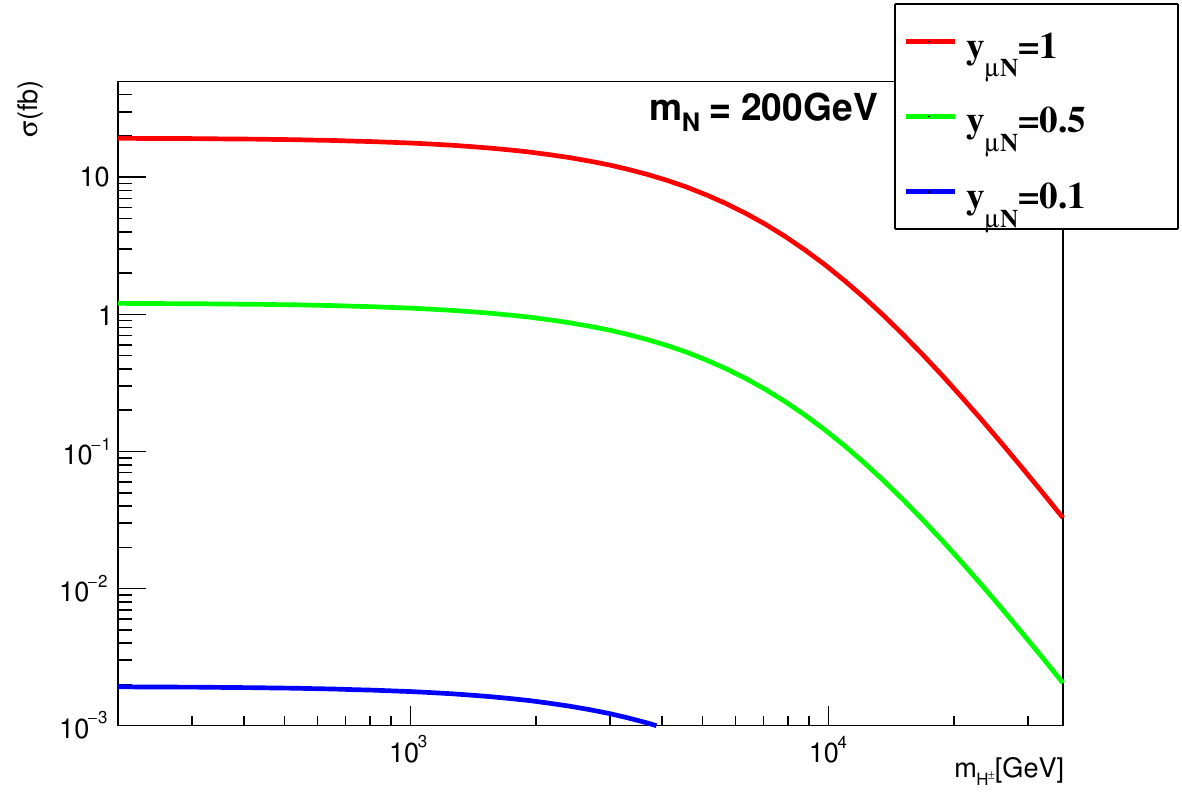}	
		\includegraphics[width=0.45\linewidth]{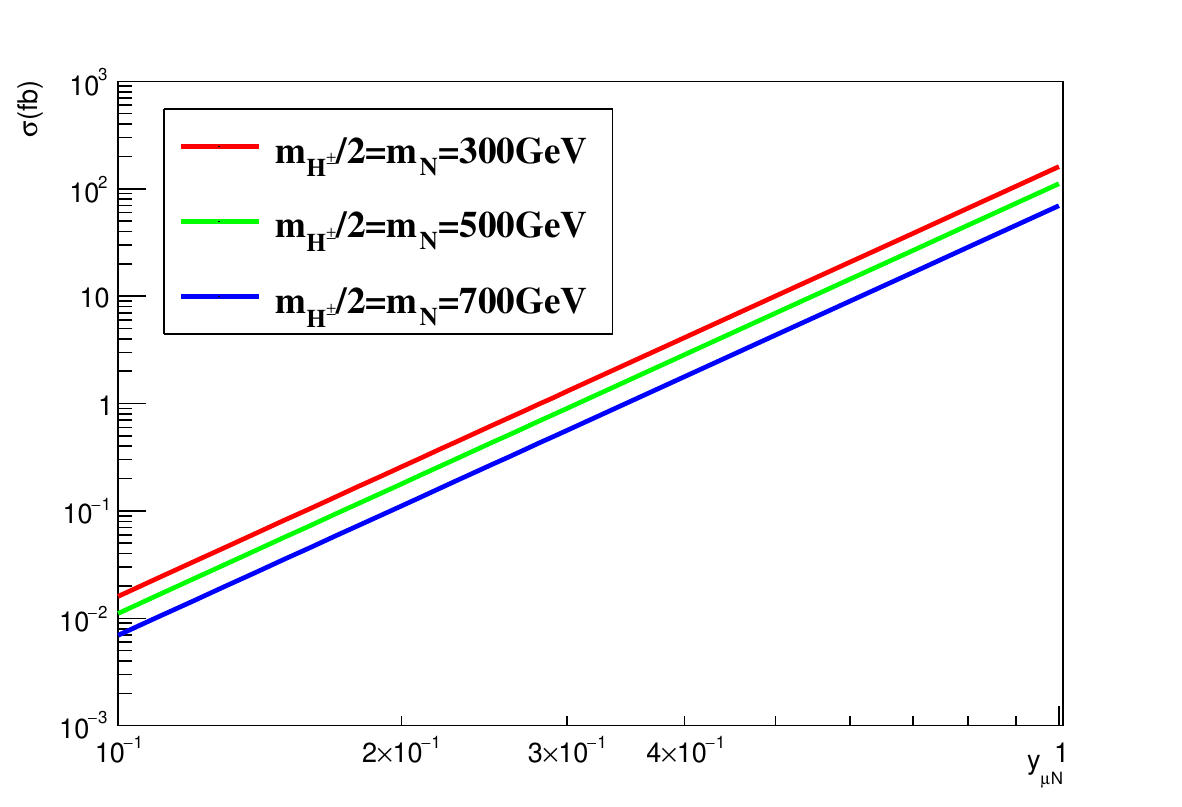}
		\includegraphics[width=0.45\linewidth]{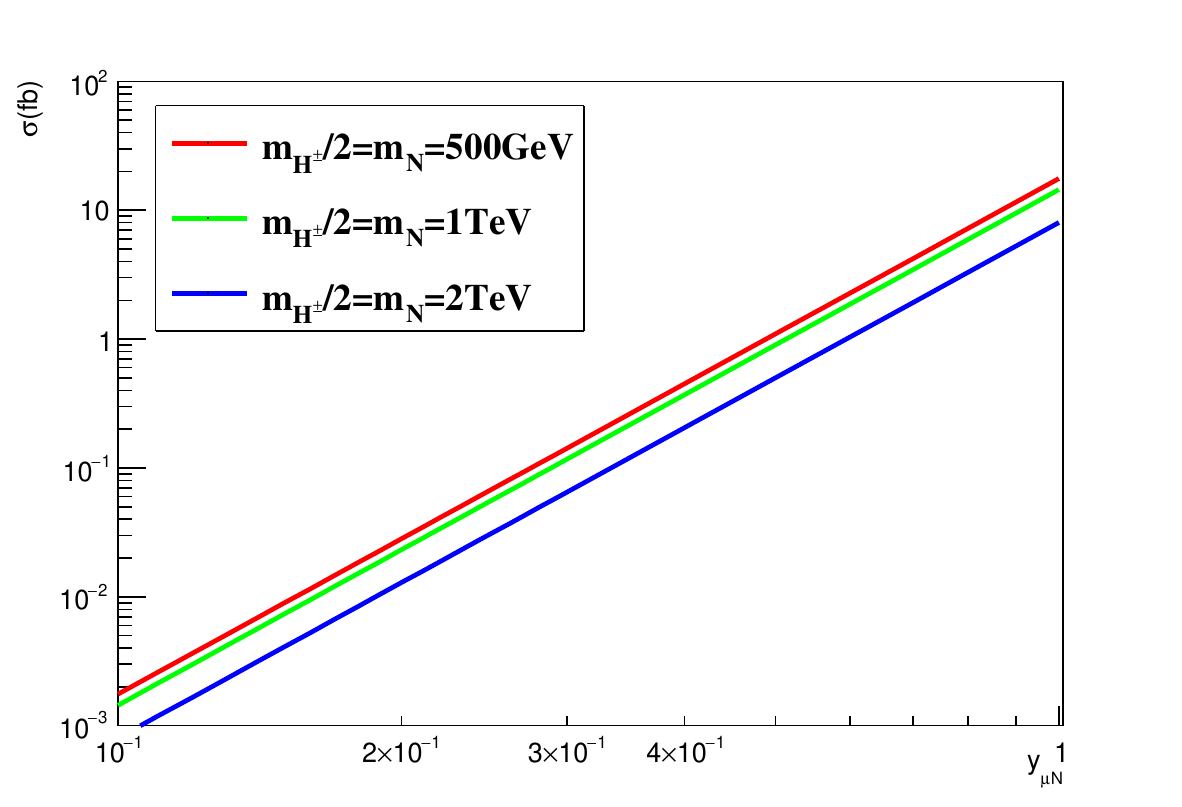}	
	\end{center}
	\caption{Cross section of the pair production $\mu^+\mu^-\to NN$ process at the $\sqrt{s}=3~\text{TeV}$ (left-panel) and $\sqrt{s}=10~\text{TeV}$ (right-panel) muon collider. In the first and second rows, the red, green, and blue lines correspond to $y_{\mu N}=1,0.5,0.1$, respectively. In the first row, we have fixed the mass relation $m_{H^\pm}=2m_N$. And we set $m_N=200$~GeV in the second row. In the third row, the red, green, and blue lines are the results for $m_{H^\pm}/2=m_N=$300 GeV, 500~GeV, and 700 GeV at 3 TeV, and $m_{H^\pm}/2=m_N=$500 GeV, 1000~GeV, and 2000 GeV at 10 TeV, respectively.  }
	\label{fig4}
\end{figure}

In Figure~\ref{fig4}, we show the cross sections of the $\mu^+\mu^-\to NN$ process at the $3~\text{TeV}$ and $10~\text{TeV}$ muon collider for thee benchmark scenarios. Typically, increasing the charged Higgs mass will lead to a smaller cross section of $\mu^+\mu^-\to NN$.  It should be mentioned that due to the $t$-channel contribution, the  cross section of the $\mu^+\mu^-\to NN$ process could increase with a larger heavy neutral lepton mass when the charged Higgs is lighter than the heavy neutral lepton \cite{Batra:2023mds}. Near the kinematic threshold, i.e., $m_N>1200$~GeV for the 3 TeV muon collider and $m_N>4000$~GeV for the 10 TeV muon collider, the cross sections decrease sharply with final-state phase-space suppression. Because the cross section is scaled as $y_{\mu N}^4$,  we may optimistically expect a potential to probe the $\mu^+\mu^-\to NN$ process when the Yukawa coupling $y_{\mu N}\gtrsim\mathcal{O}(0.1)$. On the other hand, increasing the collision energy leads to a smaller cross section, although the mass reach at the 10 TeV muon collider might be higher.

Meanwhile, since the charged Higgs appears in the $t$-channel, we might probe the region above the pair production threshold $m_{H^\pm}>\sqrt{s}/2$. Fixing $m_N=200$ GeV for illustration,  the sizable $t$-channel cross sections are nearly constants when $m_{H^\pm}\lesssim1$ TeV at the 3 TeV and $m_{H^\pm}\lesssim4$ TeV at the 10 TeV muon collider. When $y_{\mu N}=1$, the cross section is still larger than 0.1 fb for $m_{H^\pm}\sim 10$ TeV (25 TeV) at the 3~TeV (10 TeV) muon collider, which indicates that the collider reach of the charged Higgs mass could be much higher than the collision energy via this $\mu^+\mu^-\to NN$ process.

In this section, the fully lepton number violation signature after the cascade decay of the heavy neutral lepton is
\begin{equation}
\mu^+\mu^-\to NN\to \mu^\pm jj + \mu^\pm jj, 
\end{equation}
where we have assumed that the heavy neutral lepton $N$ couples exclusively with the muon flavor leptons by considering $|V_{\mu N}|\neq0$, and $|V_{e N}|=|V_{\tau N}|=0$. At the TeV scale muon collider, the dijets decay from the heavy neutral lepton could be highly boosted and could merge into one fat-jet $J$. Hence, the signature is further regarded as $\mu^\pm\mu^\pm JJ$.

The corresponding SM backgrounds are
\begin{align}
	{\mu^+}{\mu^-}&\rightarrow {\mu^+}{\mu^-}WW,\label{BG1}\\ 
	{\mu^+}{\mu^-}&\rightarrow \mu^{\pm}{\nu}WWW,\label{BG2}\\
	{\mu^+}{\mu^-}&\rightarrow{\mu^+}{\mu^-}WWZ.\label{BG3}
\end{align}
As we focus on the same-sign dilepton signature, contributions from the ${\mu^+}{\mu^-}\rightarrow {\mu^+}{\mu^-}WW$ and ${\mu^+}{\mu^-}\rightarrow{\mu^+}{\mu^-}WWZ$ are significantly suppressed by the ${\mu^+}{\mu^-}$ directly generated in the final state. The largest background stems from the ${\mu^+}{\mu^-}\rightarrow \mu^{\pm}{\nu}WWW$ process. It can compose a fake lepton number violation signature with the leptonic decay of one $W$ boson, which carries the same charge as the final state muon, while the other two $W$ bosons decay into jets.

\begin{figure}
	\begin{center}
		\includegraphics[width=0.45\linewidth]{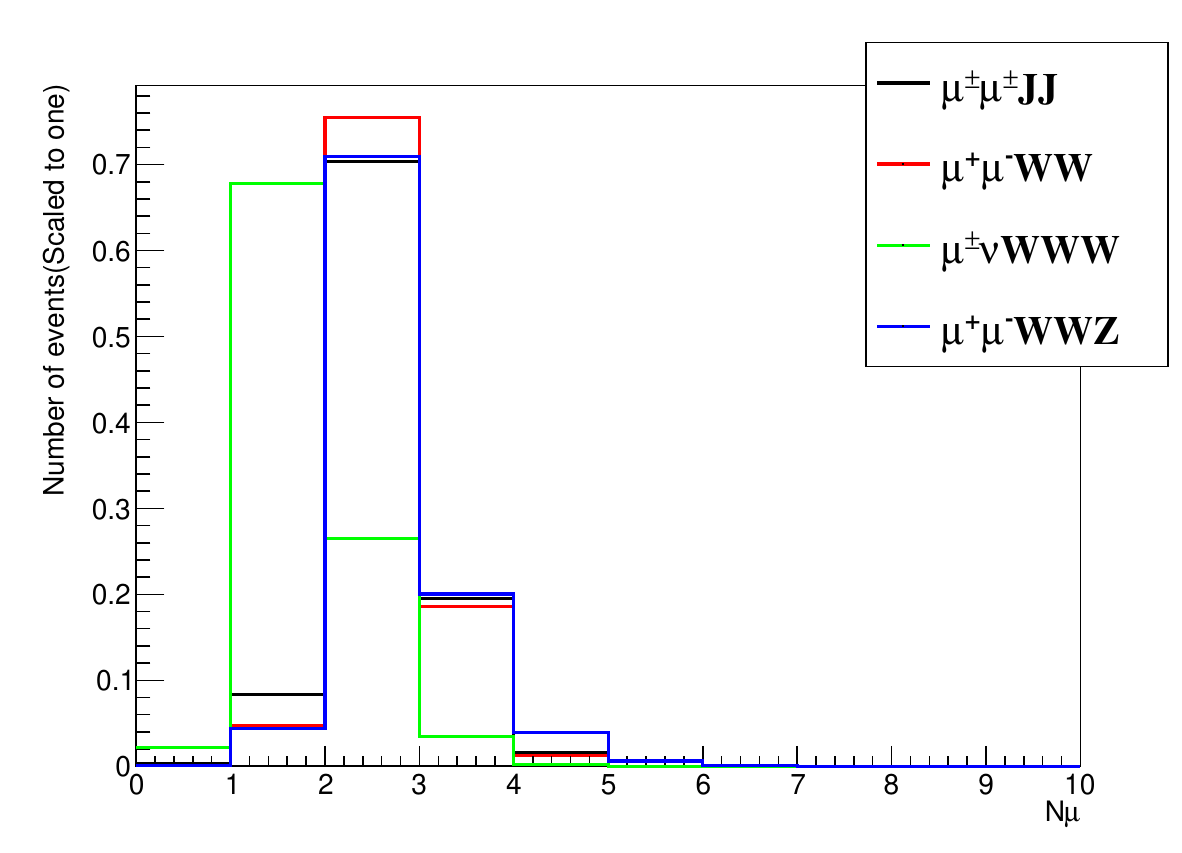}
		\includegraphics[width=0.45\linewidth]{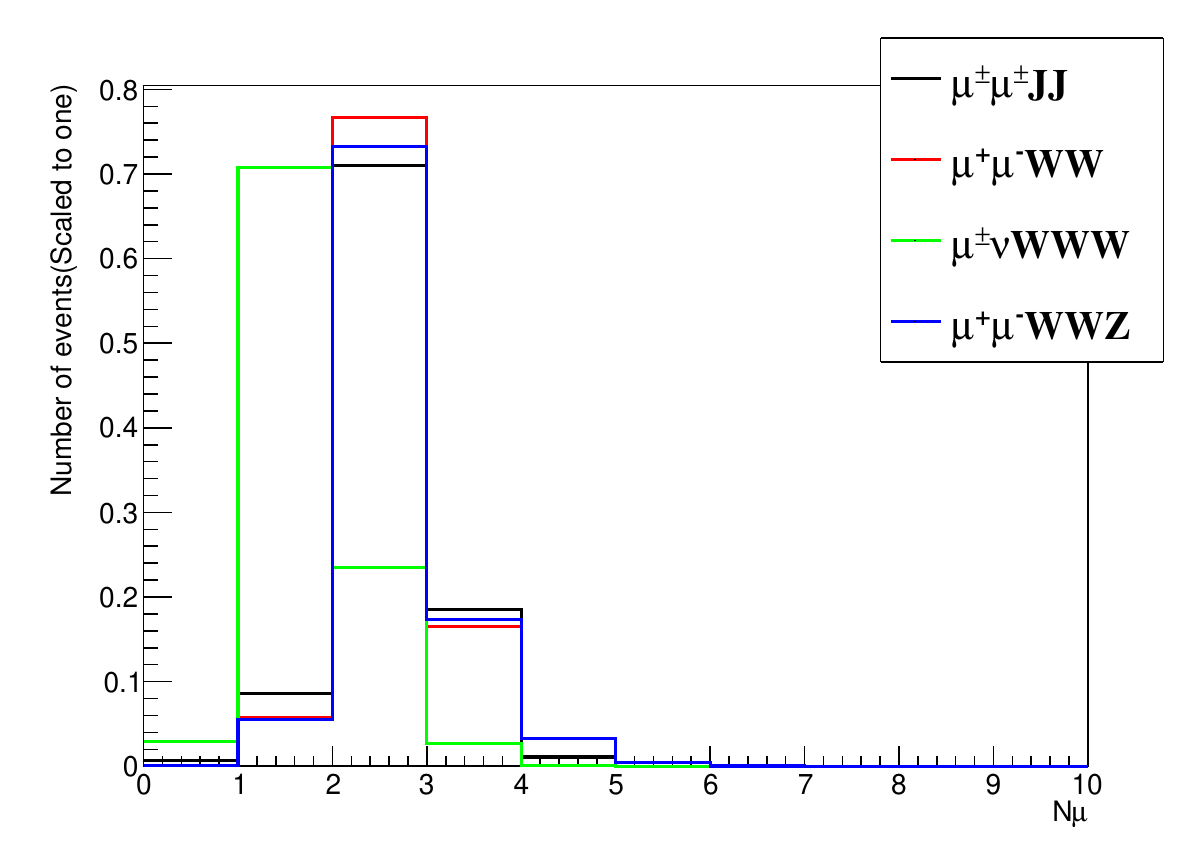}
		\includegraphics[width=0.45\linewidth]{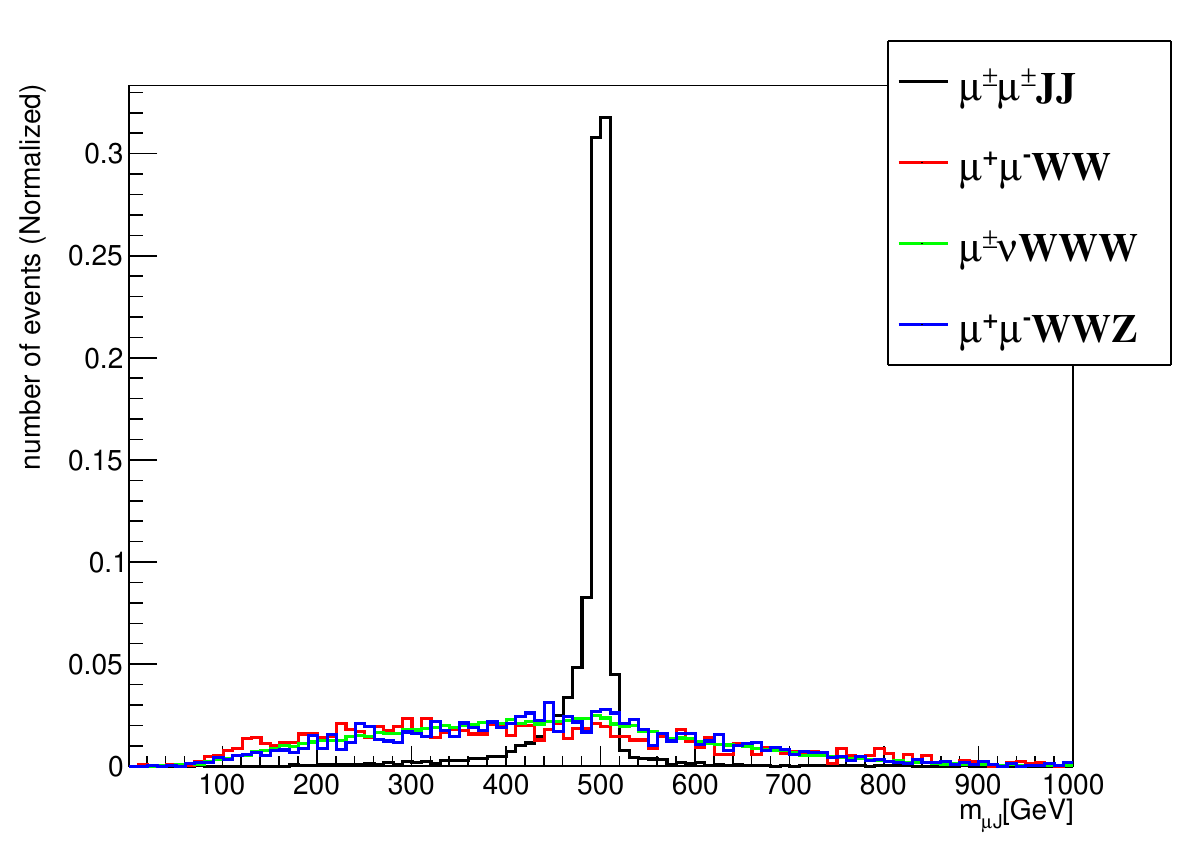}
		\includegraphics[width=0.45\linewidth]{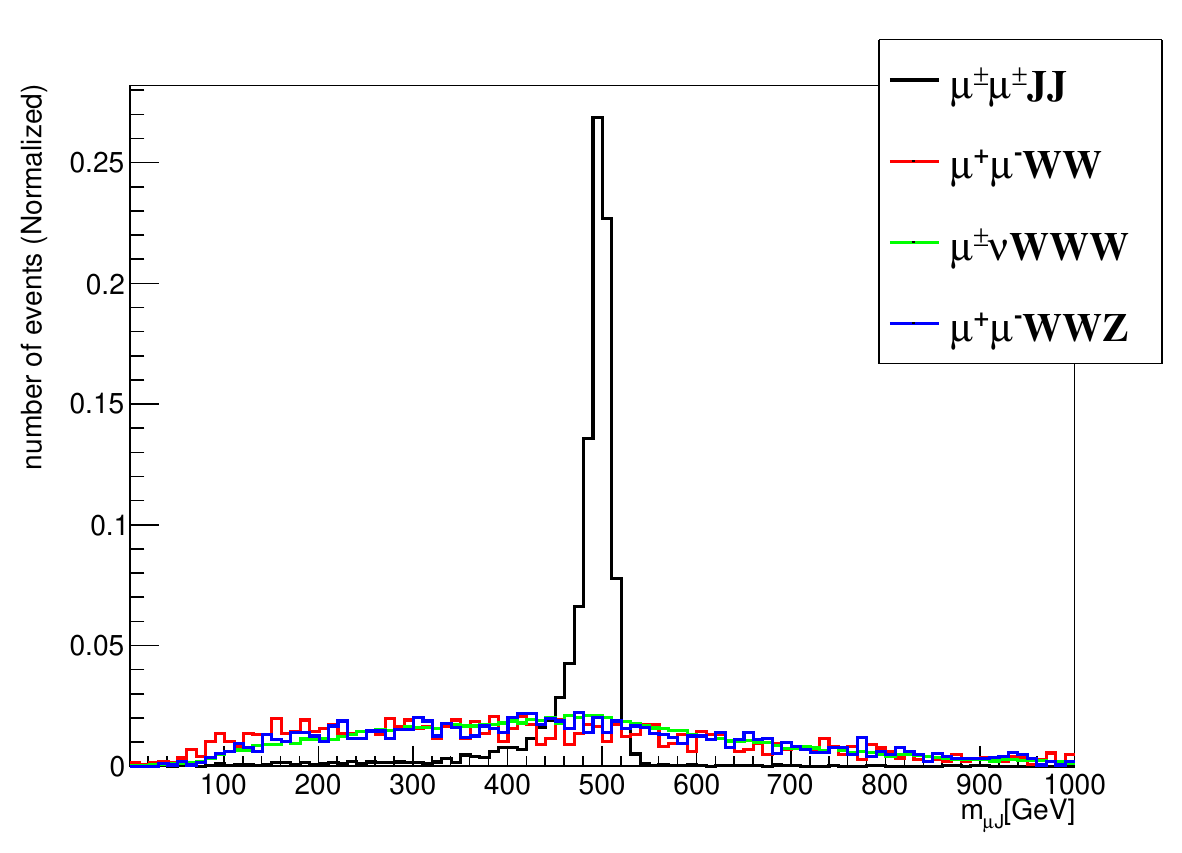}
		\includegraphics[width=0.45\linewidth]{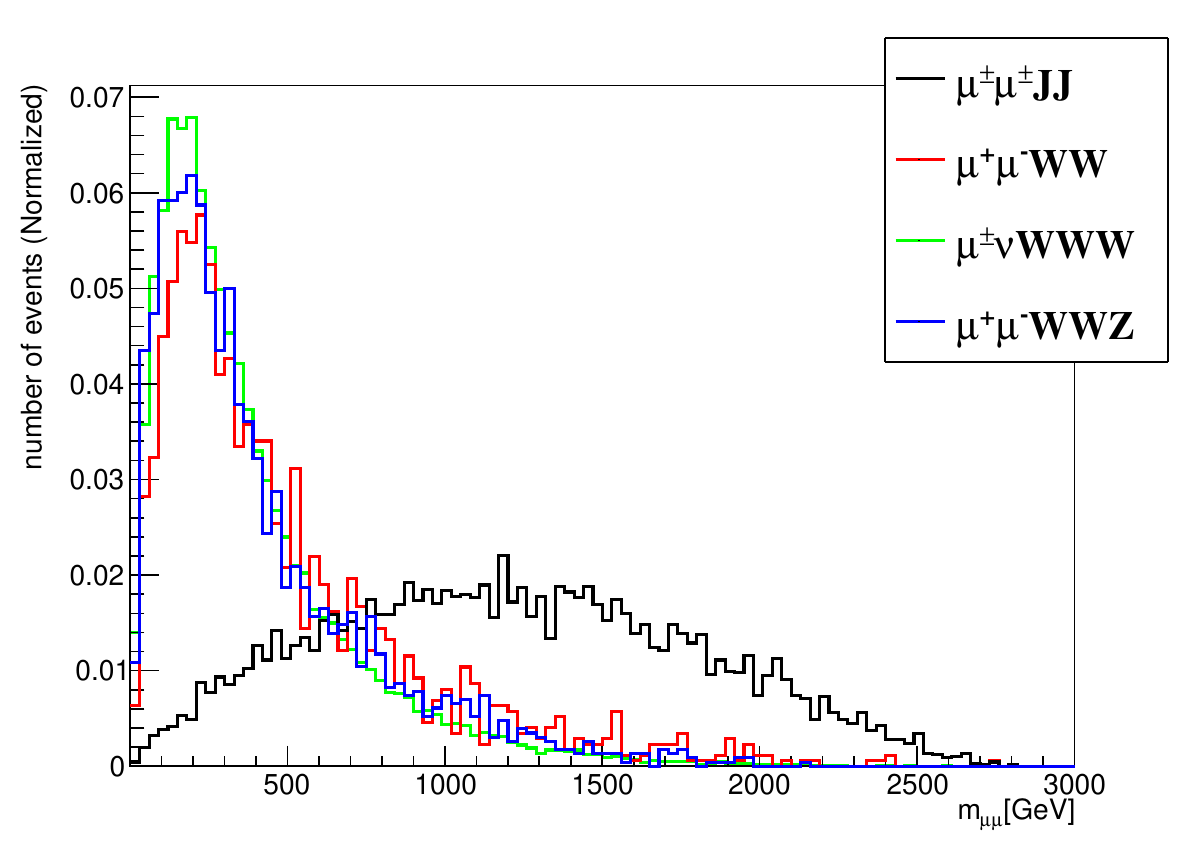}
		\includegraphics[width=0.45\linewidth]{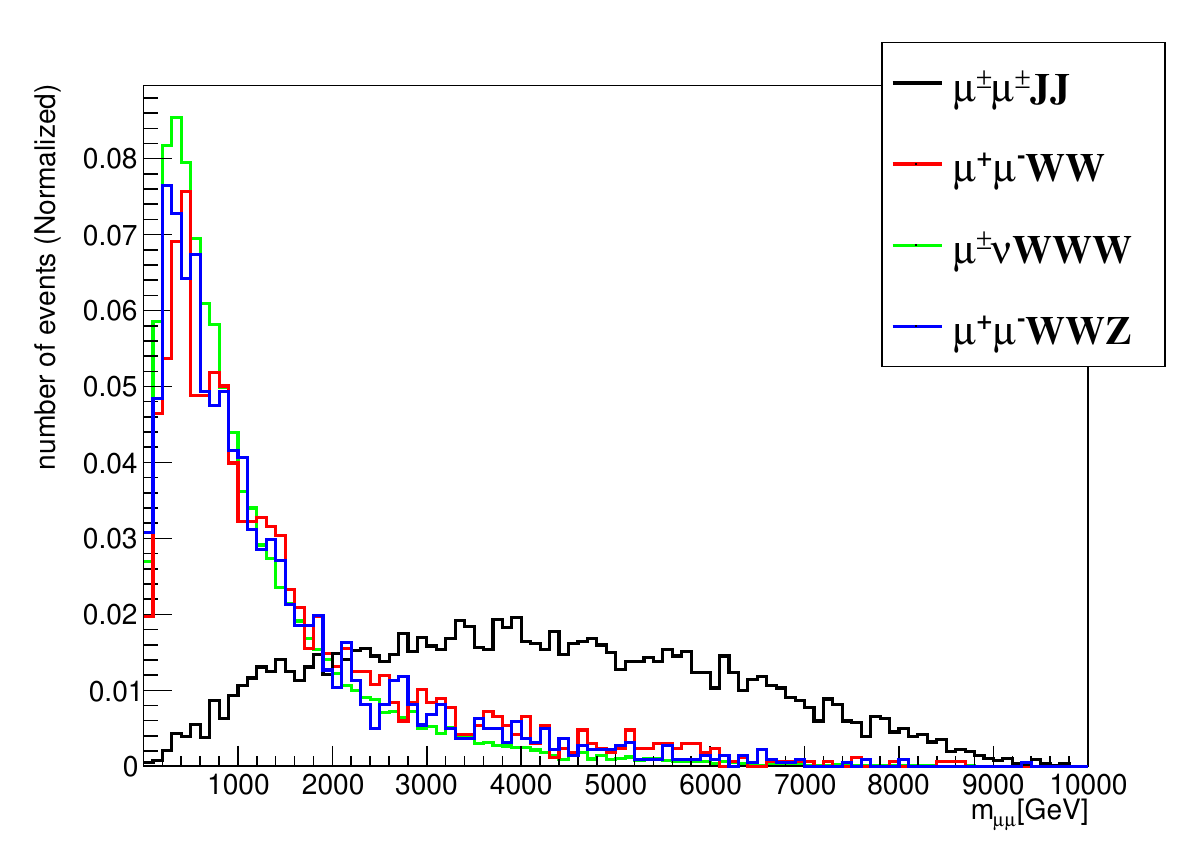}
	\end{center}
	\caption{Normalized distribution of number of muons $N(\mu)$ (first row) , the reconstructed heavy neutral lepton mass $m_{\mu J}$ (second row) and invariant mass of the two same-sign muons $m_{\mu\mu}$ (third row) for the $\mu^\pm\mu^\pm JJ$ signal and corresponding backgrounds at the 3 TeV (left-panel) and 10 TeV (right-panel) muon collider. Benchmark point is set to $m_{N}=500$~GeV and $m_{H^\pm}=1000$ GeV.}
	\label{fig5}
\end{figure}

To find the promising region of the $\mu^\pm\mu^\pm JJ$ signature at the muon collider, we perform the simulation as follows. First, we use the {\bf FeynRules} package \cite{Arun:2022ecj} to implement the model of $\nu 2$HDM. Then, we use {\bf Madgraph5\_aMC@NLO} \cite{Alwall:2014hca} to generate the leading order signal and background events at the parton level. After this, {\bf Pythia8} \cite{Sjostrand:2014zea} is used to do the parton showering and hadronization. The detector simulation is performed by {\bf Delphes3} \cite{deFavereau:2013fsa} with the corresponding muon collider card. The fat-jets are reconstructed  using the Valencia algorithm \cite{Boronat:2014hva} with $R=1.2$.

Using the default set of {\bf Madgraph5\_aMC@NLO} \cite{Alwall:2014hca} and {\bf Delphes3} \cite{deFavereau:2013fsa} on the transverse momentum and pseudorapidity of the muons and the fat-jets, the pre-selection cuts  are applied as following
	\begin{equation}
		P_T(\mu)>10~ {\rm{GeV}}, P_T(J)>50 ~\text{GeV}, |\eta(\mu)|<2.5, |\eta(J)|<2.5.
		\label{pre}
	\end{equation}
After the pre-selection, the total cross section of the backgrounds is about 34 (25) fb at the 3 (10) TeV muon collider. Hence, further selection cuts are required. In Figure~\ref{fig5}, we show the normalized distribution of number of muons $N(\mu)$, reconstructed heavy neutral lepton mass $m_{\mu J}$ and the invariant mass of the two same-sign muons  $m_{\mu\mu}$, both for the signal and corresponding background processes at the 3 TeV and 10 TeV muon collider. Based on this, several cuts are applied to suppress backgrounds. With different characteristics, we have separated them into three parts as cuts-1, cuts-2 and cuts-3.

In cuts-1, we require exactly two same-sign muons in the final states to acquire the lepton number violation signature
 \begin{equation}
 	N(\mu^\pm)=2.
 \end{equation}

\begin{table}
	\centering
	\begin{tabular}{c | c | c | c | c | c}
		\hline
		\hline
		\multicolumn{2}{c|}{$\sigma$ (fb)} & $\mu^\pm\mu^\pm JJ$ & $\mu^+\mu^- WW$ & $\mu^{\pm}\nu WWW$ & $\mu^+\mu^- WWZ$ \\
		\hline
		\multirow{6}{*}{3 TeV} & pre-selection &23.51   &28.03 &5.26  &0.84 \\
		\cline{2-6}
		& cuts-1        &16.50       &$1.42\times10^{-1}$       &$4.08\times10^{-1}$        &$4.36\times10^{-3}$       \\
		\cline{2-6}
		& cuts-2        &15.99      &$9.59\times10^{-2}$       &$3.69\times10^{-1}$        &$3.95\times10^{-3}$       \\
		\cline{2-6}
		& cuts-3        &13.14       &$1.10\times10^{-2}$       &$3.82\times10^{-2}$        &$5.38\times10^{-4}$       \\
		\cline{2-6}
		& significance  &346.84        & \multicolumn{2}{c|}{total backgrounds} &$4.97\times10^{-2}$       \\
		\cline{2-6}
		&\multicolumn{2}{c|}{5$\sigma$ luminosity} &	\multicolumn{3}{c}{2.98} \\
		\hline
		\hline
		
		\multirow{5}{*}{10 TeV} & pre-selection & 3.71   & 13.03 & 10.59 & 1.26 \\
		\cline{2-6}
		& cuts-1        &2.59       &$6.24\times10^{-2}$       &$6.34\times10^{-1}$        &$6.15\times10^{-3}$       \\
		\cline{2-6}
		& cuts-2        &2.55       &$4.26\times10^{-2}$       &$5.79\times10^{-1}$        &$5.23\times10^{-3}$       \\
		\cline{2-6}
		& cuts-3        &2.03       &$2.50\times10^{-3}$       &$2.57\times10^{-2}$        &$2.93\times10^{-4}$       \\
		\cline{2-6}
		& significance  &362.42       & \multicolumn{2}{c|}{total backgrounds} &$2.85\times10^{-2}$       \\
		\cline{2-6}
		&\multicolumn{2}{c|}{5$\sigma$ luminosity} &	\multicolumn{3}{c}{43.65} \\
		\hline
		\hline
	\end{tabular}
	\caption{Cut flow table for the $NN\to \mu^\pm\mu^\pm J J$ signature and the three background processes at the 3 TeV and 10 TeV muon collider. Benchmark point is set to $m_{N}=500$ GeV , $m_{H^\pm}=1000$ GeV and $y_{\mu N}=1$. The significance is calculated with an integrated luminosity of 1 (10) ab$^{-1}$ at the 3 (10) TeV muon collider. }
	\label{Tab01}
\end{table}

As shown in Table \ref{Tab01}, after the selection cut of two same-sign muons, the backgrounds are already much smaller than the signal. The efficient cuts-1 indicates that the same-sign two muon events for the SM background processes at the muon collider are rare. So to preserve more signal events, in cuts-2  we simply require at least one fat-jet in the final states,  
\begin{equation}
	N(J)\geq 1.
\end{equation}

Since the fat-jets $J$ in the signature come from the heavy neutral lepton, we then seek cuts from the reconstructed invariant mass of the fat-jet and muon $m_{\mu J}$. As clearly shown in the second row of Figure~\ref{fig5}, there is a peak at $m_{\mu J}=500$ GeV, which corresponds to the mass of the heavy neutral lepton $m_{N}=500$~GeV.  Then from the third row of Figure~\ref{fig5}, we notice that the signal process has a larger $m_{\mu\mu}$ than the backgrounds. Based on this, in cuts-3 we have set
\begin{equation}
	0.8m_N<m_{\mu J}<1.2m_N, m_{\mu\mu}>500~(2000)\text{GeV},
\end{equation}
where the $m_{\mu\mu}>500(2000)~\text{GeV}$ cut is for the 3 (10) TeV muon collider, respectively. After the full selection cuts, the significance is calculated by using the algorithm  as \cite{Cowan:2010js} 
\begin{align}
	S=\sqrt{2\left[(N_S+N_B)\log\left(1+\frac{N_S}{N_B}\right)-N_S\right]},
\end{align}
where $N_S$ and $N_B$ are the event numbers of signal and backgrounds respectively.

\begin{figure}
	\begin{center}
		\includegraphics[width=0.45\linewidth]{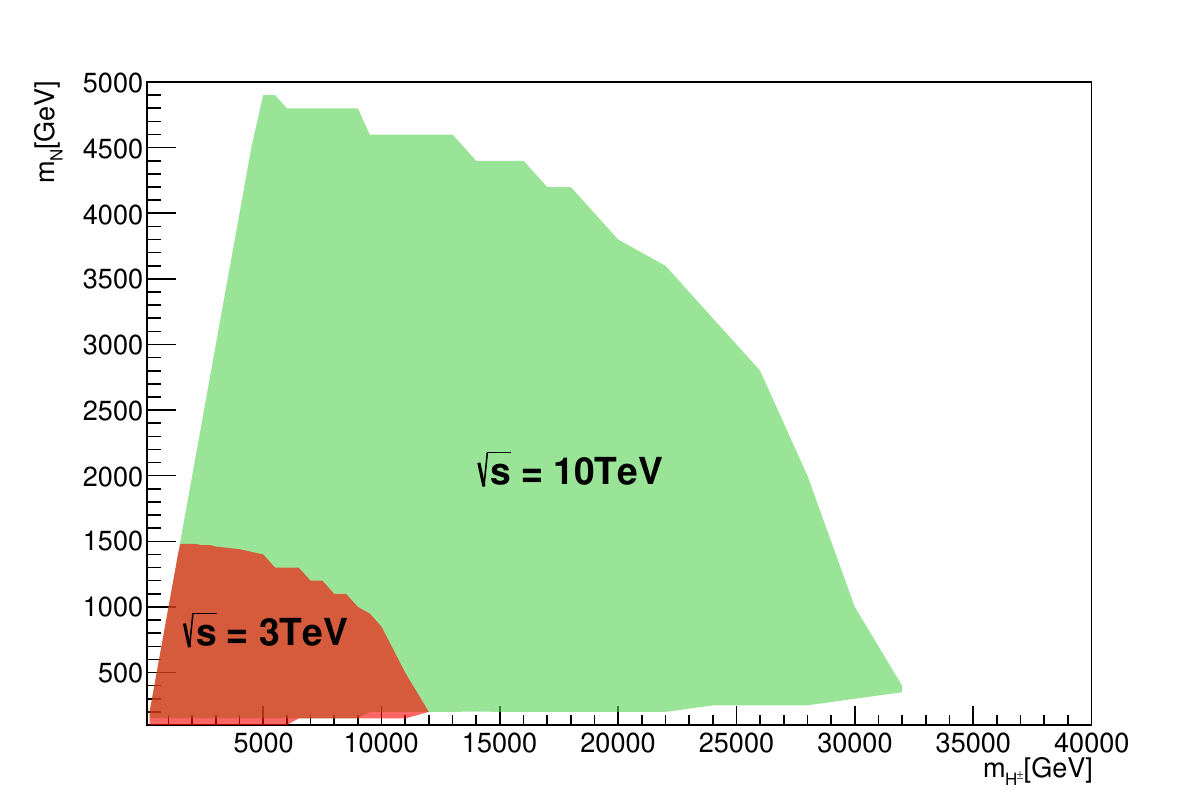}
		\includegraphics[width=0.45\linewidth]{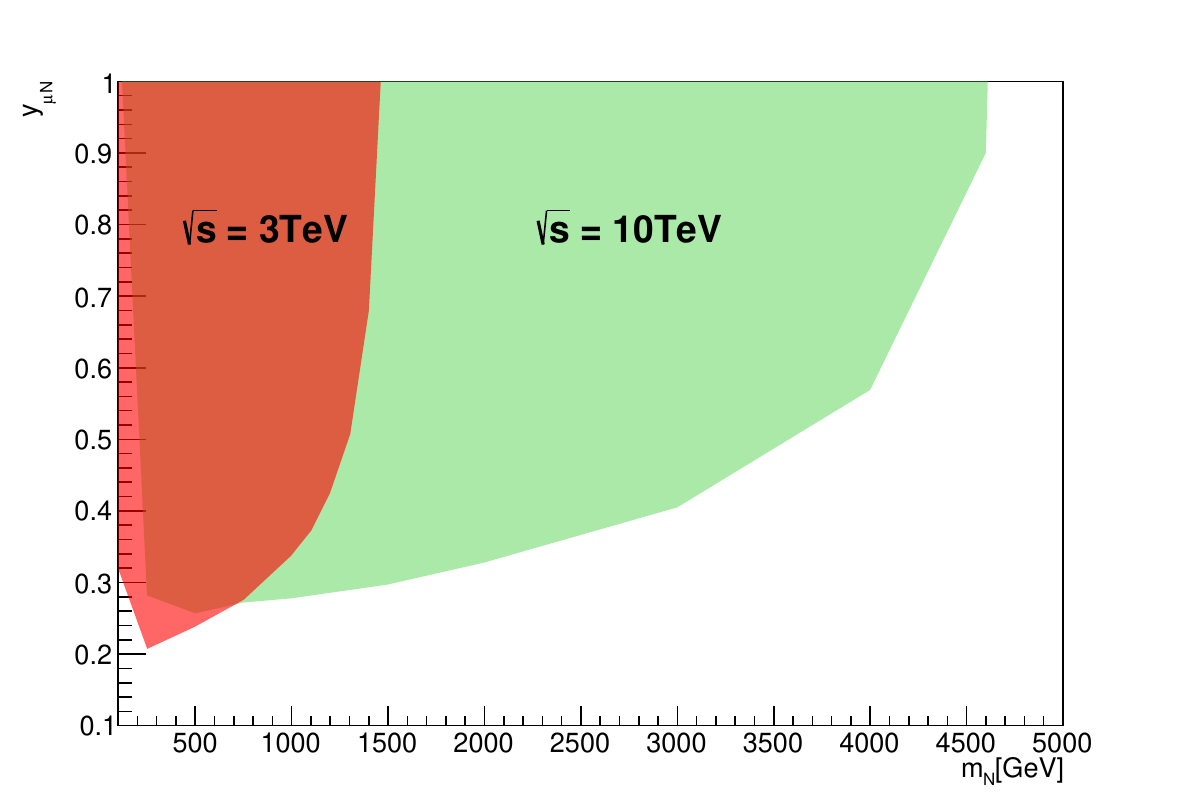}
	\end{center}
	\caption{The 5$\sigma$ discovery reach of the $\mu^\pm\mu^\pm J J$ signature at the 3~TeV (red region) and 10 TeV (green region) muon collider, with integrated luminosity of $1~\text{ab}^{-1}$ and $10~\text{ab}^{-1}$, respectively. In the left panel we have set $y_{\mu N}=1$, and in the right panel we have fixed the mass relation $m_{H^{\pm}}=2m_N$.}
	\label{fig6}
\end{figure}

In Table \ref{Tab01}, we summarize the cut flow of the $NN\to\mu^\pm\mu^\pm J J$ signature and the three dominant SM backgrounds at the 3 TeV and 10 TeV muon collider.  After all the selection cuts, the cross section of the $\mu^\pm\mu^\pm J J$ signature at the 3 TeV muon collider is 13.14 fb for the benchmark point, while the total cross section for the SM backgrounds is $4.97\times10^{-2}$ fb. With $1~\text{ab}^{-1}$ data, the corresponding significance is 364.84, and to reach the 5$\sigma$ discovery limit, the required luminosity is 2.98 fb. At the 10 TeV muon collider, the cross section for the $\mu^\pm\mu^\pm J J$ signature is 2.03 fb, which is smaller than it at the 3 TeV muon collider. Therefore, a higher luminosity, i.e., 43.65 fb, is required at the 10 TeV muon collider to reach the 5$\sigma$ discovery. But with much higher integrated luminosity, the final significance at the 10 TeV muon collider is larger than that of the 3 TeV one.

Based on the analysis of the benchmark point, we explore the 5$\sigma$ discovery reach of the $NN\to \mu^\pm\mu^\pm J J$ signature at the 3 TeV  and 10 TeV muon collider. The results are shown in Figure~\ref{fig6}, which is sensitive to the three parameters $m_N$, $m_{H^\pm}$ and $y_{\mu N}$. Because the charged Higgs appears in the $t$-channel, the muon collider is promising for the parameter space above the pair production threshold $m_{H^\pm}>\sqrt{s}/2$. At the 3 TeV muon collider with $1~\text{ab}^{-1}$ data, the 5$\sigma$ sensitive region is $m_N<1480$ GeV and $m_{H^\pm}<12$ TeV when $y_{\mu N}=1$. Then at the 10 TeV muon collider with $10~\text{ab}^{-1}$ data, the discovery region is extended to  $m_N<4900$ GeV and $m_{H^\pm}<32$ TeV. The maximum $m_N$ reach appears around the threshold region with $m_N\lesssim m_{H^\pm}\sim \sqrt{s}/2$, meanwhile, the upper reach of $m_N$ decreases as $m_{H^\pm}$ increases when above this threshold. It should be mentioned that when $m_N$ is small enough, the muons from the boosted $N$ decay usually do not well spread from the jets but merge into the fat-jets, hence, there is a low significance region appears when $m_N<150$ GeV for the 3 TeV muon collider result and $m_N<300$~GeV for the 10~TeV muon collider result.  For a fixed mass ratio of $m_{H^{\pm}}=2m_N$, the promising region is $y_{\mu N}>0.21$ and $m_N<1460$ GeV at the 3 TeV muon collider and $y_{\mu N}>0.26$ and $m_N<4610$ GeV at the 10~TeV muon collider. We report that the 3 TeV stage is more promising to probe the region below $m_N\lesssim300$ GeV, due to the low signal efficiency of the 10 TeV stage for such light $m_N$.

\section{Associated Production  $\mu^+\mu^-\to \mu^\pm H^\mp N$}\label{SEC:Sig02}

\begin{figure}
	\begin{center}
		\includegraphics[width=0.3\linewidth]{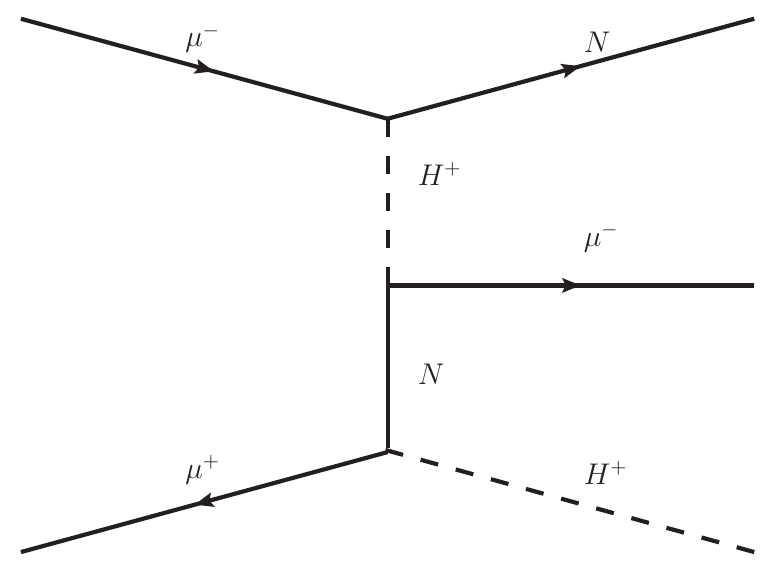}
		\includegraphics[width=0.3\linewidth]{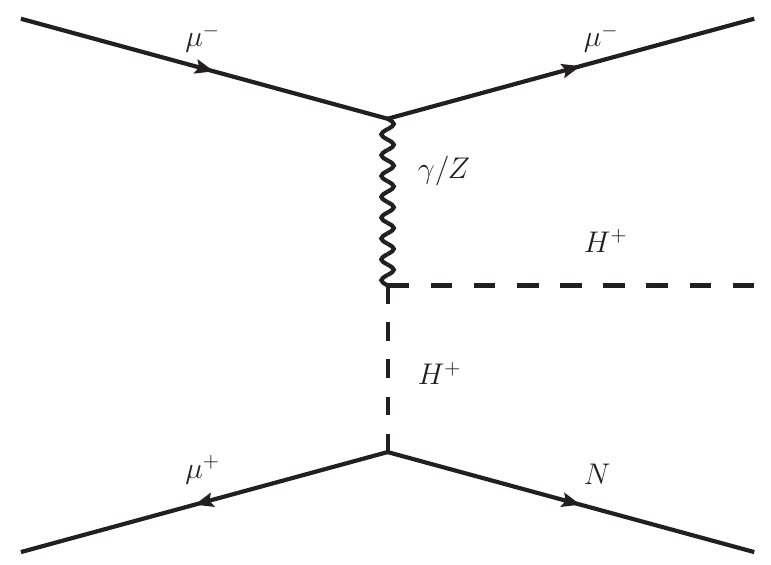}
		\includegraphics[width=0.3\linewidth]{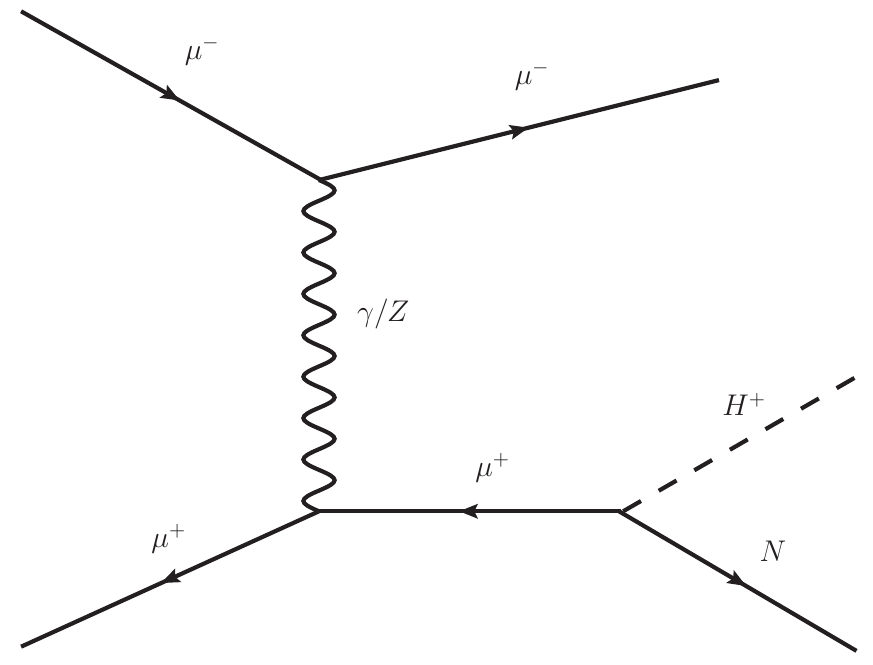}
	\end{center}
	\caption{Feynman diagrams for the associated production $\mu^+\mu^-\to \mu^\pm H^\mp N$ at muon collider. }
	\label{fig7}
\end{figure}

In this section, we study the associated production process $\mu^+\mu^-\to \mu^\pm H^\mp N$. In Figure~\ref{fig7}, we show three representative Feynman diagrams of the $\mu^+\mu^-\to \mu^\pm H^\mp N$ process. The first diagram is totally determined by the new Yukawa coupling, hence the corresponding amplitude is proportional to the third power of $y_{\mu N}$. The latter two diagrams also involve the gauge coupling, whose amplitudes are proportional to $y_{\mu N}$.

\begin{figure}
	\begin{center}
		\includegraphics[width=0.45\linewidth]{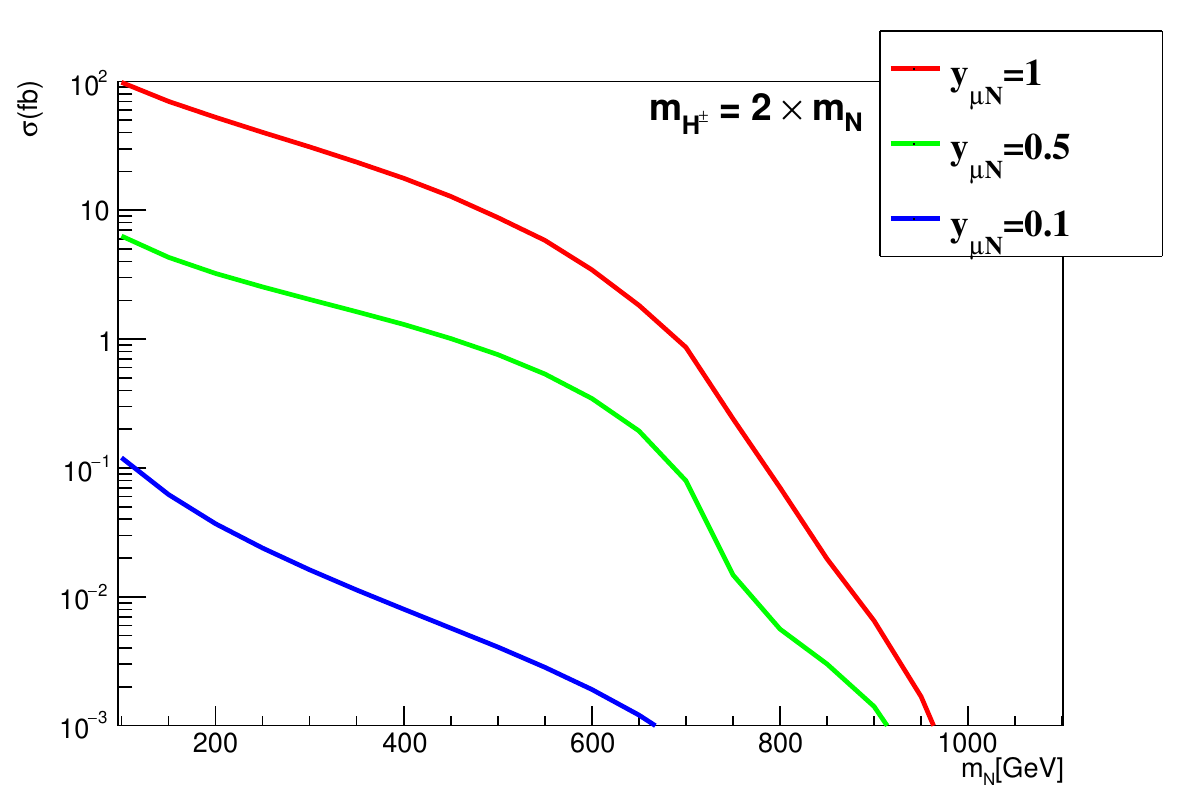}
		\includegraphics[width=0.45\linewidth]{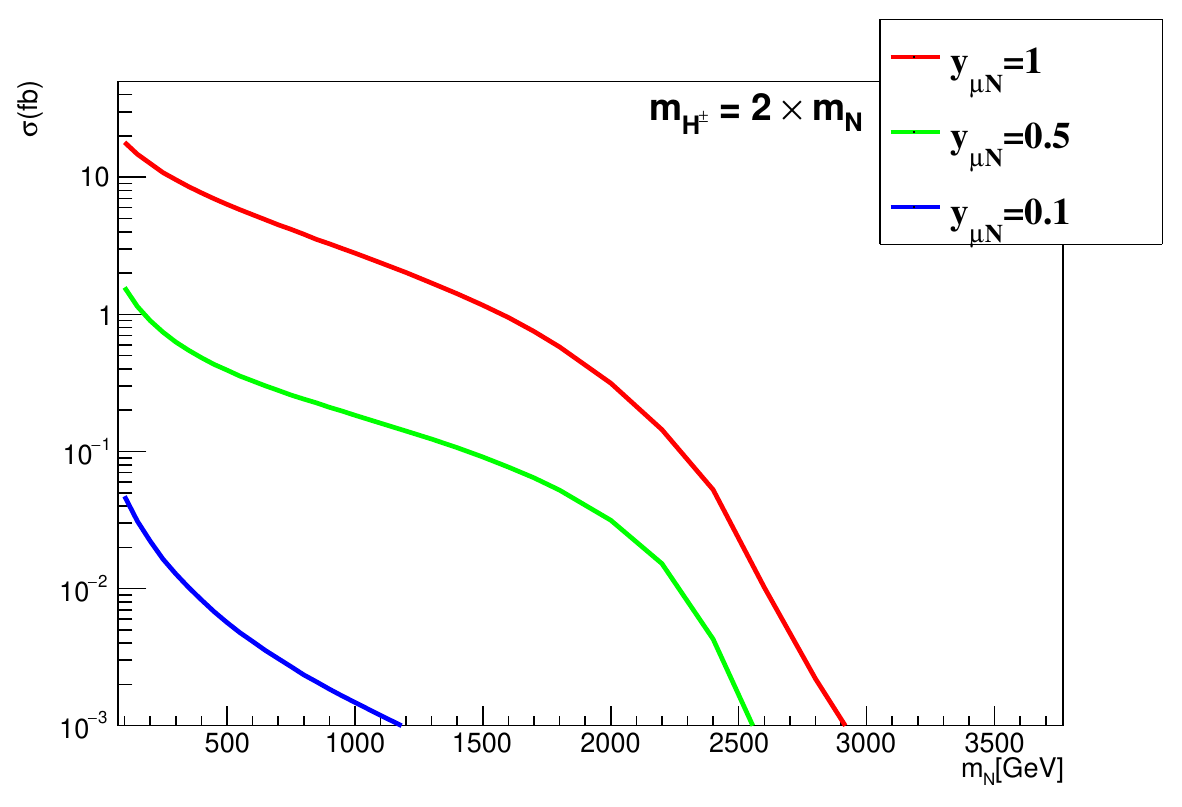}	
		\includegraphics[width=0.45\linewidth]{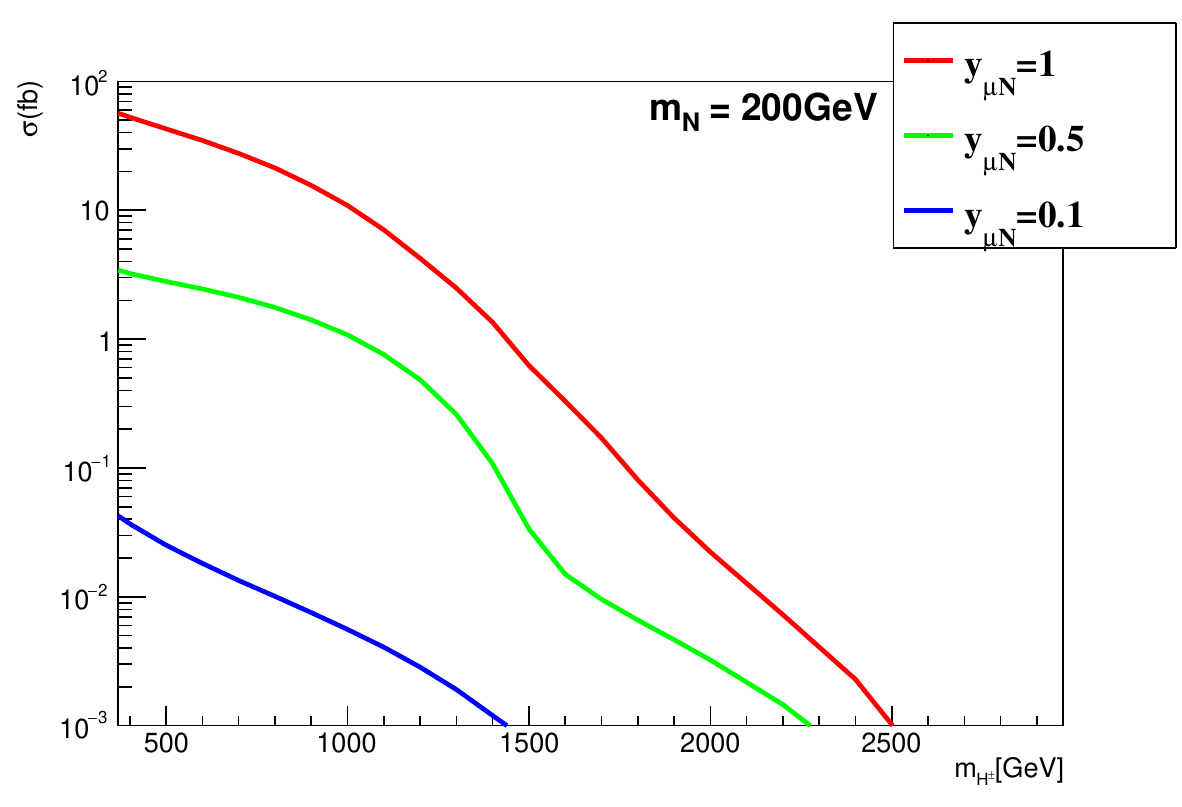}
		\includegraphics[width=0.45\linewidth]{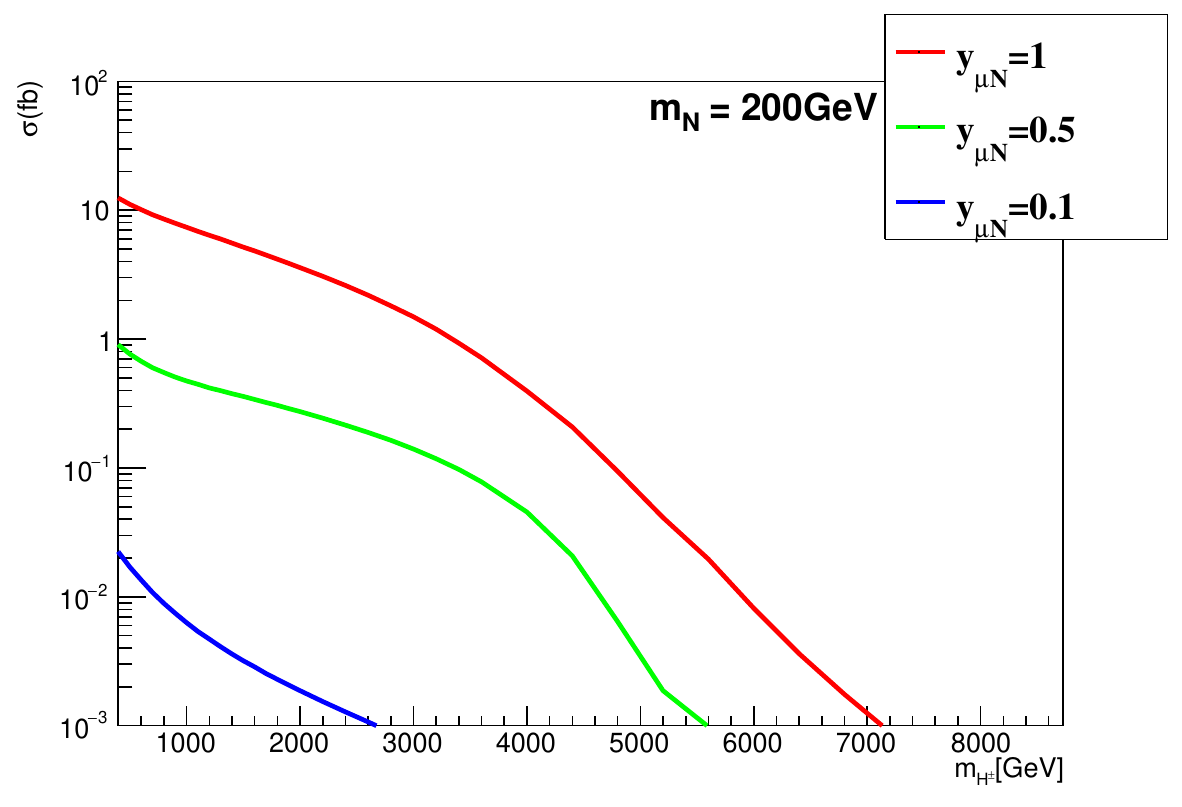}	
		\includegraphics[width=0.45\linewidth]{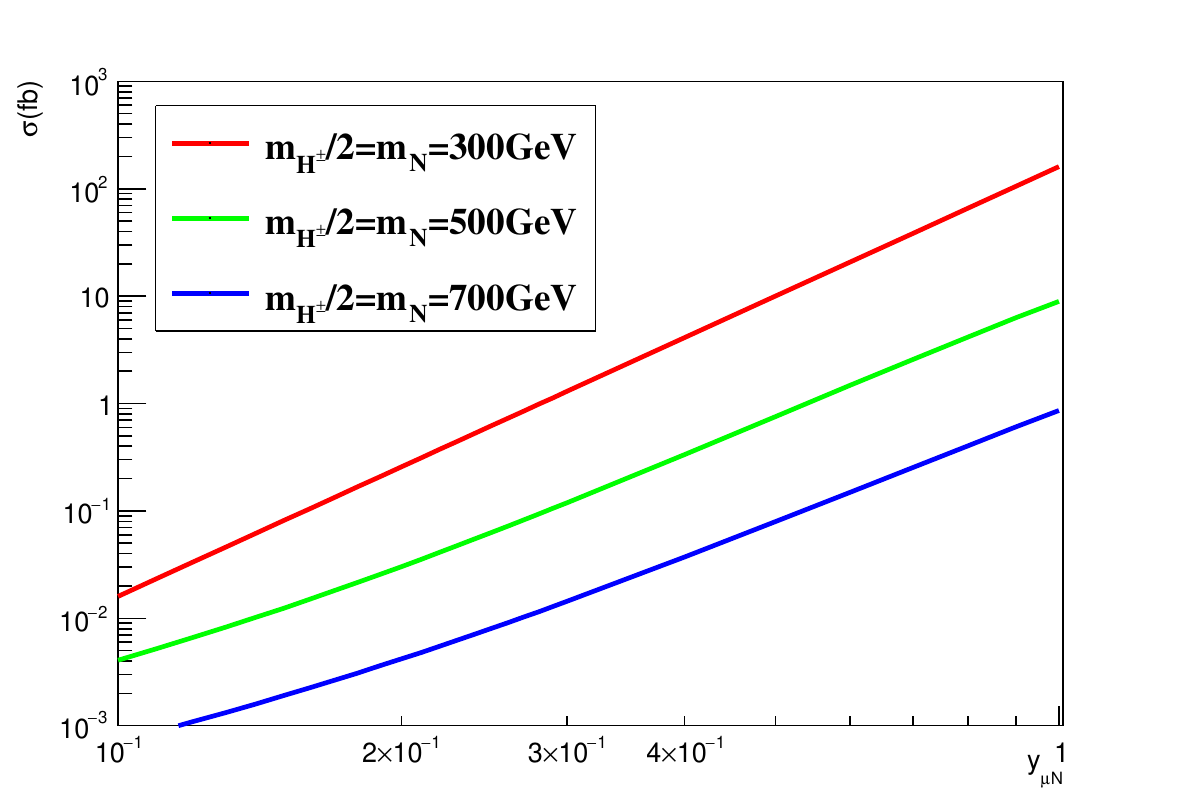}
		\includegraphics[width=0.45\linewidth]{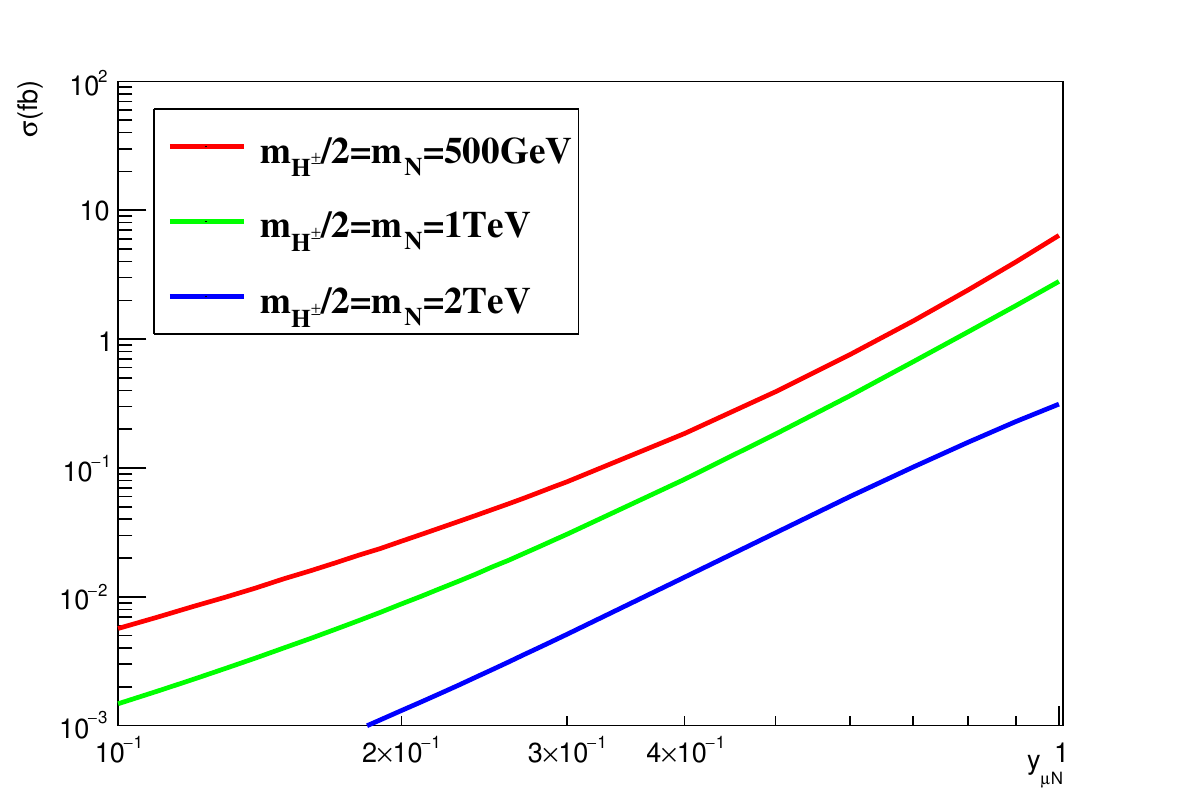}	
	\end{center}
	\caption{Cross section of the associated production $\mu^+\mu^-\to \mu^\pm H^\mp N$ process at the $\sqrt{s}=3~\text{TeV}$ (left-panel) and $\sqrt{s}=10~\text{TeV}$ (right-panel) muon collider. In the first and second rows, the red, green, and blue lines correspond to $y_{\mu N}=1,0.5,0.1$, respectively. In the first row, we have fixed the mass relation $m_{H^\pm}=2m_N$. And we set $m_N=200$~GeV in the second row. In the third row, the red, green, and blue lines are the results for $m_{H^\pm}/2=m_N=$300 GeV, 500~GeV, and 700 GeV
	at 3 TeV, and $m_{H^\pm}/2=m_N=$500 GeV, 1000~GeV, and 2000 GeV at 10 TeV, respectively. }
	\label{fig8}
\end{figure}

Using the effective photon approximation, previous study focused on the contributions of the $e^-\gamma$ collision at the CLIC experiment \cite{Batra:2023mds}. In this study, we also take into account the contribution from the pure Yukawa interaction induced process. In Figure~\ref{fig8}, we show the cross section of the $\mu^+\mu^-\to \mu^\pm H^\mp N$ process at the 3 TeV and 10 TeV muon collider. Results are obtained numerically with the help of {\bf Madgraph5\_aMC@NLO} \cite{Alwall:2014hca}. Following the increase of the heavy neutral lepton mass $m_N$ or charged Higgs mass $m_{H^+}$, the cross section always decreases for the benchmark scenarios in this paper. Assuming $y_{\mu N}=1$, the cross section is larger than $10^{-3}$ fb for $m_N\lesssim950$ (2900) GeV with $m_{H^+}=2 m_N$ or $m_{H^+}\lesssim 2500$  (7000)~GeV with $m_N=200$ GeV at the 3 (10) TeV muon collider. Hence, it is hoped to probe the parameter space within the kinematically threshold $m_{H^+}+m_N\lesssim \sqrt{s}$ through the associated production channel $\mu^+\mu^-\to \mu^\pm H^\mp N$ for sizable Yukawa coupling $y_{\mu N}\gtrsim\mathcal{O}(0.1)$.

In this paper, we only focus on the scenario of $m_N<m_{H^\pm}$, with the decay mode of $H^\pm\to\mu^\pm N$ being allowed.   The associated production $\mu^+\mu^-\to \mu^\pm H^\pm N$ could also generate the lepton number violation signature due to the visible decay mode of the heavy neutral lepton $N\to \mu^\pm W^\mp \to \mu^\pm j j$. The full signal process is 
\begin{equation}
	\mu^+\mu^-\to \mu^\pm H^\mp N\to\mu^\pm+\mu^\mp N+N \to \mu^\pm \mu^\mp+\mu^\pm jj+\mu^\pm jj\to \mu^+\mu^- \mu^\pm \mu^\pm JJ,
\end{equation}
where the dijets from heavy neutral lepton decays are also treated as one fat-jet $J$.

\begin{figure}
	\begin{center}
		\includegraphics[width=0.45\linewidth]{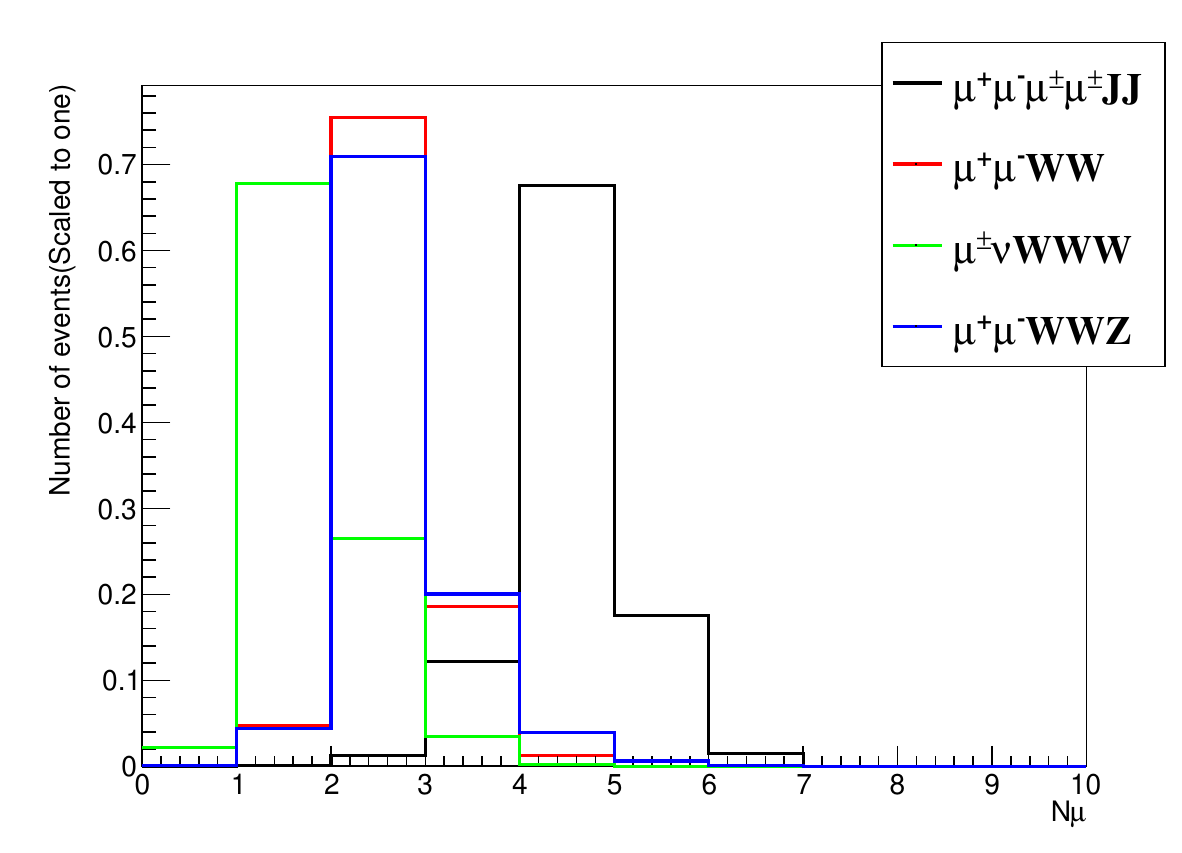}
		\includegraphics[width=0.45\linewidth]{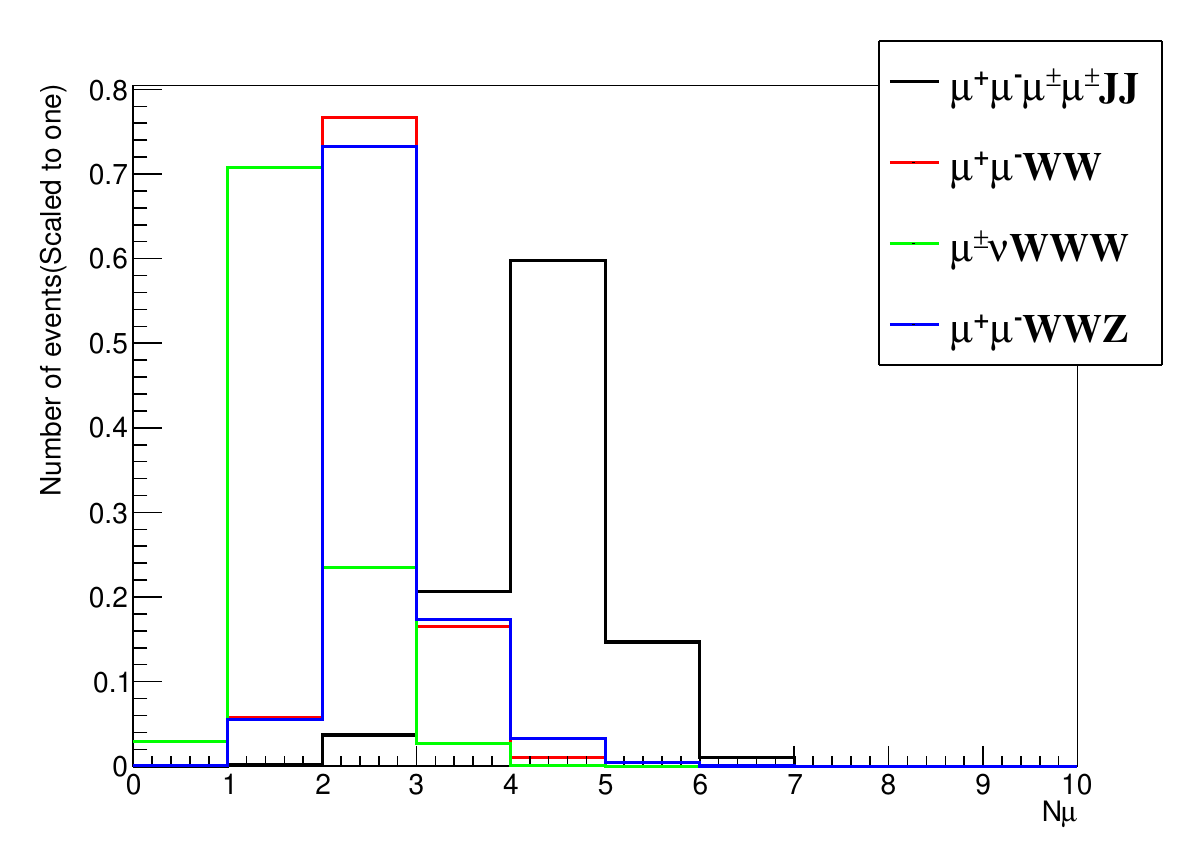}
		\includegraphics[width=0.45\linewidth]{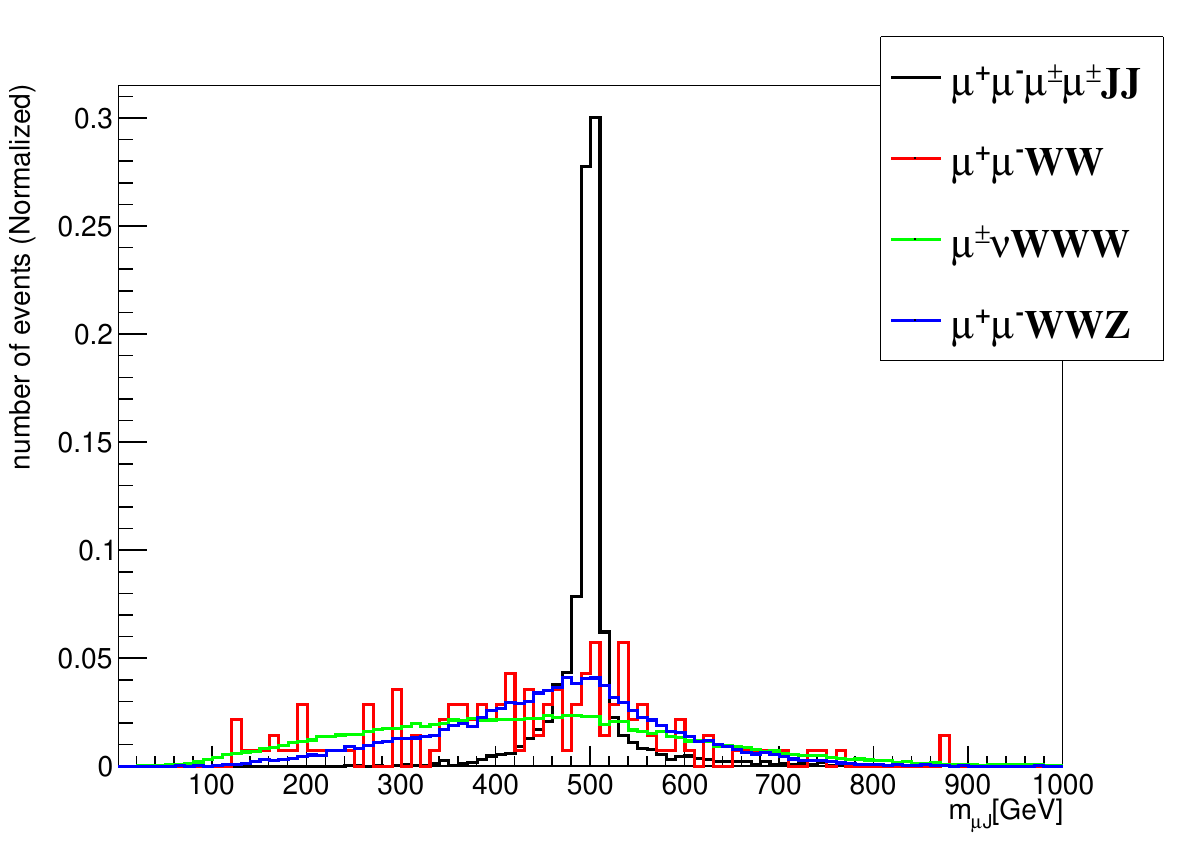}
		\includegraphics[width=0.45\linewidth]{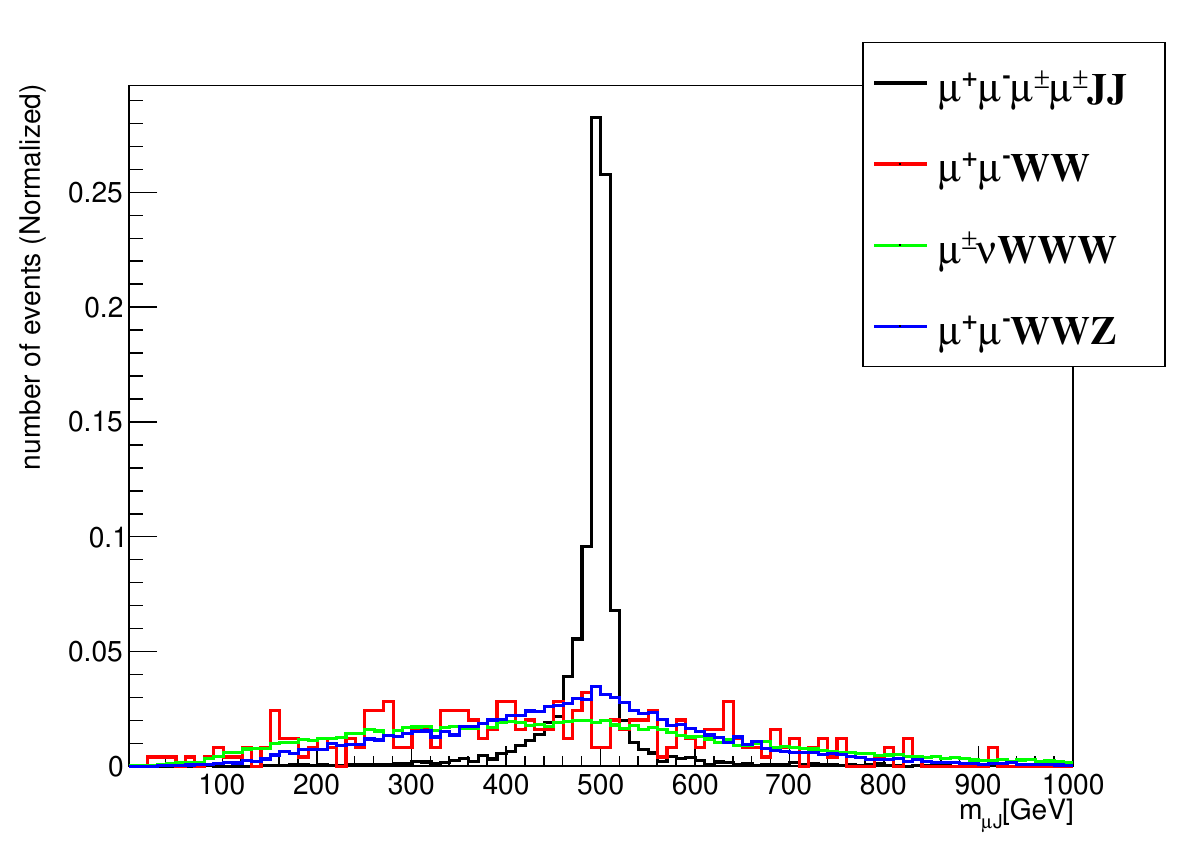}
		\includegraphics[width=0.45\linewidth]{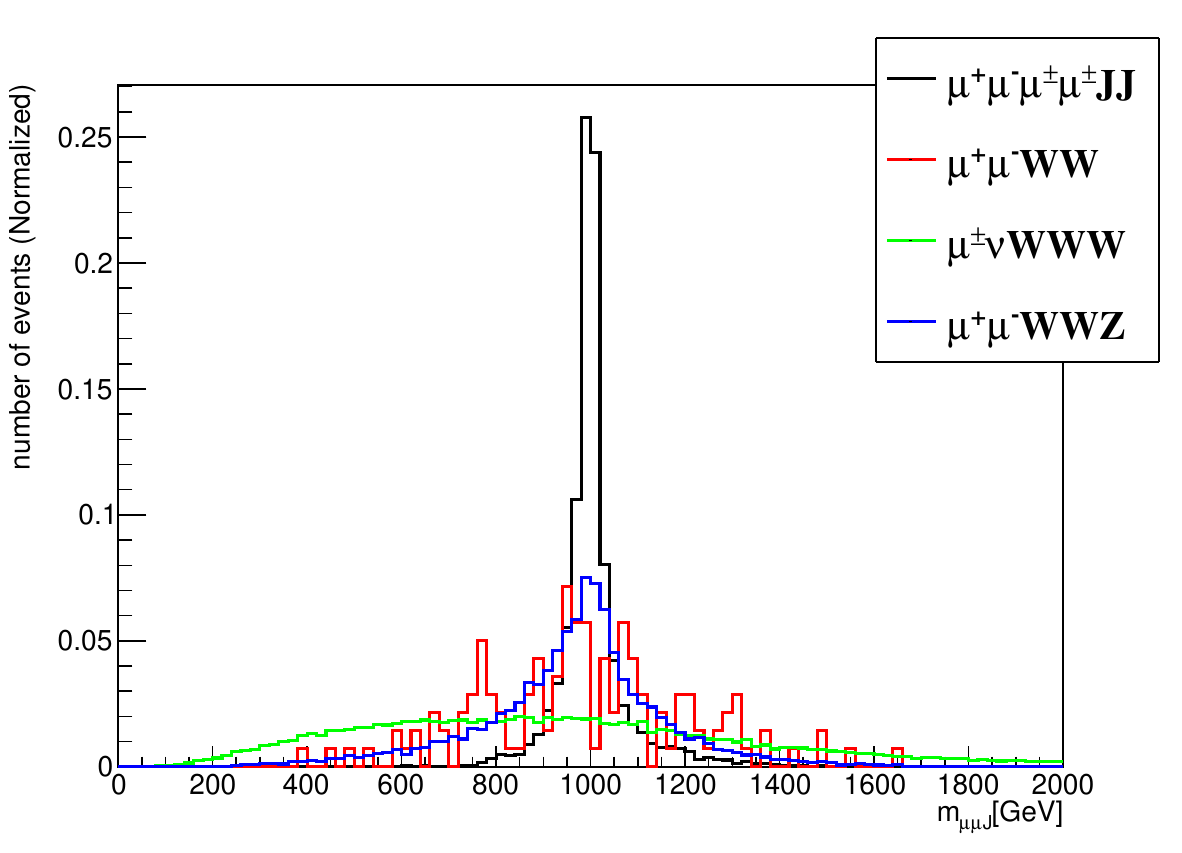}
		\includegraphics[width=0.45\linewidth]{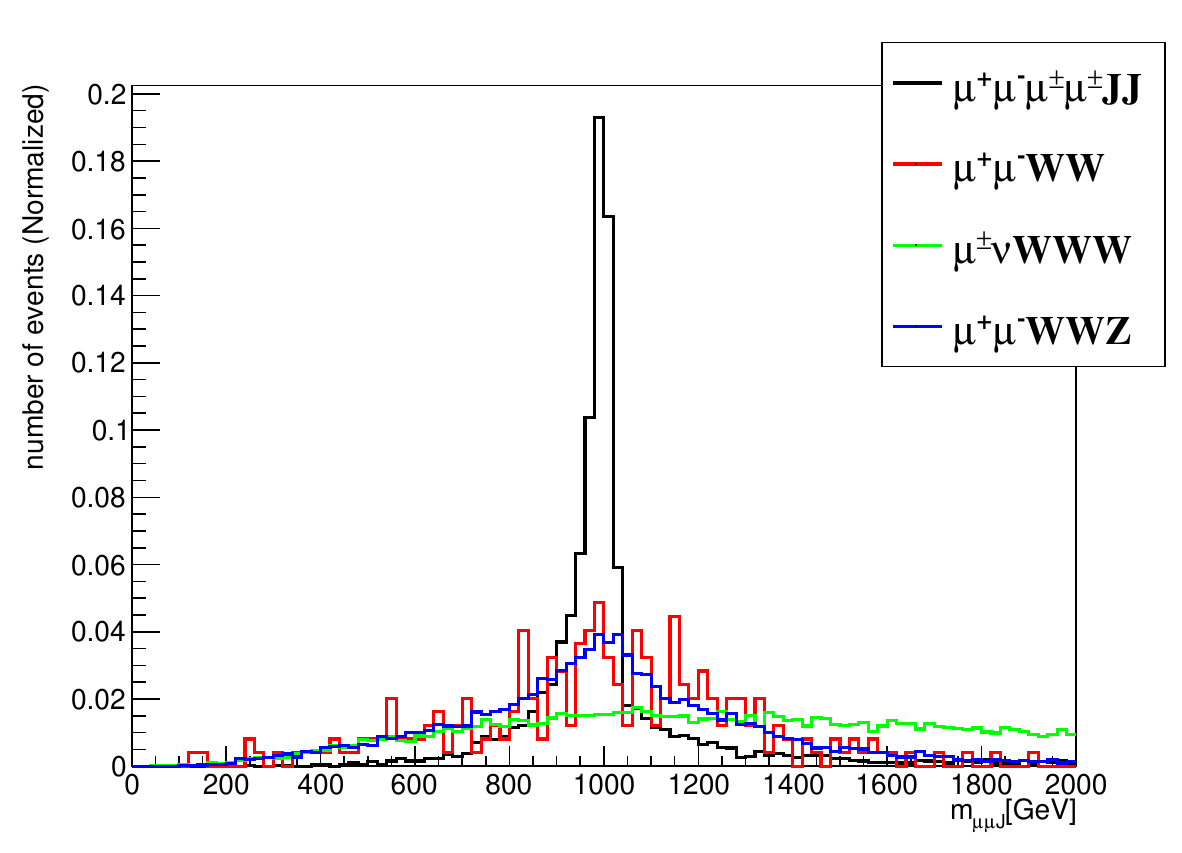}
	\end{center}
	\caption{Normalized distribution of number of muons $N(\mu)$ (first row),  reconstructed heavy neutral lepton mass $m_{\mu J}$(second row), and  reconstructed charged Higgs mass $m_{\mu \mu J}$ (third row) for the $\mu^\pm H^\mp N \to \mu^+\mu^- \mu^\pm \mu^\pm JJ$ signal and corresponding backgrounds at the 3 TeV (left-panel) and 10 TeV (right-panel) muon collider. Benchmark point is set to $m_{N}=500$ GeV and $m_{H^\pm}=1000$ GeV. }
	\label{fig9}
\end{figure}

For the $\mu^\pm H^\mp N \to \mu^+\mu^- \mu^\pm \mu^\pm JJ$ signature, we also consider the backgrounds processes in Equations \eqref{BG1}-\eqref{BG3}. Contributions of the ${\mu^+}{\mu^-}\rightarrow {\mu^+}{\mu^-}WW$ and ${\mu^+}{\mu^-}\rightarrow \mu^{\pm}{\nu}WWW$ processes are from leptonic decay of $W$ boson with misidentified lepton charge, which are significantly suppressed by the misidentification rate of 0.1\% \cite{ATLAS:2019jvq}. With muon decays from $W$ or $Z$, contributions from the ${\mu^+}{\mu^-}\rightarrow{\mu^+}{\mu^-}WWZ$ process are generated when one muon or two muons are lost by the detector. In this way, the  ${\mu^+}{\mu^-}\rightarrow{\mu^+}{\mu^-}WWZ$ process can compose the similar $3\mu^\pm+\mu^\mp$ signal, making it the dominant backgrounds after the selection cuts in the following analysis.

In Figure~\ref{fig9}, we show the normalized distribution of number of muons $N(\mu)$, reconstructed heavy neutral lepton mass $m_{\mu J}$  and charged Higgs mass $m_{\mu \mu J}$ for the $\mu^+\mu^- \mu^\pm \mu^\pm JJ$ signal and corresponding backgrounds at the 3 TeV and 10~TeV muon collider. It is obvious that there is only a small part of the backgrounds having four muons in the final states, needless to say further requiring lepton number violation. Hence, it is a unique feature that can be used to separate the signal from the backgrounds.

The same pre-selection cuts in Equation ~\eqref{pre} are applied in this section. The selection criteria for the $3\mu^\pm+\mu^\mp JJ$ signature is summarized as
\begin{itemize}
	\item{\bf Cuts-1 for Lepton:} $N(\mu^\pm)=3, N(\mu^\mp)=1$,
	\item{\bf Cuts-2 for Fat-Jet:} $N(J)\geq 1$,
	\item{\bf Cuts-3 for Heavy Neutral Lepton:} $ 0.8m_N<m_{\mu{J}}<1.2m_N$.
\end{itemize}

\begin{table}
	\centering
	\begin{tabular}{c | c | c | c | c | c}
		\hline
		\hline
		\multicolumn{2}{c|}{$\sigma$ (fb)} & $\mu^+\mu^-\mu^\pm \mu^\pm JJ$ & $\mu^+\mu^- WW$ & $\mu^{\pm}\nu WWW$ & $\mu^+\mu^- WWZ$ \\
		\hline
		\multirow{6}{*}{3 TeV} & pre-selection &$1.66$   &28.03 &5.26  &0.84 \\
		\cline{2-6}
		& cuts-1        &$1.09$      &$4.48\times10^{-4}$       &$1.05\times10^{-5}$        &$1.34\times10^{-3}$       \\
		\cline{2-6}
		& cuts-2        &$1.05$      &$1.68\times10^{-4}$       &$1.05\times10^{-5}$         &$1.01\times10^{-3}$       \\
		\cline{2-6}
		& cuts-3        &$9.94\times10^{-1}$      &$1.21\times10^{-4}$       &$1.05\times10^{-5}$        &$5.97\times10^{-4}$       \\
		\cline{2-6}
		& significance  &108.37        & \multicolumn{2}{c|}{total backgrounds} &$7.20\times10^{-4}$       \\
		\cline{2-6}
		&\multicolumn{2}{c|}{5$\sigma$ luminosity} &	\multicolumn{3}{c}{8.38} \\
		\hline
		\hline
		
		\multirow{5}{*}{10 TeV} & pre-selection & 1.26   & 13.03 & 10.59 & 1.26 \\
		\cline{2-6}
		& cuts-1        &$7.06\times10^{-1}$      &$2.87\times10^{-4}$       &$6.35\times10^{-5}$        &$1.62\times10^{-3}$       \\
		\cline{2-6}
		& cuts-2        &$6.76\times10^{-1}$    &$2.61\times10^{-4}$       &$6.35\times10^{-5}$       &$1.30\times10^{-3}$       \\
		\cline{2-6}
		& cuts-3        &$6.31\times10^{-1}$        &$5.21\times10^{-5}$       &$4.23\times10^{-5}$      &$5.79\times10^{-4}$       \\
		\cline{2-6}
		& significance  &281.66       & \multicolumn{2}{c|}{total backgrounds} &$6.73\times10^{-4}$       \\
		\cline{2-6}
		&\multicolumn{2}{c|}{5$\sigma$ luminosity} &	\multicolumn{3}{c}{26.42} \\
		\hline
		\hline
	\end{tabular}
	\caption{Cut flow table for the $\mu^\pm H^\mp N\to\mu^+\mu^- \mu^\pm \mu^\pm JJ$ signature and three background processes at the 3 TeV and 10 TeV muon collider. Benchmark point is set to $m_{N}=500$ GeV, $m_{H^\pm}=1000$ GeV and $y_{\mu N}=1$. The significance is calculated with an integrated luminosity of 1(10) ab$^{-1}$ at the 3 (10) TeV muon collider. }
	\label{Tab02}
\end{table}

Compared to the $\mu^\pm\mu^\pm JJ$ signature in Section \ref{SEC:Sig01}, we find that the selection cuts for the $3\mu^\pm +\mu^\mp$ signature are quite efficient to suppress the backgrounds from the $\mu^+\mu^- WW$ and $\mu^\pm \nu WWW$ process. So we apply relatively loose cuts to reconstruct the heavy neutral lepton. The cuts-2 and cut-3 are the supplements to cuts-1.

In Table \ref{Tab02}, we show the cut flow of the $\mu^+\mu^- \mu^\pm \mu^\pm JJ$ signature and  the three dominant SM backgrounds at the 3 TeV and 10 TeV muon collider. It is obvious that cuts-1 on muons serves as the most effective one, which can suppress the total backgrounds to a low level ($\sim10^{-3}$fb). The total cross section for the SM backgrounds at 3 TeV is $7.20\times10^{-4}$ fb. So the predicted SM background event $N_B$ is less than one with 1 ab$^{-1}$ data. In the following analysis, to keep the stability of the significance, we take $N_B$ as one when the predicted SM backgrounds is less than one.

After all the selection cuts, the cross section of the $\mu^+\mu^- \mu^\pm \mu^\pm JJ$ signature  at the 3 TeV muon collider for the benchmark is $9.94\times10^{-1}$ fb.  With $1~\text{ab}^{-1}$ data, the corresponding significance is 108.37. And to reach the 5~$\sigma$ discovery, the required luminosity is 8.38 fb. At the 10 TeV muon collider, the signal cross section is slightly smaller than that at the 3 TeV stage, so the required 5~$\sigma$ discovery luminosity is relatively larger. However, due to higher integrated luminosity, the final significance at 10 TeV muon collider is much larger than it at 3 TeV.

\begin{figure}
	\begin{center}
		\includegraphics[width=0.45\linewidth]{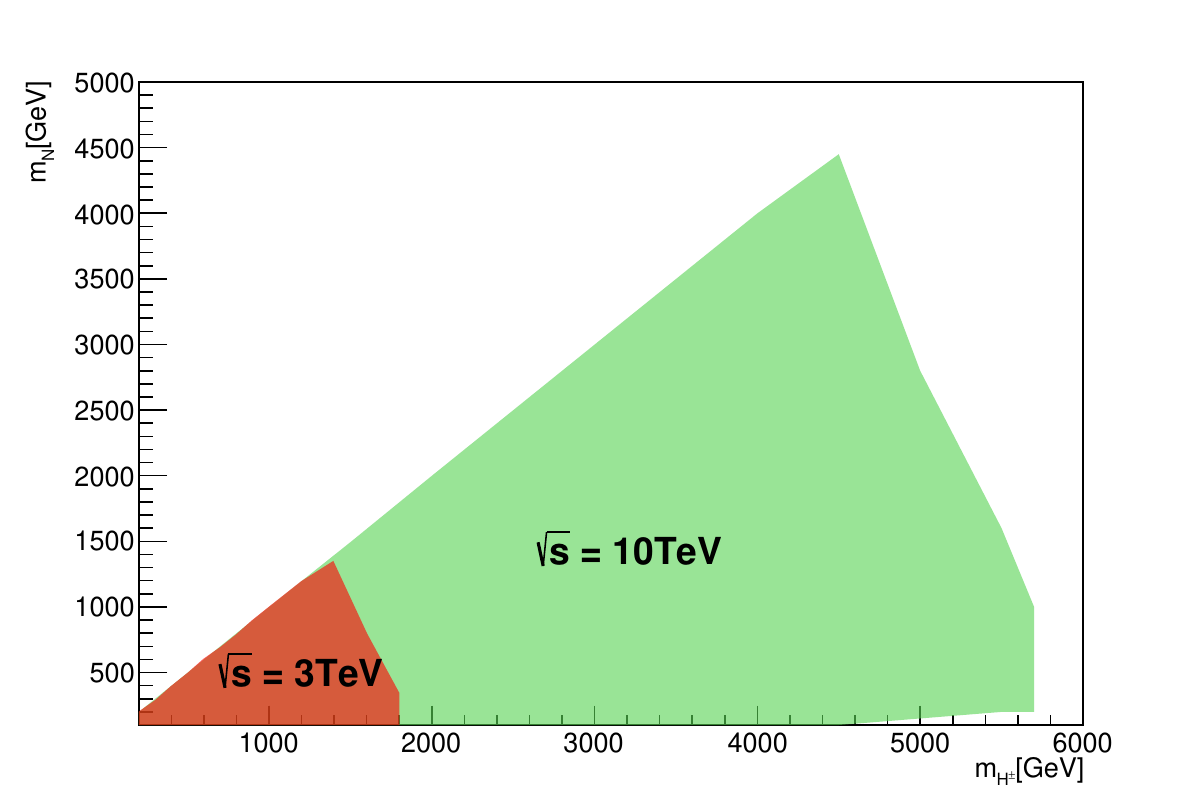}
		\includegraphics[width=0.45\linewidth]{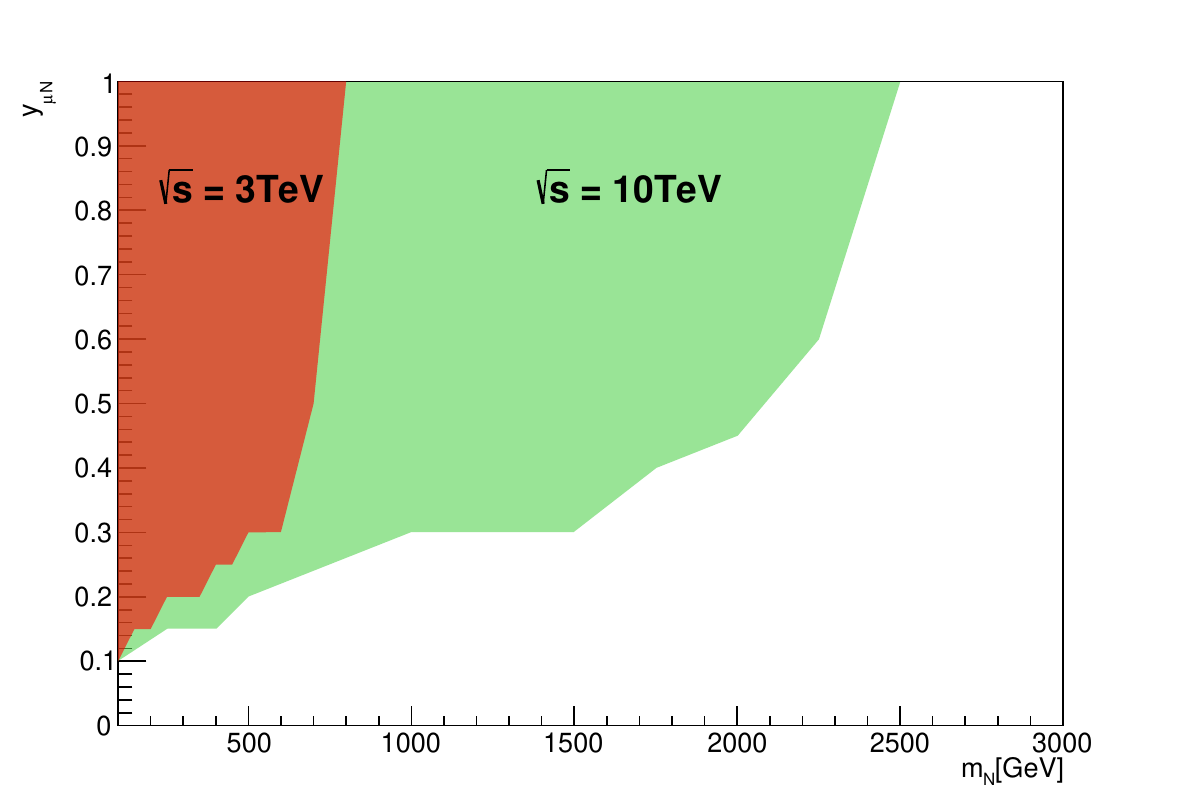}
	\end{center}
	\caption{The 5$\sigma$ discovery reach of the $\mu^+\mu^- \mu^\pm \mu^\pm JJ$ signature at the 3~TeV (red region) and 10 TeV (green region) muon collider, with integrated luminosity of $1~\text{ab}^{-1}$ and $10~\text{ab}^{-1}$, respectively. In the left panel we have set $y_{\mu N}=1$, and in the right panel we have fixed the mass relation $m_{H^{\pm}}=2m_N$. }
	\label{fig10}
\end{figure}

In Figure~\ref{fig10}, we show the 5$\sigma$ discovery reach of the $\mu^+\mu^- \mu^\pm \mu^\pm JJ$ signature at the 3 TeV  and 10 TeV muon collider. We report that the 5$\sigma$ sensitive region is $m_N<1350$~GeV and $m_{H^\pm}<1800$~GeV for $y_{\mu N}=1$ at the 3 TeV muon collider with $1~\text{ab}^{-1}$ data. For a fixed mass ratio of $m_{H^{\pm}}=2\times m_N$, the 3 TeV muon collider could discover the parameter space of $y_{\mu N}>0.1$ and $m_N<800$ GeV. Then at the 10 TeV muon collider with $10~\text{ab}^{-1}$ data, the $\mu^+\mu^- \mu^\pm \mu^\pm JJ$ signature can be detected when $m_N<4450$~GeV and $m_{H^\pm}<5700$~GeV for $y_{\mu N}=1$, as well as $y_{\mu N}>0.1$ and $m_N<2500$~GeV for the fixed mass ratio $m_{H^{\pm}}=2\times m_N$. Limited by the associated production threshold $m_{H^\pm}+m_N<\sqrt{s}$, the promising region of the the $\mu^+\mu^-\to \mu^\pm H^\mp N \to \mu^+\mu^- \mu^\pm \mu^\pm JJ$ is much smaller than that of the $\mu^+\mu^-\to NN\to \mu^\pm \mu^\pm JJ$ signature. It should be mentioned that in the heavy charged Higgs limit $m_{H^\pm}\gg m_N$, although the associated production cross section $\sigma(\mu^+\mu^-\to \mu^\pm H^\mp N)$ is not too small for $y_{\mu N}\sim\mathcal{O}(1)$, the signal efficiency is quite low with the highly boosted heavy neutral lepton from the charged Higgs decay.

\section{Pair Production $\mu^+\mu^-\to H^+ H^-$ }\label{SEC:Sig03}

\begin{figure}
	\begin{center}
		\includegraphics[width=0.30\linewidth]{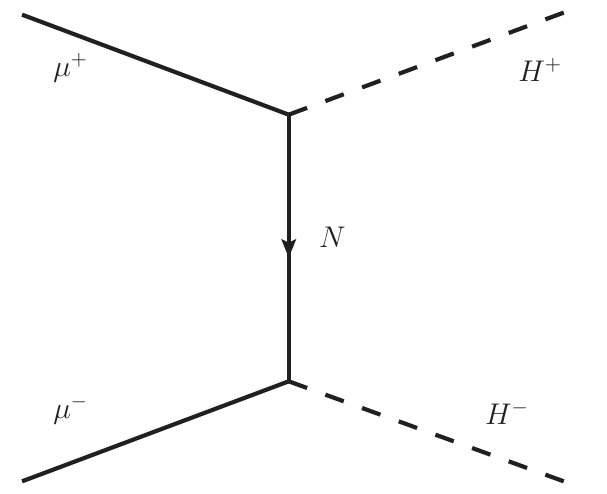}
		\includegraphics[width=0.38\linewidth]{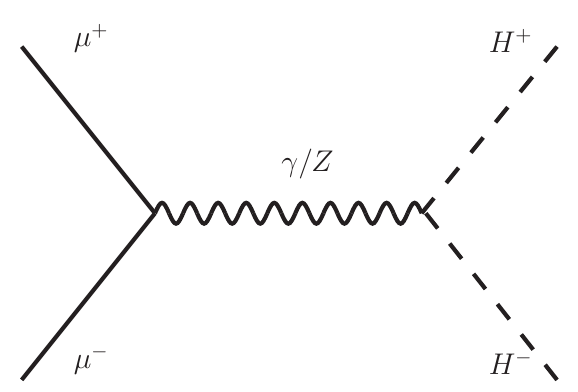}		
	\end{center}
	\caption{Feynman diagrams for the pair production of the charged Higgs $\mu^+\mu^-\to H^+ H^-$ at muon collider.}
	\label{fig11}
\end{figure}

In this section, we study the pair production of the charged Higgs $\mu^+\mu^-\to H^+ H^-$. In Figure~\ref{fig11}, we show the Feynman diagrams for the $\mu^+\mu^-\to H^+ H^-$ process. Besides the $t$-channel contribution induced by the Yukawa interaction, this process can be also generated through the $s$-channel due to the gauge interaction of the charged Higgs. Taking both diagrams into account, the analytical expression for the production cross section is given by
\begin{eqnarray}\notag
	\sigma(\mu^+\mu^-\to H^+ H^-) &=& \frac{\pi\alpha^2}{s}\Bigg\{\frac{1}{3}\beta^3\left[1+ g_L(g_L\!+\! g_R) \frac{s}{s-M_Z^2}+ g_L^2(g_L^2+ g_R^2) \frac{s^2}{(s-M_Z^2)^2}\right] \\ 
	&&+	\frac{y_{\mu N}^2}{8\pi \alpha} \left[1+g_L^2 \frac{s}{s-M_Z^2}\right] F(\Delta,\beta) + \frac{y_{\mu N}^4 }{64\pi^2\alpha^2} H(\Delta,\beta)\Bigg\},
\end{eqnarray}
with $\beta = \sqrt{1-4m_{H^\pm}^2/s}$,
$\Delta = 2(m_{H^\pm}^2-m_N^2)/s-1$,
$g_L = -\cos 2\theta_W/\sin 2\theta_W$,
$g_R = \tan\theta_W$,
and
\begin{align}
	F(\Delta,\beta) &= \Delta\beta - \frac{\Delta^2-\beta^2}{2}\,
	\ln\frac{\Delta+\beta}{\Delta-\beta},\\[4pt]
	H(\Delta,\beta) &= -2\beta + \Delta\,
	\ln\frac{\Delta+\beta}{\Delta-\beta}.
\end{align}

\begin{figure}
	\begin{center}
		\includegraphics[width=0.45\linewidth]{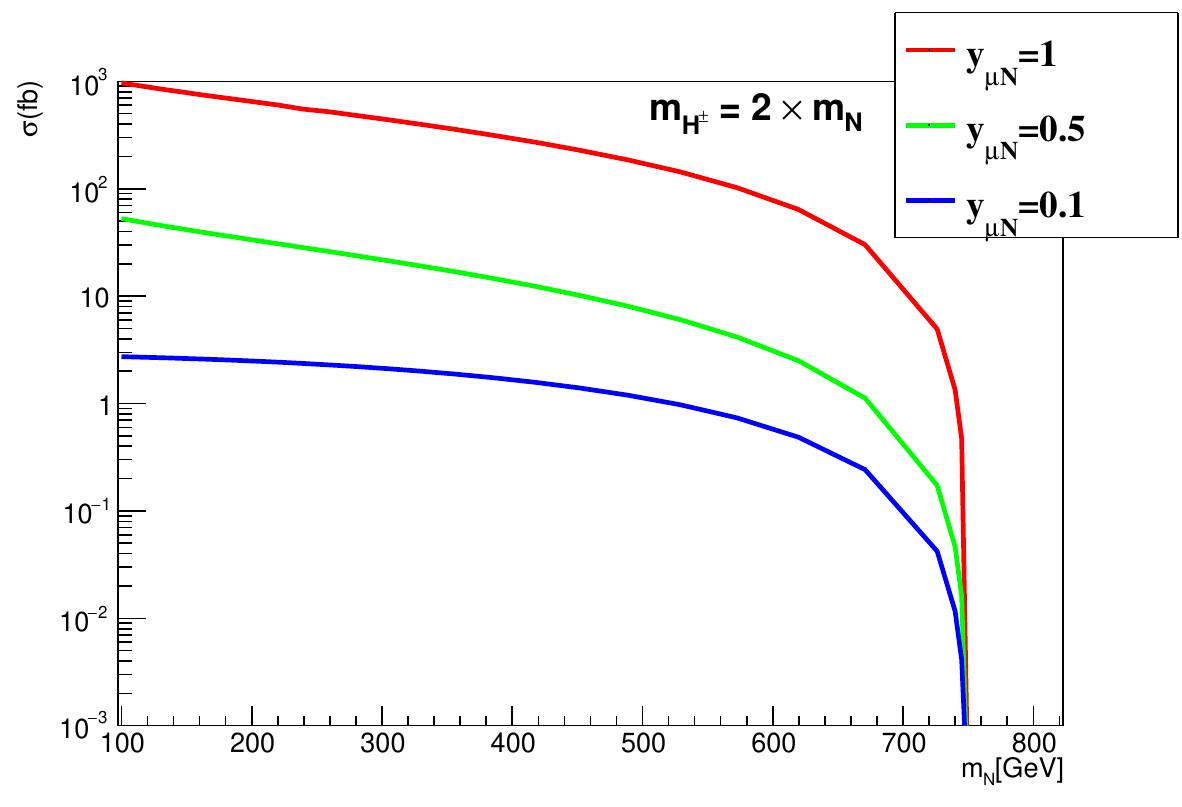}
		\includegraphics[width=0.45\linewidth]{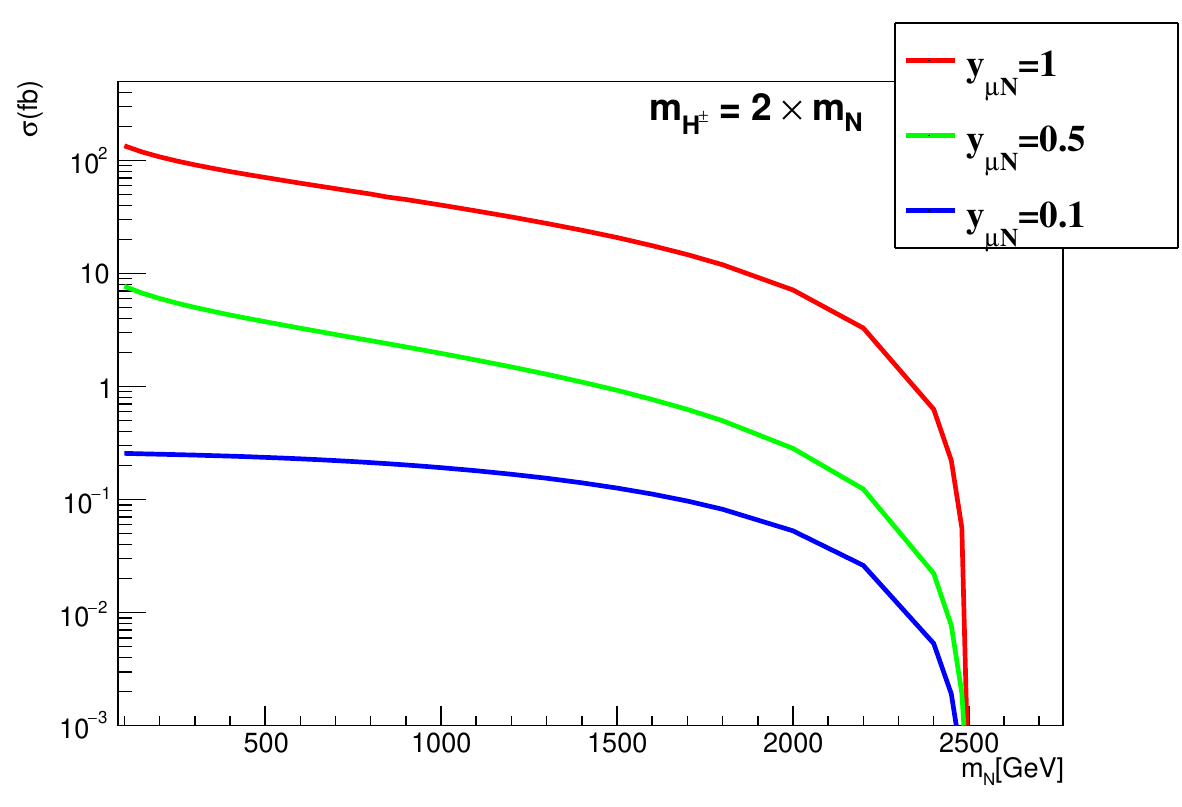}
		\includegraphics[width=0.45\linewidth]{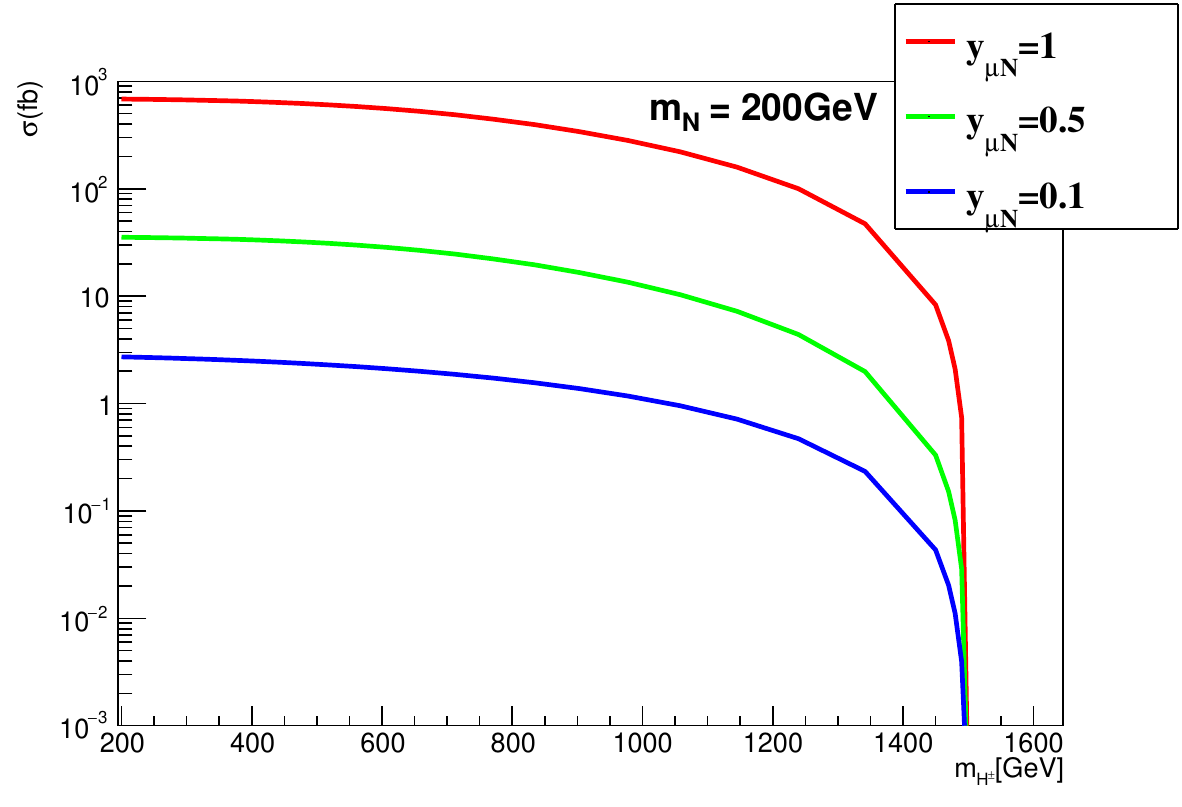}
		\includegraphics[width=0.45\linewidth]{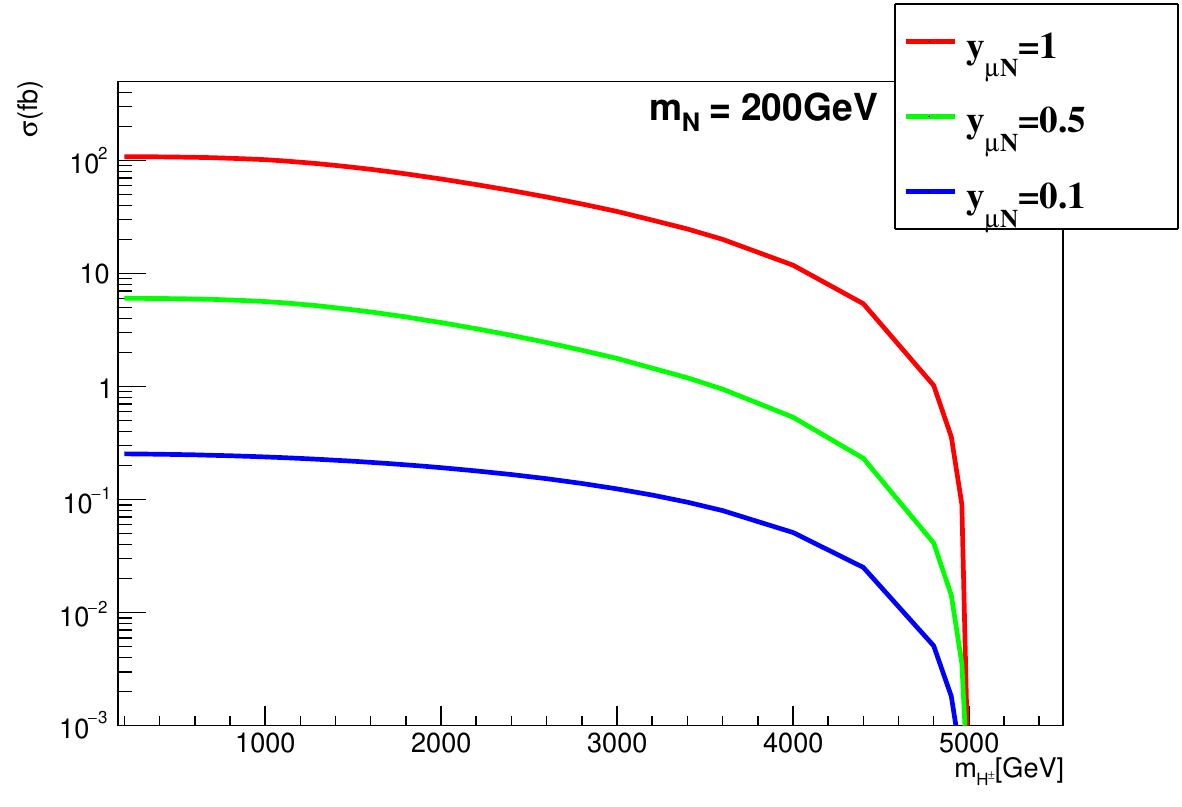}
		\includegraphics[width=0.45\linewidth]{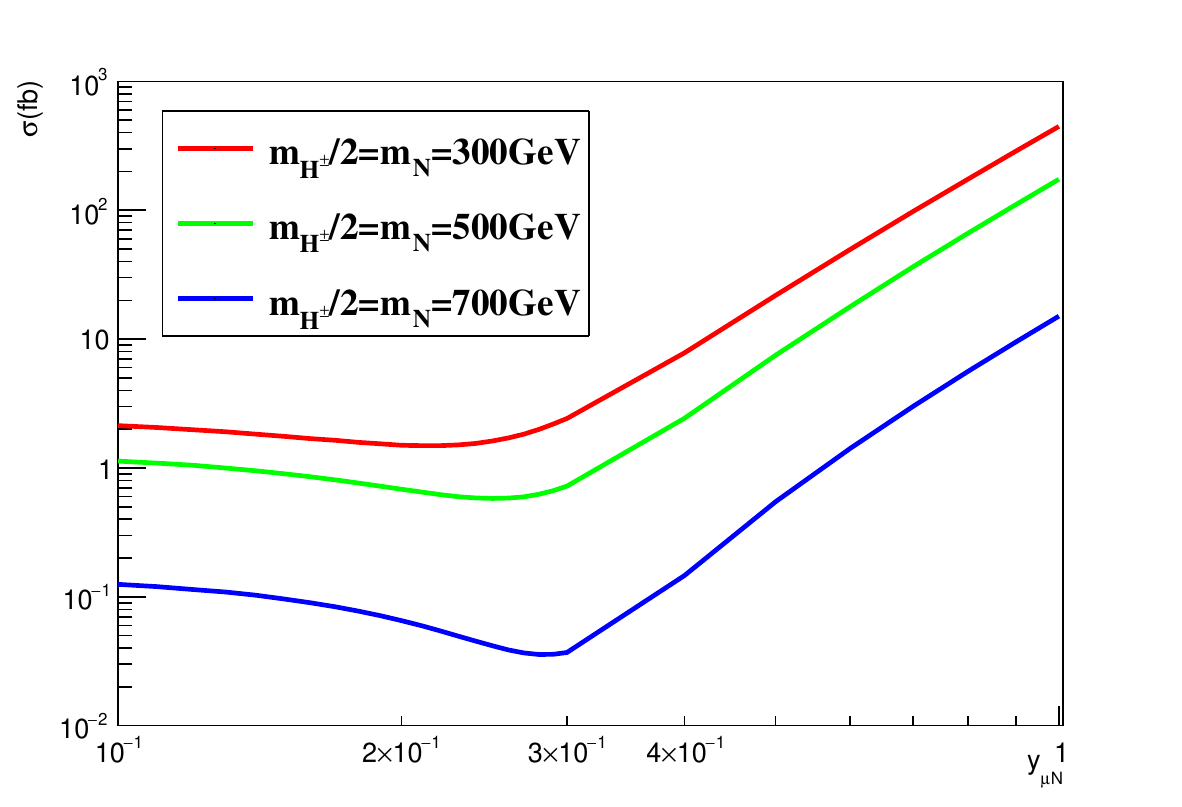}
		\includegraphics[width=0.45\linewidth]{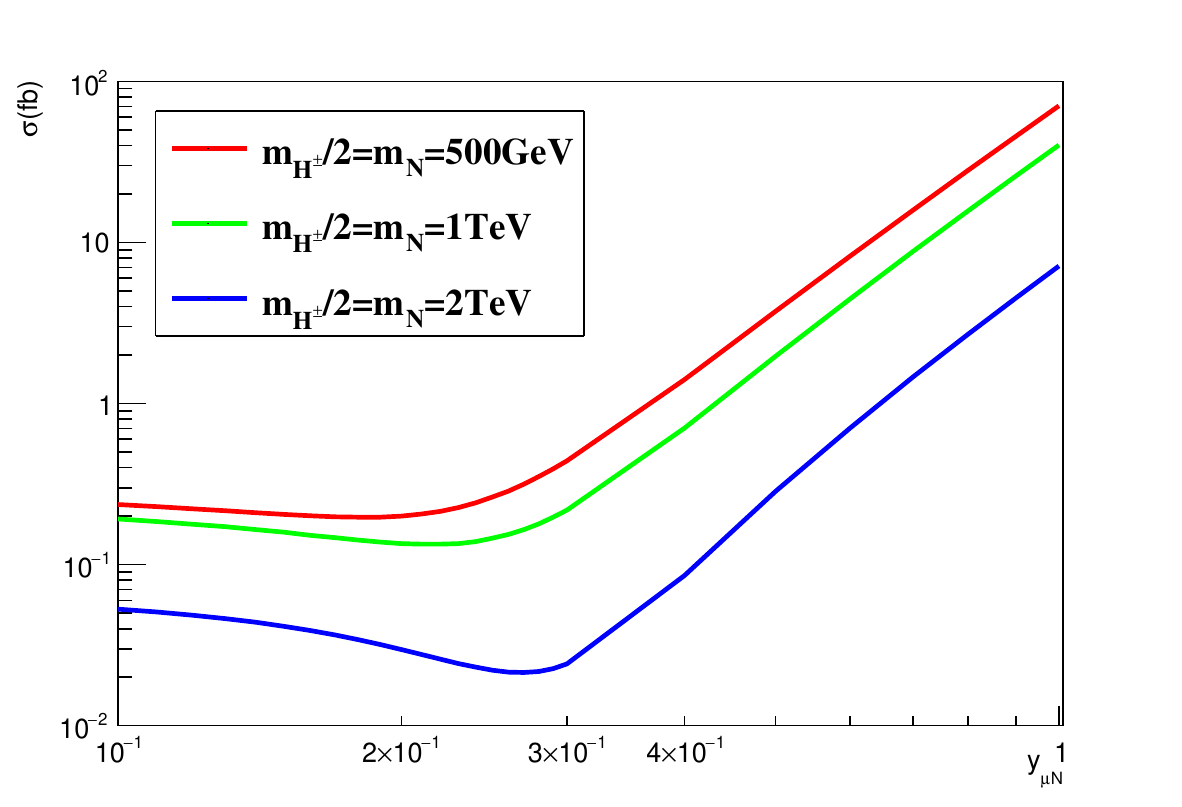}
	\end{center}
	\caption{Cross section of the pair production $\mu^+\mu^-\to H^+ H^-$ process at the $\sqrt{s}=3~\text{TeV}$ (left-panel) and $\sqrt{s}=10~\text{TeV}$ (right-panel). In the first and second rows, the red, green, and blue lines correspond to $y_{\mu N}=1,0.5,0.1$, respectively. In the first row, we have fixed the mass relation $m_{H^\pm}=2m_N$. And we set $m_N=200$~GeV in the second row. In the third row, the red, green, and blue lines are the results for $m_{H^\pm}/2=m_N=$300 GeV, 500~GeV, and 700 GeV, at 3 TeV, and $m_{H^\pm}/2=m_N=$500 GeV, 1000~GeV, and 2000 GeV at 10 TeV, respectively.} 
	\label{fig12}
\end{figure}

In Figure~\ref{fig12}, we show the cross section of the $\mu^+\mu^-\to H^+ H^-$ process at the 3 TeV and 10 TeV muon collider. For the Yukawa coupling $y_{\mu N}\sim\mathcal{O}(1)$, the contribution is dominated by the $t$-channel process. With the same mass spectrum, the cross section of the pair production of charged Higgs $\mu^+\mu^-\to H^+ H^-$ is typically much larger than that of the associated production $\mu^+\mu^-\to \mu^\pm H^\mp N$. However, the pair production channel is strictly limited by the kinetic threshold $2m_{H^\pm}<\sqrt{s}$. We report that the destructive interference of the $t$-channel and $s$-channel processes leads to the minimum of the cross section $\sigma(\mu^+\mu^-\to H^+ H^-)$ around $y_{\mu N}\simeq 0.3$. For smaller Yukawa coupling $y_{\mu N}\lesssim 0.1$, the $s$-channel process becomes the dominant contribution, hence the corresponding cross section does not depend on the Yukawa coupling $y_{\mu N}$ in such a regime.

\begin{figure}
	\begin{center}
		\includegraphics[width=0.45\linewidth]{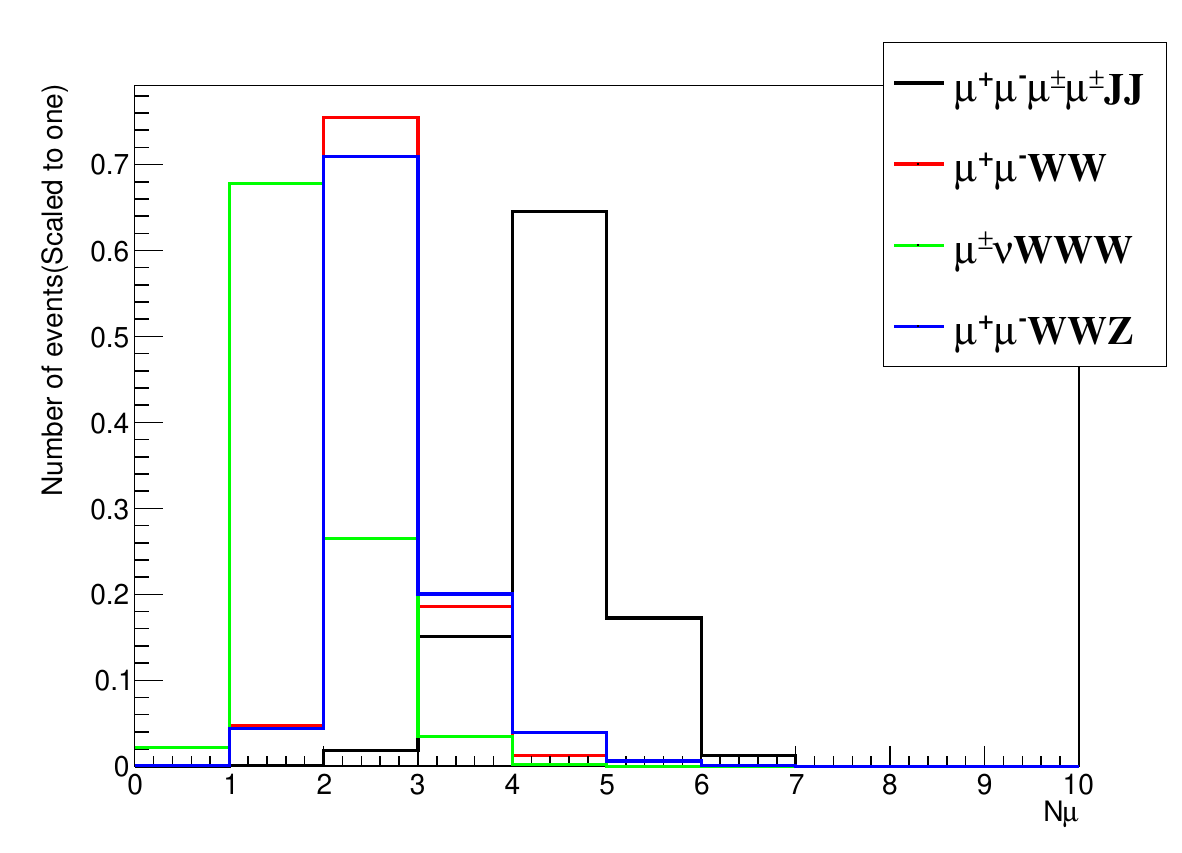}
		\includegraphics[width=0.45\linewidth]{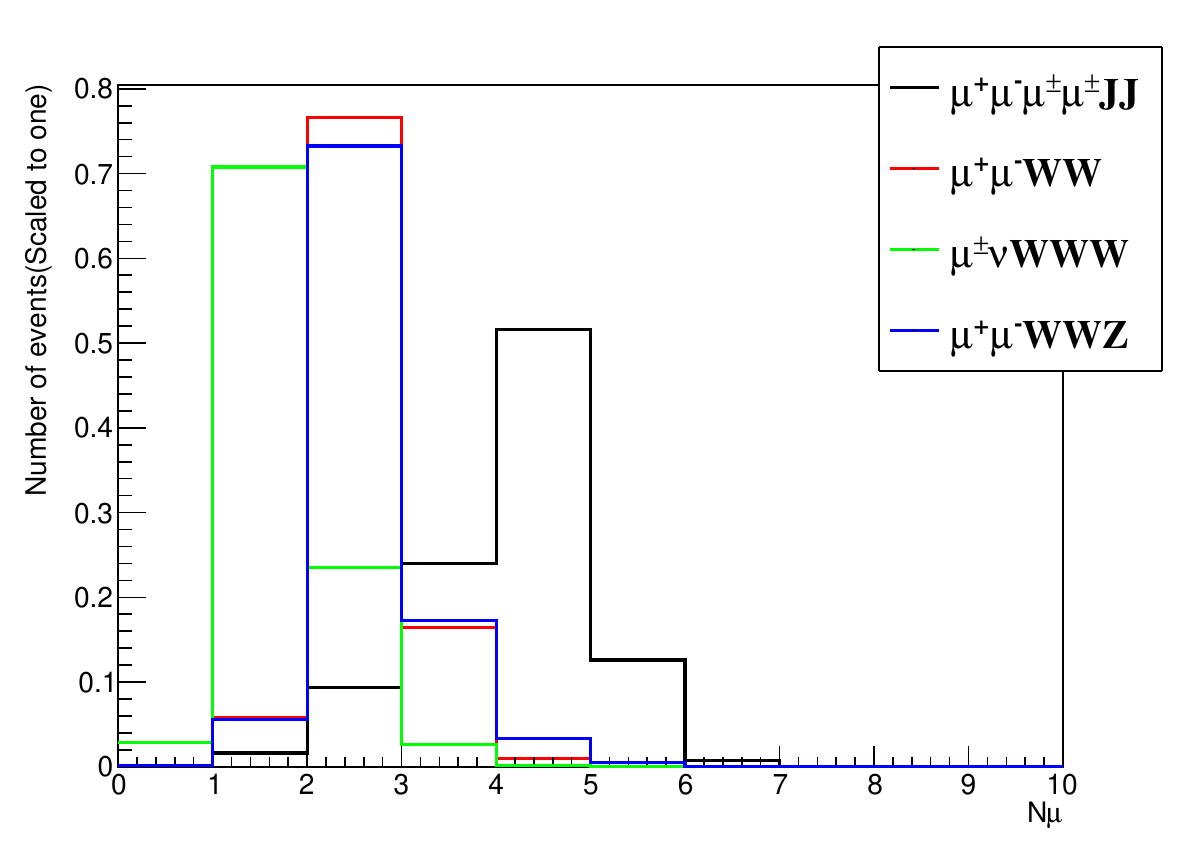}
		\includegraphics[width=0.45\linewidth]{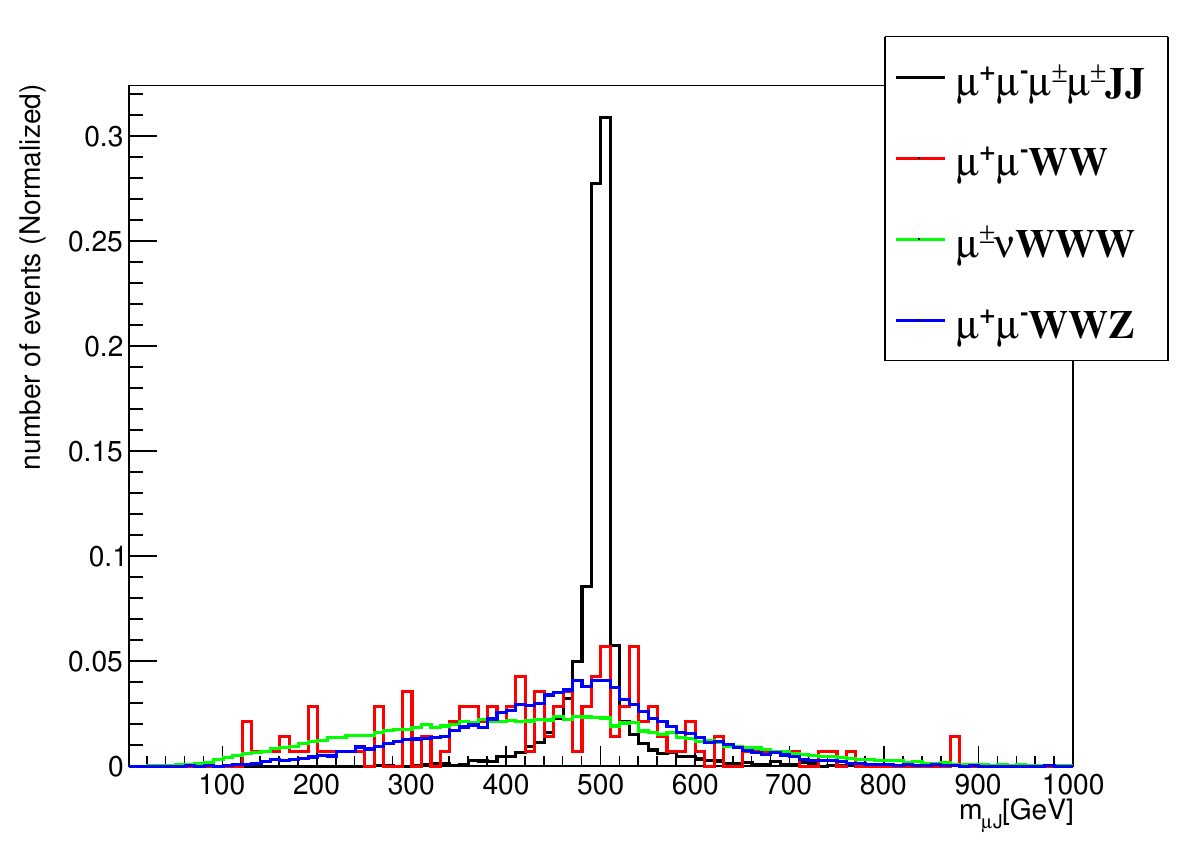}
		\includegraphics[width=0.45\linewidth]{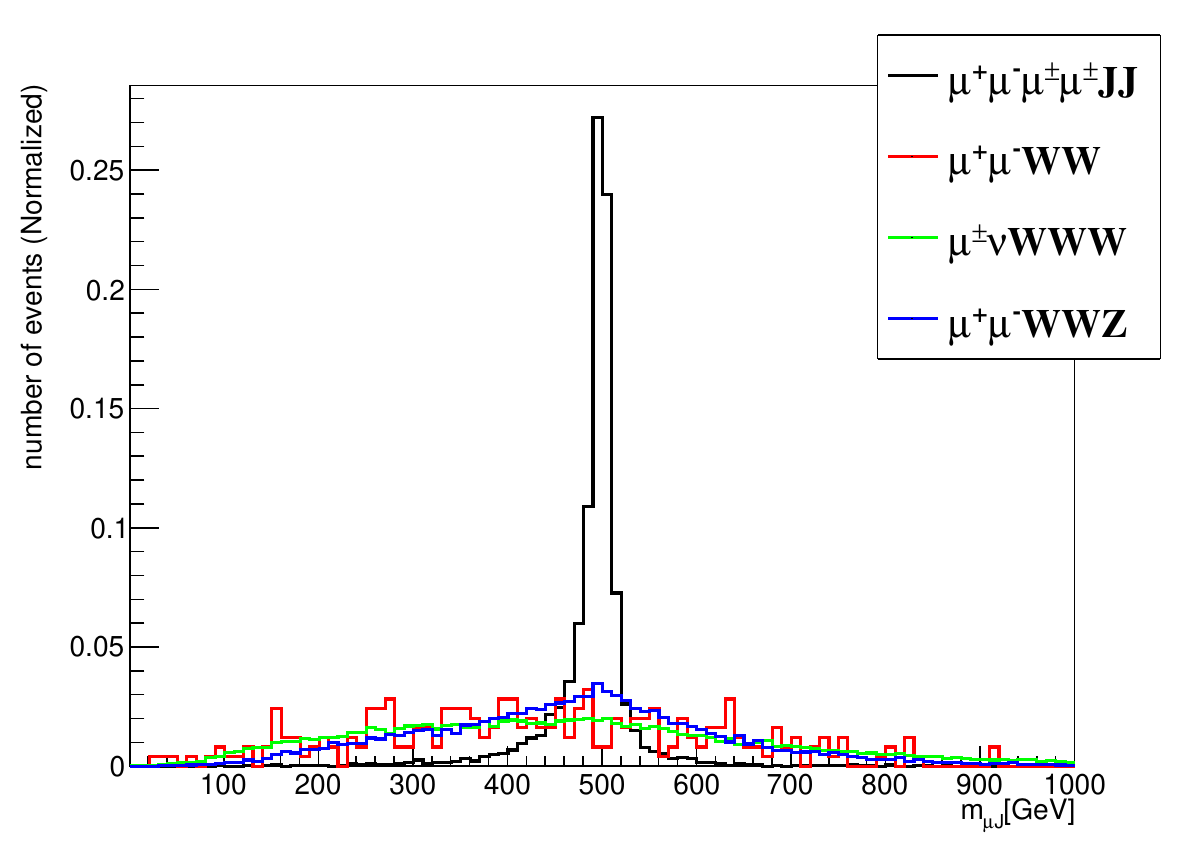}
		\includegraphics[width=0.45\linewidth]{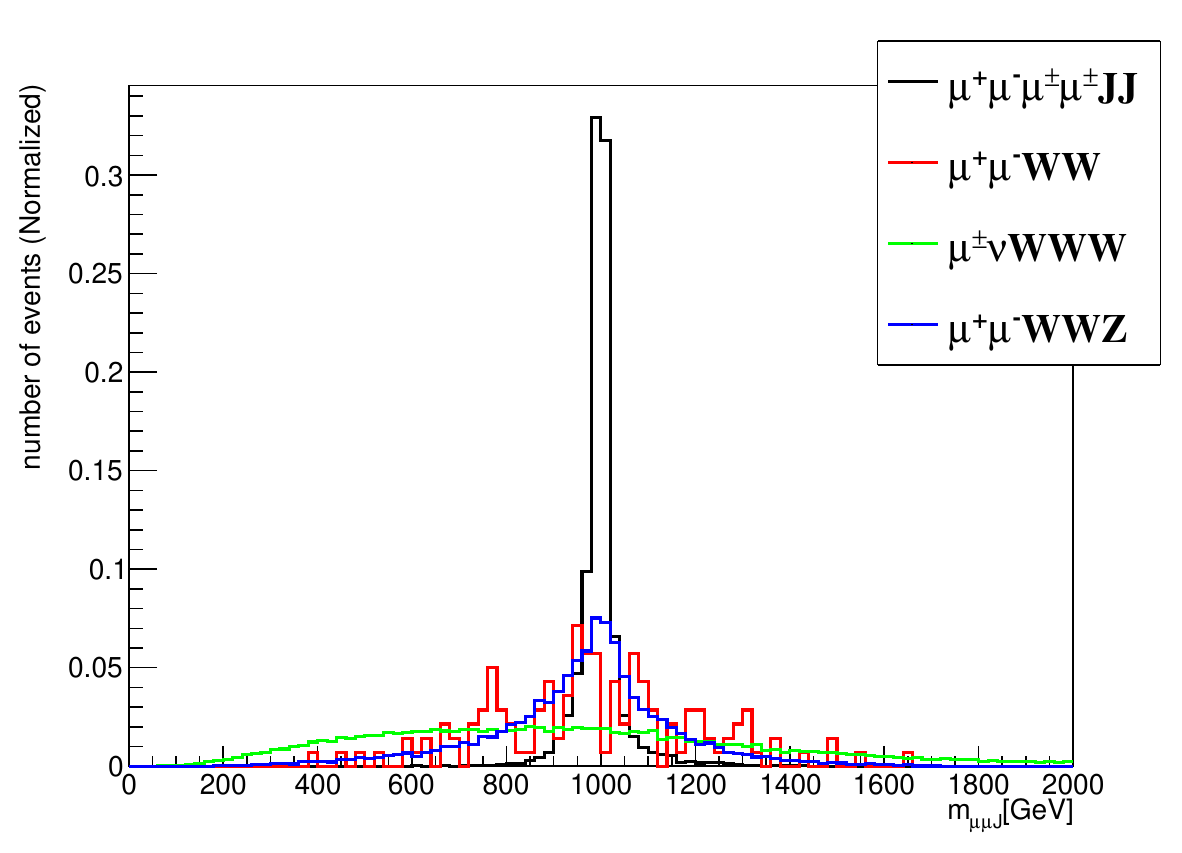}
		\includegraphics[width=0.45\linewidth]{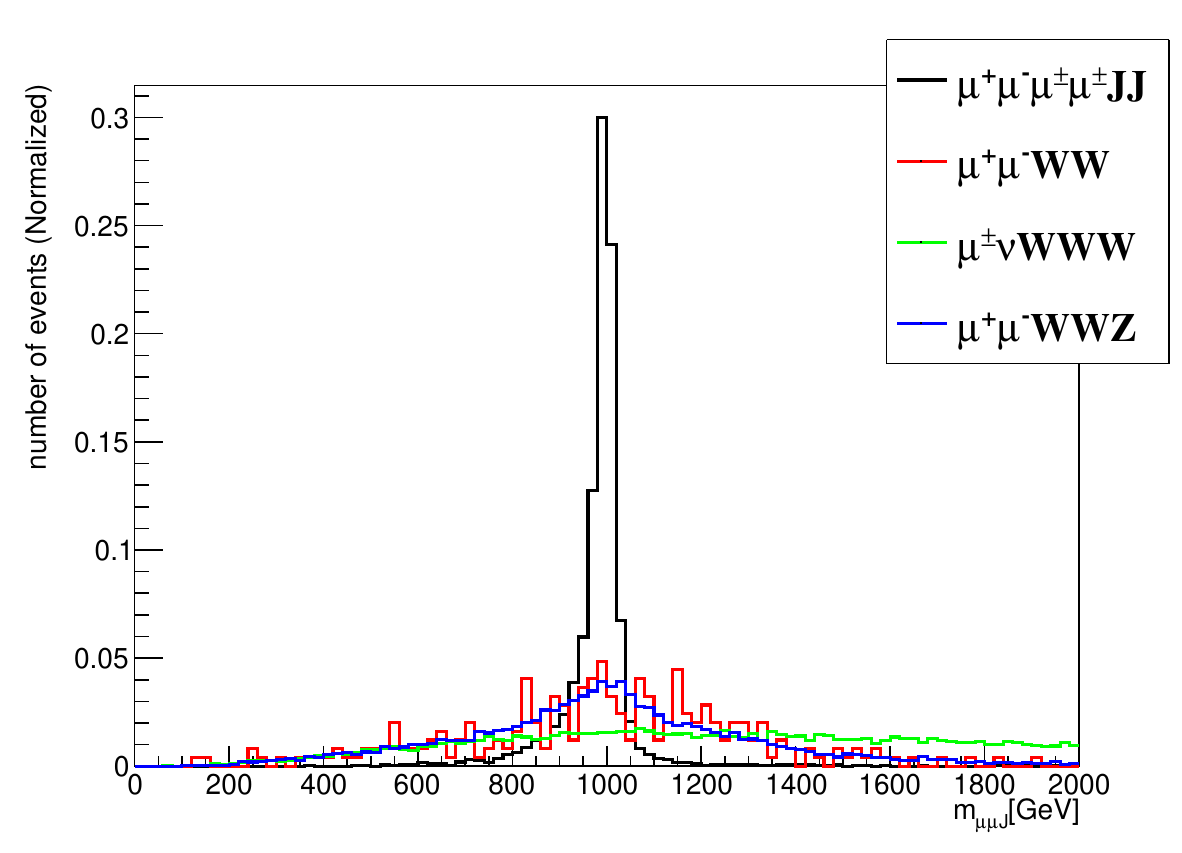}
	\end{center}
	\caption{Normalized distribution of number of muons $N(\mu)$ (first row),  reconstructed heavy neutral lepton mass $m_{\mu J}$(second row), and  reconstructed charged Higgs mass $m_{\mu \mu J}$ (third row) for the $H^+H^-\to\mu^+\mu^- \mu^\pm \mu^\pm JJ$ signal and corresponding backgrounds at the 3 TeV (left-panel) and 10 TeV (right-panel) muon collider. Benchmark point is set to $m_{N}=500$ GeV and $m_{H^\pm}=1000$ GeV.}
	\label{fig13}
\end{figure}

Further decays of charged Higgs into heavy neutral lepton could also generate the lepton number violation signal
\begin{equation}
	\mu^+\mu^-\to H^+ H^-\to \mu^+N\mu^-N\to\mu^+\mu^\pm jj+\mu^-\mu^\pm jj.
\end{equation}
By taking the di-jets from the same heavy neutral lepton into one fat-jet $J$, the signature is further regarded as $\mu^+\mu^- \mu^\pm \mu^\pm JJ$, which is the same signature as we have studied in Section~\ref{SEC:Sig02}. Therefore, we consider the same backgrounds as previous signature, and detail discussion can be found in Section\ref{SEC:Sig02}. 

In Figure~\ref{fig13}, we show the normalized distribution of number of muons $N(\mu)$, reconstructed heavy neutral lepton mass $m_{\mu J}$ and charged Higgs mass $m_{\mu \mu J}$ for the $H^+H^-\to\mu^+\mu^- \mu^\pm \mu^\pm JJ$ signal and corresponding backgrounds at the 3 TeV and 10~TeV muon collider.  From the first row of Figure~\ref{fig13}, the number of muons in the final state is concentrated at four, which properly corresponds to the muons in the $\mu^+\mu^- \mu^\pm \mu^\pm JJ$ signature. Due to the same signature and the similar distribution, we use the same selection cuts as in Section~\ref{SEC:Sig02} in the following studies. 

\begin{table}
	\centering
	\begin{tabular}{c | c | c | c | c | c}
		\hline
		\hline
		\multicolumn{2}{c|}{$\sigma$ (fb)} & $\mu^+\mu^-\mu^\pm\mu^\pm JJ$ & $\mu^+\mu^- WW$ & $\mu^{\pm}\nu WWW$ & $\mu^+\mu^- WWZ$ \\
		\hline
		\multirow{6}{*}{3 TeV} & pre-selection &34.43   &28.03 &5.26  &0.84 \\
		\cline{2-6}
		& cuts-1        &21.67      &$4.48\times10^{-4}$       &$1.05\times10^{-5}$        &$1.34\times10^{-3}$       \\
		\cline{2-6}
		& cuts-2        &20.94      &$1.68\times10^{-4}$       &$1.05\times10^{-5}$         &$1.01\times10^{-3}$       \\
		\cline{2-6}
		& cuts-3        &20.06     &$1.21\times10^{-4}$       &$1.05\times10^{-5}$        &$5.97\times10^{-4}$       \\
		\cline{2-6}
		& significance  &597.72        & \multicolumn{2}{c|}{total backgrounds} &$7.20\times10^{-4}$       \\
		\cline{2-6}
		&\multicolumn{2}{c|}{5$\sigma$ luminosity} &	\multicolumn{3}{c}{0.42} \\
		\hline
		\hline
		
		\multirow{5}{*}{10 TeV} & pre-selection & 14.08   & 13.03 & 10.59 & 1.26 \\
		\cline{2-6}
		& cuts-1        &6.73     &$2.87\times10^{-4}$       &$6.35\times10^{-5}$        &$1.62\times10^{-3}$       \\
		\cline{2-6}
		& cuts-2        &6.42     &$2.61\times10^{-4}$       &$6.35\times10^{-5}$       &$1.30\times10^{-3}$       \\
		\cline{2-6}
		& cuts-3        &6.07        &$5.21\times10^{-5}$       &$4.23\times10^{-5}$      &$5.79\times10^{-4}$       \\
		\cline{2-6}
		& significance  &992.15       & \multicolumn{2}{c|}{total backgrounds} &$6.73\times10^{-4}$       \\
		\cline{2-6}
		&\multicolumn{2}{c|}{5$\sigma$ luminosity} &	\multicolumn{3}{c}{2.75} \\
		\hline
		\hline
	\end{tabular}
	\caption{Cut flow table for the $H^+ H^-\to \mu^+\mu^- \mu^\pm \mu^\pm JJ$ signature and three backgrounds process at the 3 TeV and 10 TeV muon collider. Benchmark point is set to $m_{N}=500$ GeV, $m_{H^\pm}=1000$ GeV and $y_{\mu N}=1$. The significance is calculated with an integrated luminosity of 1(10) ab$^{-1}$ at the 3 (10) TeV muon collider. }
	\label{Tab03}
\end{table}

In Table \ref{Tab03}, we show the cut flow of the $H^+H^-\to \mu^+\mu^- \mu^\pm \mu^\pm JJ$ signature and the three dominant SM backgrounds at the 3 TeV and 10 TeV muon collider. With the same selection cuts, the results for the backgrounds are identical to those in Table \ref{Tab02}.  After the full selection cuts, the cross section of the $H^+H^-\to \mu^+\mu^- \mu^\pm \mu^\pm JJ$ signature is $26.06(6.07)$~fb at the 3(10) TeV muon collider, which is much larger than that of the associated channel $\mu^\pm H^\mp N\to \mu^+\mu^- \mu^\pm \mu^\pm JJ$.  With $1(10)~\text{ab}^{-1}$ data, the corresponding significance is 597.72 (992.15), and  the required luminosity is 0.42(2.75)~fb to reach the 5$\sigma$ discovery at the 3(10) TeV muon collider. It should be mentioned that the theoretically predicted background event $N_B$ is less than one with $1~\text{ab}^{-1}$ data, and we take $N_B=1$ during the calculation. 

\begin{figure}
	\begin{center}
		\includegraphics[width=0.45\linewidth]{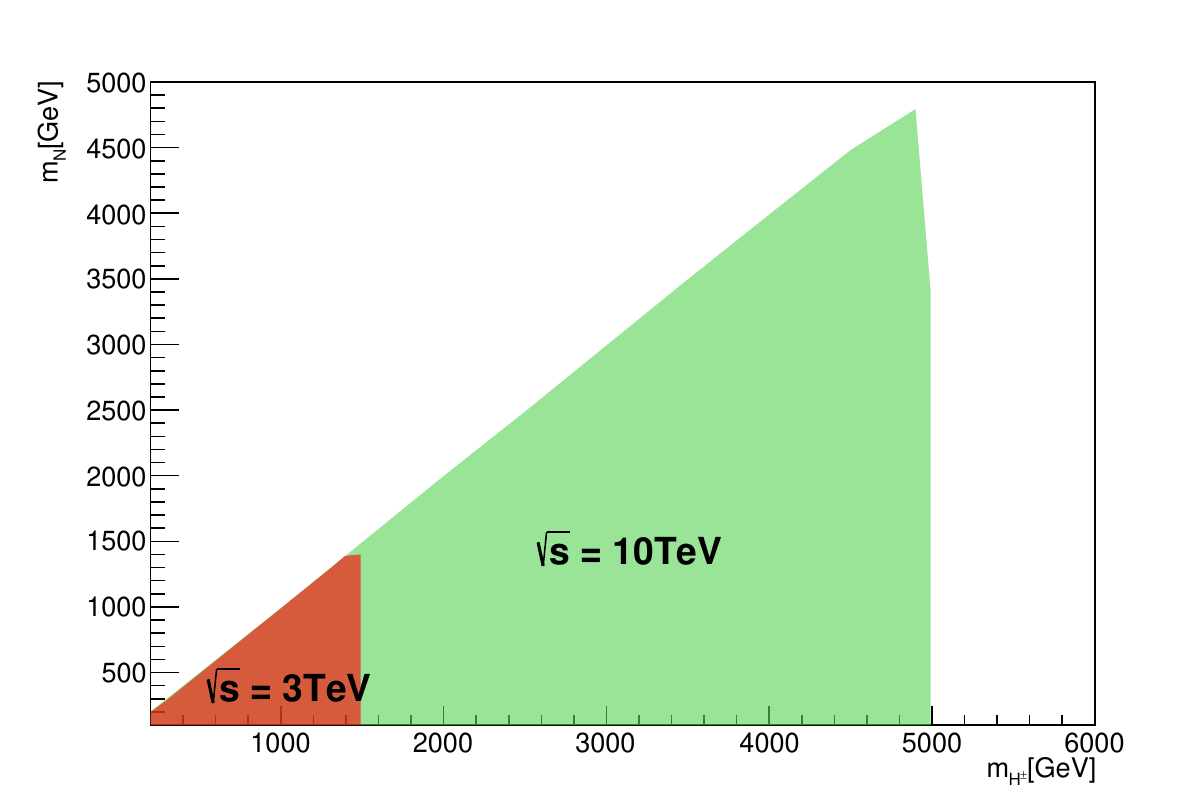}
		\includegraphics[width=0.45\linewidth]{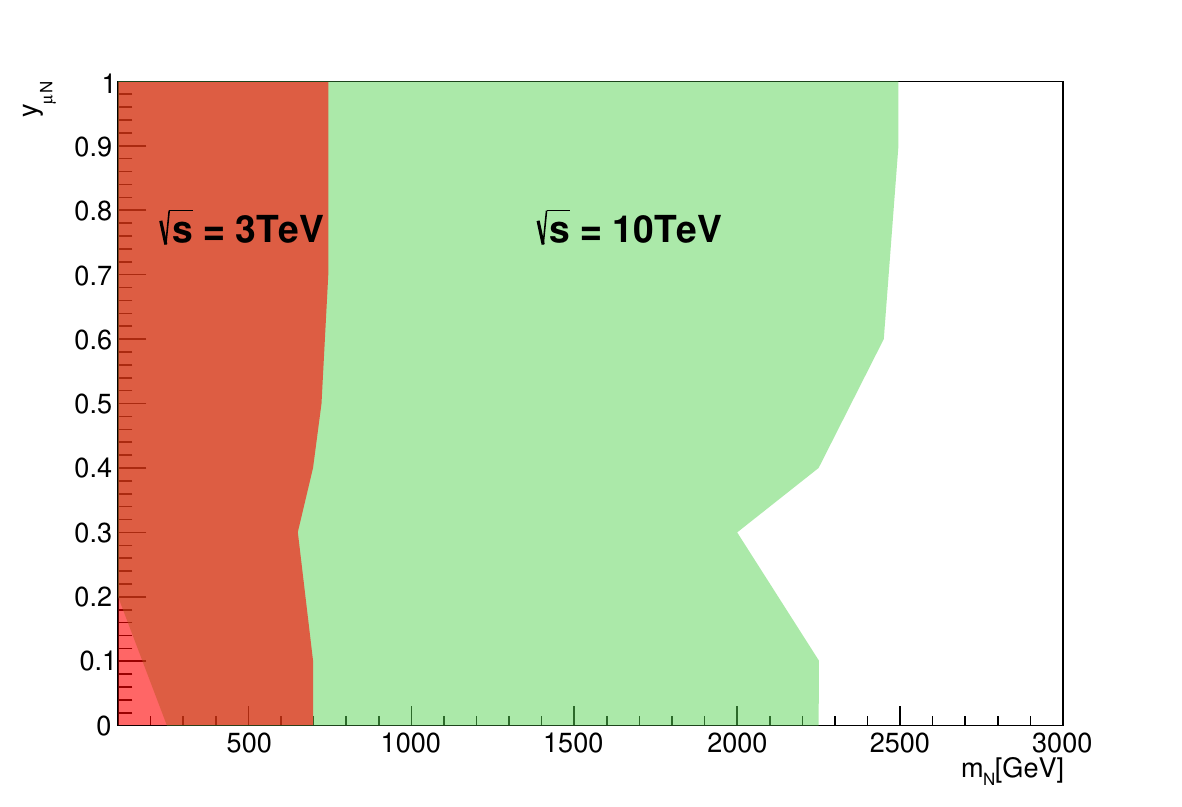}
	\end{center}
	\caption{The 5$\sigma$ discovery reach of the $H^+H^-\to\mu^+\mu^- \mu^\pm \mu^\pm JJ$ signature at the 3~TeV (red region) and 10 TeV (green region) muon collider, with integrated luminosity of $1~\text{ab}^{-1}$ and $10~\text{ab}^{-1}$, respectively. In the left panel we have set $y_{\mu N}=1$, and in the right panel we have fixed the mass relation $m_{H^{\pm}}=2m_N$.}
	\label{fig14}
\end{figure}

We then investigate the 5$\sigma$ sensitivity reach of the $H^+H^-\to \mu^+\mu^- \mu^\pm \mu^\pm JJ$ signature at the 3 TeV  and 10~TeV muon collider, which are depicted in Figure \ref{fig14}. For the benchmark scenario with $y_{\mu N}=1$, we report that the $H^+H^-\to \mu^+\mu^- \mu^\pm \mu^\pm JJ$ signature could cover most of the parameter space of the kinematically allowed region, i.e., $m_N\lesssim m_{H^\pm}\lesssim \sqrt{s}/2$. For the fixed mass relation $m_{H^\pm}=2 m_N$, the 3 (10) TeV muon collider could discover the regime with $m_N\lesssim745 (2490)$ GeV. Due to the destructive interference of the $t$-channel and $s$-channel processes, there is a sink when $y_{\mu N}\sim0.3$. On the other hand, the pair production of the charged Higgs $\mu^+\mu^-\to H^+H^-$ is dominated by the gauge interaction, which is able to be discovered even for vanishing Yukawa coupling $y_{\mu N}=0$.

\section{Conclusion}\label{SEC:CL}

With new particles at the TeV scale, the neutrinophilic two-Higgs-doublet model is an appealing pathway to explain the tiny neutrino mass, which introduces three heavy neutral leptons $N$ and a new scalar doublet $\Phi_\nu$. Under the global $U(1)_L$ symmetry, $\Phi_\nu$ carries a lepton number of $L_{\Phi_\nu}=-1$, and $N$ has null lepton number $L_{N}=0$. Neutrino mass is generated through the Yukawa coupling of $y\overline{L} \widetilde{\Phi}_\nu N$ via the seesaw mechanism, with small VEV $\langle \Phi_\nu \rangle=v_\nu/\sqrt{2}$ being induced by the soft term $(\mu^2\Phi^\dag\Phi_\nu + \text{H.c.})$.

The new Yukawa interaction $y\overline{L} \widetilde{\Phi}_\nu N$  could contribute to the production of heavy neutral lepton via charged Higgs at the muon collider.  Provided $m_N<m_{H^\pm}$, we have considered the decay of $H^\pm\to\mu^\pm N$ and $N\to\mu^\pm jj$, where the dijet from heavy neutral lepton decay is further regarded as a fat-jet $J$. Due to the Majorana nature, decay of heavy neutral leptons can lead to the distinct lepton number violation signatures at muon collider. In this work, we focus on three signature processes $\mu^+\mu^-\to NN\to \mu^\pm \mu^\pm JJ$, $\mu^+\mu^-\to \mu^\pm H^\mp N\to\mu^+\mu^-\mu^\pm \mu^\pm JJ$ and $\mu^+\mu^-\to H^+ H^- \to\mu^+\mu^-\mu^\pm \mu^\pm JJ$, which are sensitive to the parameters $m_N$, $m_{H^\pm}$ and $y_{\mu N}$. A comprehensive analysis of the three processes at the TeV scale muon collider is performed.

For the $\mu^+\mu^-\to NN\to \mu^\pm\mu^\pm JJ$ signature, the dominant contribution of the cross section is from the $t$-channel charged Higgs exchange. At the 3(10) TeV muon collider with $1(10~)\text{ab}^{-1}$ data, the 5$\sigma$ sensitive region is $m_N<1480$GeV and $m_{H^\pm}<12$ TeV ( $m_N<4900$ GeV and $m_{H^\pm}<32$ TeV) for $y_{\mu N}=1$, as well as $y_{\mu N}>0.21$ and $m_N<1460$ GeV ($y_{\mu N}>0.26$ and $m_N<4610$ GeV) for a fixed mass ratio of $m_{H^{\pm}}=2\times m_N$. For the $\mu^+\mu^-\to \mu^\pm H^\mp N\to\mu^+\mu^-\mu^\pm \mu^\pm JJ$ signature, the 3(10) TeV muon collider could discover the parameter space with $m_N<1350$GeV and $m_{H^\pm}<1800$GeV ($m_N<4450$GeV and $m_{H^\pm}<5700$GeV) for $y_{\mu N}=1$, as well as $y_{\mu N}>0.1$ and $m_N<800$GeV ($y_{\mu N}>0.1$ and $m_N<2500$~GeV) for a fixed mass ratio of $m_{H^{\pm}}=2\times m_N$. For the $\mu^+\mu^-\to H^+ H^- \to\mu^+\mu^-\mu^\pm \mu^\pm JJ$ signature, it requires the on-shell production of charged Higgs pair $\mu^+\mu^-\to H^+ H^-$, which leads to the upper limit of $m_{H^\pm}<\sqrt{s}/2$. 

Compare the three processes, the $\mu^+\mu^-\to NN\to \mu^\pm \mu^\pm JJ$ signature has the largest discovery region in the $m_N-m_{H^\pm}$ panel for sufficient large $y_{\mu N}$. Limited by the pair production threshold $m_{H^\pm}<\sqrt{s}/2$, the $\mu^+\mu^-\to H^+ H^- \to\mu^+\mu^-\mu^\pm \mu^\pm JJ$ signature has the smallest sensitive region in the $m_N-m_{H^\pm}$ panel. Above the threshold $m_{H^\pm}>\sqrt{s}/2$, the $\mu^+\mu^-\to \mu^\pm H^\mp N\to\mu^+\mu^-\mu^\pm \mu^\pm JJ$ signature becomes important to direct probe charged Higgs. Although the final signals are the same for $\mu^+\mu^-\to H^+ H^-$ and $\mu^+\mu^-\to \mu^\pm H^\mp N$, the charged Higgs pair $H^+H^-$ in the former process can be both reconstructed. Meanwhile, only one charged Higgs in the latter process can be reconstructed. Since the  $\mu^+\mu^-\to H^+ H^- \to\mu^+\mu^-\mu^\pm \mu^\pm JJ$ signature has $s$-channel gauge boson contributions, it is still promising when the Yukawa coupling $y_{\mu N}$ is small. However, the $\mu^+\mu^-\to NN\to \mu^\pm \mu^\pm JJ$ and  $\mu^+\mu^-\to \mu^\pm H^\mp N\to\mu^+\mu^-\mu^\pm \mu^\pm JJ$ signatures require $y_{\mu N}\gtrsim\mathcal{O}(0.1)$ to be discovered.

\section*{Acknowledgments}

This work is supported by the National Natural Science Foundation of China under Grant No. 12375074 and 12175115, Natural Science Foundation of Shandong Province under Grant No. ZR2026MS0091, University of Jinan Disciplinary Cross-Convergence Construction Project 2024 (XKJC-202404).


\end{document}